\documentclass[aps,prx,reprint,superscriptaddress,longbibliography,nofootinbib]{revtex4-2}

\usepackage{amsmath,amssymb}
\usepackage{graphicx}
\usepackage{booktabs}
\usepackage{xcolor}
\usepackage{tikz}
\usetikzlibrary{calc,decorations.pathreplacing,positioning,arrows.meta,fit,shapes.geometric,backgrounds}
\usepackage{pgfplots}
\pgfplotsset{compat=1.18}
\usepgfplotslibrary{groupplots}
\usepackage[colorlinks=true,linkcolor=blue,citecolor=blue,urlcolor=blue]{hyperref}

\graphicspath{{figures/}}

\newcommand{\dd}{d}
\newcommand{\ler}{p_{\mathrm{L}}}
\newcommand{\eL}{\varepsilon_{\mathrm{L}}}

\newif\ifanonymous
\anonymousfalse
\ifanonymous
  \hypersetup{pdfauthor={}}
\fi

\begin{document}

\title{Learning Atom Loss with Scalable Neural Decoders for Quantum Error Correction}

\ifanonymous
  \author{Anonymous}
\else

\author{J. Chen}
\thanks{These authors contributed equally to this work.}
\affiliation{QudeLeap Research, Guangzhou, China}
\affiliation{The Hong Kong University of Science and Technology (Guangzhou), China}

\author{Y. Jing}
\thanks{These authors contributed equally to this work.}
\affiliation{Shanghai Zhongqi Wuliang Quantum Technology Co. Ltd., Shanghai, China}

\author{D. Niu}
\affiliation{Shanghai Zhongqi Wuliang Quantum Technology Co. Ltd., Shanghai, China}

\author{E. Xiong}
\affiliation{The Hong Kong University of Science and Technology (Guangzhou), China}

\author{W. Geng}
\affiliation{Shanghai Zhongqi Wuliang Quantum Technology Co. Ltd., Shanghai, China}

\author{C. Zhu}
\affiliation{QudeLeap Research, Guangzhou, China}

\author{J. Liu}
\email[Contact author: ]{jinguoliu@hkust-gz.edu.cn}
\affiliation{The Hong Kong University of Science and Technology (Guangzhou), China}

\author{X. Lv}
\email[Contact author: ]{xudonglv@siom.ac.cn}
\affiliation{Shanghai Institute of Optics and Fine Mechanics (SIOM), Chinese Academy of Sciences, Shanghai, China}

\fi

\date{\today}

\begin{abstract}
Neutral-atom quantum processors provide a scalable platform for fault-tolerant quantum computing, with atom loss representing a primary physical error mechanism. Lost atoms complicate syndrome decoding and must be actively replaced before vacancies accumulate. We address both challenges on surface codes with a single causal, multi-scale convolutional architecture, ASCEND. Progressively grown from distance 3 to 19 with favorable depth scaling, ASCEND reduces the logical error rate at distance 19 to 0.15 times that of envelope matching and 0.44 times that of its correlated variant under circuit-level noise. With final-readout loss flags, its effective loss distance scales nearly as $\dd$. Using only feed-forward convolutions without recurrent state, ASCEND decodes continuously in a streaming mode by evaluating each round once and maintains a stable logical error per round over 1{,}025 rounds at distance 9.
We further explore using ASCEND for closed-loop atom replacement by adding an output head that estimates per-site loss probabilities. At $\dd = 7$ under a projected rubidium noise model with a one-round feedback delay, this approach nearly halves the logical error per round compared with the best periodic schedule, while requiring only about one-sixth as many replacements. A single neural architecture therefore has the potential to unify scalable decoding and closed-loop control for neutral-atom qubits.
\end{abstract}

\maketitle

\section{Introduction}\label{sec:intro}

Fault-tolerant quantum computation requires error-correcting codes that
remove physical errors faster than they
accumulate~\cite{kitaev2003faulttolerant,dennis2002topological,
fowler2012surface}. Recent experiments have entered this regime across
platforms, progressing from repeated error correction to below-threshold
operation and logical primitives in superconducting~\cite{krinner2022realizing,
zhao2022realization,acharya2023suppressing,acharya2025quantum,
he2025experimental,lin2026surface,rosenfeld2026magic} and
trapped-ion~\cite{ryananderson2021realization,postler2022demonstration,
ryananderson2024highfidelity,paetznick2026improved,lavasani2026quantum}
processors. Neutral-atom arrays have advanced just as rapidly:
reconfigurable processors have executed logical operations across up to 280
physical qubits~\cite{bluvstein2024logical} and demonstrated below-threshold
surface-code error correction in a four-round circuit by combining atom-loss
detection with machine-learning decoding~\cite{bluvstein2026faulttolerant}.
At the hardware level, continuous reloading has sustained arrays of more than
3{,}000 atoms for over two hours~\cite{chiu2025continuous}, and processors
now replace atoms lost during error correction while the computation
runs~\cite{atomcomputing2026quantum}.

Turning syndromes into logical corrections is the task of the decoder.
Neural-network decoders have outperformed conventional decoders on
experimental data~\cite{bausch2024learning}, reach near-optimal accuracy up
to distance 23 in simulation~\cite{senior2025scalable}, and exploit readout
information beyond binary syndromes, such as leakage
flags~\cite{bausch2024learning} and loss-resolving
measurements~\cite{bonillaataides2025neural,bluvstein2026faulttolerant}.
Yet their training data~\cite{chamberland2026fast} and inference cost grow
with the code. In real-time operation, sustained decoding throughput must
keep pace with syndrome generation to avoid an exponentially growing
backlog, while feedback-dependent logical operations impose separate
response-latency constraints~\cite{terhal2015quantum,battistel2023realtime}.
On superconducting processors, microsecond syndrome cycles must also cover
the control stack~\cite{acharya2025quantum,caune2026demonstrating,
yang2026realtime}, leaving a tight timing budget that at distance 9 only
one of five neural architectures met even in an FPGA synthesis
estimate~\cite{yan2026rethink}. By contrast, trapped-ion and neutral-atom processors run millisecond cycles~\cite{senior2025scalable,
bluvstein2026faulttolerant,muniz2025repeated} that are well suited to
high-accuracy learned decoders. For neutral-atom systems, two other
bottlenecks stand out: scaling a global decoder across code distances and
arbitrarily long syndrome streams, and handling pervasive atom loss in both
decoding and mid-circuit atom replacement.

In space, most neural decoders that reach large distances, up to 33, act as
local predecoders~\cite{ueno2022neoqec,zhang2026latte,chamberland2026fast,
gicev2026fully}, passing residual errors and long error chains to a
classical global decoder~\cite{gicev2023scalable}. Few neural decoders are
trained end to end as global decoders at large distance. Even at distance 9
or below, accuracy continues to improve up to about $10^{7}$
samples~\cite{yan2026rethink}. AlphaQubit~2 uses $3\times10^{9}$ examples
at distance 23~\cite{senior2025scalable}, and sample scaling remains an
open problem~\cite{bonillaataides2025neural}. Training deep global networks
from scratch at large distance is also prone to optimization plateaus and
gradient saturation, whereas cross-distance parameter transfer helps
bootstrap training~\cite{yan2026efficient}. Compute poses a separate
barrier: the convolutional decoder Cascade, trained up to distance 19,
scales its depth linearly with the distance~\cite{gu2026scalable}. Because
every layer acts on the entire $\mathcal{O}(d^{2})$ spatial lattice, its
inference cost grows as $\mathcal{O}(d^{3})$ per round and
$\mathcal{O}(d^{4})$ over a $d$-round memory window. Scaling global neural
decoding in space therefore calls for an architecture that captures
code-spanning correlations without prohibitive compute growth, paired with
progressive continuation across distances to avoid the optimization
bottlenecks of training from scratch.

In time, a decoder for a running computer must process syndrome records of
arbitrary length. Existing neural decoders that stream end to end rely on
recurrent memory units or attention mechanisms to carry context across
rounds, either propagating a learned state from round to
round~\cite{varbanov2025neural,lange2026modular,bausch2024learning,
senior2025scalable} or reinitializing a recurrent transformer within each
sliding window~\cite{zhang2026learning}. Feed-forward convolutional
networks achieve high accuracy on fixed-length
records~\cite{gu2026scalable,gicev2026fully,lavasani2026quantum}, but in
streaming settings they have been limited to local
predecoders~\cite{ueno2022neoqec,zhang2026latte,chamberland2026fast} or
short causal windows whose long-horizon accuracy is
unreported~\cite{yan2026rethink}. Whether a simple feed-forward
architecture can stream end to end over arbitrarily long records at low
overhead, without recurrent memory modules or attention layers, remains an
open question.

The second bottleneck is atom loss, to which error-model analysis attributes
over 40\% of physical errors in recent neutral-atom
experiments~\cite{liu2026achieving}. A lost atom removes a qubit from the
code, stopping measurement of the stabilizers that touched it until it is
replaced, and a loss-resolving readout flags the loss only when the atom is
measured~\cite{liu2026achieving}. Classical decoders handle loss via
superchecks~\cite{stace2009thresholds,auger2017fault}, adaptive
matching~\cite{perrin2025quantum}, delayed
erasure~\cite{baranes2026leveraging}, or low-weight Pauli
envelopes~\cite{liu2026achieving}. Among these, envelope matching scales to
large distances but reaches a loss distance of only about $2\dd/3$, whereas
envelope maximum-likelihood decoding (Envelope-MLE) attains the optimal
loss distance only
by solving a costly mixed-integer linear program per
shot~\cite{liu2026achieving}. Neural decoders can narrow this gap between
accuracy and scalability, yet prior loss-aware neural decoding has been
limited to a single code distance~\cite{wang2026aienabled}, a small
code~\cite{bonillaataides2025neural}, or four-round
circuits~\cite{bluvstein2026faulttolerant}, so neural decoding under atom loss has not yet been fully demonstrated.

Hardware replaces lost atoms during computation, but always on schedules
fixed in advance, such as refilling empty sites every two
rounds~\cite{atomcomputing2026quantum}, reloading the oldest subarray on a
fixed cycle~\cite{chiu2025continuous}, or replacing measured ancillas every
round through Mid-SWAP~\cite{liu2026achieving}. Fixed schedules detect a
vacancy only at measurement, yet each replacement lengthens the round and
adds transport loss and dephasing~\cite{bluvstein2024logical}. Because the
optimal fixed period shifts with hardware noise
parameters~\cite{baranes2026leveraging} and how effectively the decoder
exploits loss information, no single
preset period stays optimal across regimes. Meanwhile, syndromes between
measurements already carry evidence of missing atoms, motivating a
co-design of the learned decoder and the replacement protocol.

\begin{figure*}[tbp]
  \centering
  \includegraphics[width=\textwidth]{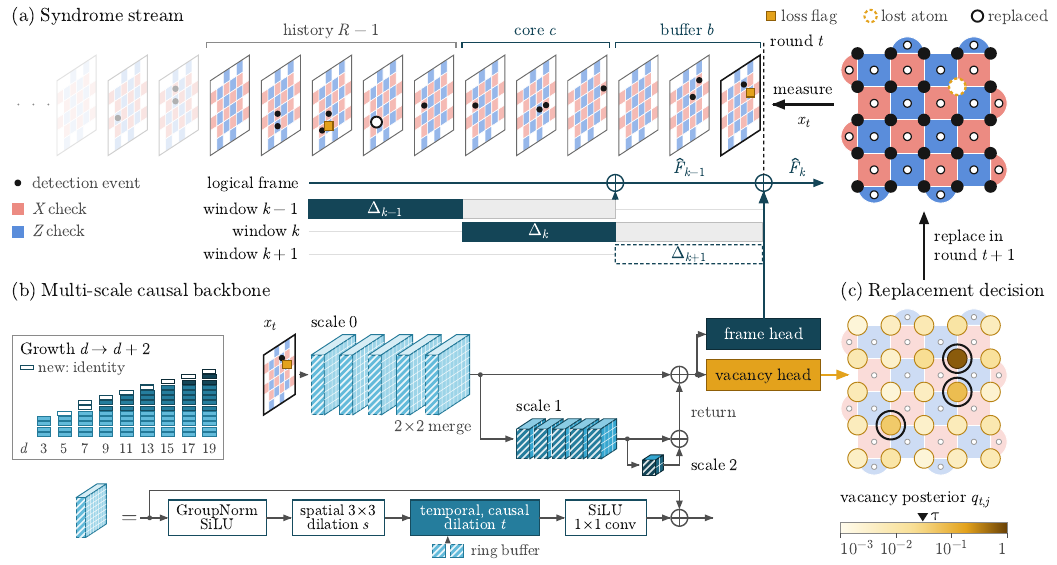}
  \caption{\textbf{One causal architecture for distance scaling, streaming,
  and closed-loop atom replacement.} (a)~Each round $t$, a slice
  $x_t = (s_t, \ell_t)$ from the atom array enters the
  decoder. Over each $c$-round core and $b$-round buffer (seeing $R-1$ earlier
  rounds through the backbone), the frame head commits $\Delta_k$ to update
  $\hat{F}_k \leftarrow \hat{F}_{k-1} \oplus \Delta_k$. (b)~Multi-scale
  residual blocks across up to three spatial scales joined by $2\times2$ patch
  merges and coarse-to-fine upsampling.
  Causal temporal convolutions read two past frames from a fixed
  ring buffer. Inset: function-preserving growth from $\dd$ to
  $\dd + 2$. (c)~The vacancy head emits a calibrated
  per-site posterior $q_{t,j}$. Sites with $q_{t,j} \ge \tau$ are replaced in
  round $t + 1$ via Mid-SWAP~\cite{liu2026achieving}.}
  \label{fig:setting}
\end{figure*}

Here we address both bottlenecks with a single convolutional architecture,
ASCEND (Atom-loss-aware Scalable Causal Error-correction Neural Decoder),
integrating three core capabilities (Fig.~\ref{fig:setting}).

\emph{A decoder that scales with the distance.} A temporally causal,
multi-scale convolutional backbone spans the code at depth scaling with
$\log\dd$ (Fig.~\ref{fig:architecture}). Progressively grown from $\dd = 3$ to
19 via function-preserving growth on fresh simulated shots, it takes atom loss
solely as an input channel. Under a uniform circuit-level model at $p = 0.005$, ASCEND reduces the logical error rate at $\dd = 19$ to 0.15 times that of envelope
matching~\cite{liu2026achieving} and 0.44 times that of envelope correlated
matching. ASCEND generalize to noise rates beyond the training
regime and approach Envelope-MLE~\cite{liu2026achieving} in overall accuracy
at small distances ($\dd \le 7$). Under loss-only noise with final-readout flags, its effective loss distance scales nearly linearly with $\dd$, versus $2\dd/3$ for envelope matching.

\emph{Streaming without memory modules.} Building on window-parity
decomposition~\cite{zhang2026learning}, the same causal architecture decodes
arbitrary-length records without recurrent state by removing absolute time
indices and training neighboring windows for seam consistency across atom-loss
gaps, so round-by-round execution reproduces finite-window training exactly. The streaming decoder cuts per-round logical errors to 0.24 to
0.74 times those of envelope matching at $\dd = 3$ to 9 and holds its error
rate flat up to 1{,}025 rounds at $\dd = 9$.

\emph{The decoder as a controller of atom replacement.} Extending
syndrome-rule~\cite{nishio2026qubit} and learned-loss~\cite{wang2026aienabled}
proposals, a vacancy head on the streaming backbone emits a calibrated per-site
posterior each round from one shot, triggering next-round Mid-SWAP replacement
above a fixed threshold. Under projected 2026
rubidium gates~\cite{evered2026highfidelity} and a one-round feedback delay,
this closed-loop controller lowers per-round logical errors by 44 and 46\% at
$\dd = 5$ and 7 relative to the best periodic schedule on independent seeds at
about one sixth its replacements.

Below, Sec.~\ref{sec:setting} defines the circuits, noise models, tasks, and
baselines; Secs.~\ref{sec:growth}-\ref{sec:control} present distance scaling,
streaming, and closed-loop control. Sec.~\ref{sec:discussion} discusses
their implications and open problems.

\section{Problem setting}\label{sec:setting}

\subsection{Memory experiments and circuits}\label{sec:s-memory}

We decode memory experiments on rotated surface codes of odd distance $\dd$,
preparing $|+\rangle_{\mathrm{L}}$, extracting syndromes for $T$ rounds, and
measuring the data qubits destructively in the $X$ basis. Syndrome extraction
adopts the Mid-SWAP circuit of Liu et al.~\cite{liu2026achieving} unchanged,
including its alternating measurement orders across consecutive rounds and
minimal replacement model in which every measured atom is discarded and
replaced. By exchanging data and ancilla atoms midway through each round,
Mid-SWAP ensures that every fresh atom serves first as data and then as an
ancilla, bounding the gates before measurement and attaining optimal loss
distance with minimal space-time overhead. Each readout returns $0$, $1$, or
an absent atom, flagging loss only when the atom is measured rather than when
it is lost. In Sec.~\ref{sec:control}, data sites are refilled every $P$ rounds or on demand via a Mid-SWAP with a partner ancilla, leaving a lost data atom vacant
until its next replacement and reducing to the baseline circuit at $P = 1$
(boundary pairing and measurement orders are detailed in Sec.~\ref{sec:c-loop}
and Appendix~\ref{app:closedloop}).

\subsection{Noise models}\label{sec:s-noise}

The fixed-length and streaming decoders (Secs.~\ref{sec:growth}
and~\ref{sec:streaming}) use a uniform circuit-level noise model following Liu
et al.~\cite{liu2026achieving}, in which Pauli faults (after gates and on
measurements and resets) and operation-level atom loss (probability $p$ per
one-qubit operation and $p/2$ per qubit in a two-qubit gate) share a common
rate $p$ (loss fraction $\eta = 1/2$ at total rate $2p$). Idling and transport
are noiseless, loss flags flip symmetrically with probability $p$, and
fixed-length shots run for $T = \dd$ rounds (Appendix~\ref{app:n-uniform}).

To capture the physical duration and overhead of mid-circuit atom
replacement omitted by the uniform model, Sec.~\ref{sec:control} introduces
three hardware-informed neutral-atom parameter sets (Rb~2025, Rb~2026, and
Yb~2025) that include idle loss and dephasing, ancilla transport loss, readout crosstalk, and replacement hand-off errors. Full source provenance and parameter values are deferred to Sec.~\ref{sec:control} and Appendix~\ref{app:n-hardware}.

\subsection{What the decoder sees and does}\label{sec:s-observation}

A $T$-round record enters the decoder as slices
\begin{equation}
  x_t = (s_t, \ell_t), \qquad
  s_t, \ell_t \in \{0,1\}^{(\dd+1)\times(\dd+1)},
  \label{eq:slice}
\end{equation}
for $t = 0, \dots, T$ (syndrome rounds $0$ to $T-1$ and final readout $T$),
where $s_t$ holds detection events and $\ell_t$ holds received loss flags on a
fixed check-cell grid, alongside static geometry and basis channels. Because
detectors occupy fixed coordinates, atom loss alters only the entries of $x_t$
without changing the input geometry. For
cross-task consistency with streaming before termination, the main
fixed-length and streaming benchmarks omit loss flags from the final data
readout ($t = T$). Table~\ref{tab:final-flags}(a) confirms that including them
increases ASCEND's advantage over envelope matching, making this choice
conservative for ASCEND. We write $x_{a:b}$ for slices $a$ to $b$.

\emph{Fixed-length decoding} benchmarks distance scaling ($\dd = 3$ to 19) on
$T = \dd$ rounds, mapping the record in one pass to the predicted logical flip
$\hat{y}$,
\begin{equation}
  x_{0:T} \mapsto \hat{y} \in \{0,1\}.
  \label{eq:task-fixed}
\end{equation}

\emph{Streaming decoding} operates on records of unknown length by tracking
the logical Pauli frame~\cite{maurer2025realtime} with constant
lag~\cite{terhal2015quantum}. The record is partitioned into consecutive
$c$-round cores [Fig.~\ref{fig:setting}(a)]; for each core $k$, the decoder
commits a frame-flip bit $\Delta_k$ from a fixed window $\mathcal{W}_k$
comprising $R-1$ preceding history rounds (set by the network's temporal
receptive field $R$; Sec.~\ref{sec:g-network}), the $c$-round core, and $b$
lookahead buffer rounds,
\begin{equation}
  x_{\mathcal{W}_k} \mapsto \Delta_k, \qquad
  \hat{F}_k = \bigoplus_{j \le k} \Delta_j .
  \label{eq:task-stream}
\end{equation}
The running logical frame $\hat{F}_k$ is available $b$ rounds after core $k$
ends, with bounded memory and delay independent of $T$, and its final value
yields $\hat{y}$.

\begin{table*}[tbp]
  \caption{Summary of the three tasks on the shared ASCEND causal backbone.}
  \label{tab:tasks}
  \centering
  \footnotesize
  \setlength{\tabcolsep}{4pt}
  \begin{tabular}{@{}lp{3.5cm}p{3.6cm}p{3.0cm}p{4.1cm}@{}}
    \toprule
    Task (Sec.) & Input slice changes & Prediction head(s) &
    Training loss & Data generation and scope \tabularnewline
    \midrule
    Fixed-length (\ref{sec:growth})
      & \raggedright 7 channels: $(s_t, \ell_t)$, event parity, round index, 3 static channels (no $\ell_T$)
      & \raggedright Shared MLP pooling per logical representative $\to \hat{y}$
      & \raggedright Per-representative BCE [Eq.~\eqref{eq:fixed-obj}]
      & \raggedright Online fresh shots ($d$ rounds), uniform noise \tabularnewline
    \addlinespace[4pt]
    Streaming (\ref{sec:streaming})
      & \raggedright 8 channels: drop round index \& parity, add $t \bmod 2$ \& boundary flags
      & \raggedright Windowed frame head ($c = b = \dd$) $\to \Delta_k$ [Eq.~\eqref{eq:frame-head}]
      & \raggedright Core + pair + record $\mathcal{L}_{\mathrm{stream}}$ [Eq.~\eqref{eq:stream-obj}]
      & \raggedright Online 23-62 rounds, uniform noise \tabularnewline
    \addlinespace[4pt]
    Closed-loop (\ref{sec:control})
      & \raggedright 17 channels: streaming + 4 atom ages, replacement flag, 4 noisy $\ell_T$
      & \raggedright Frame head (1-bit $\Delta_{k-1}$) + $2\times2$ vacancy head $\to q_{t,j}$ [Eq.~\eqref{eq:vacancy-head}]
      & \raggedright $\mathcal{L}_{\mathrm{stream}} + 0.2\,\mathcal{L}_{\mathrm{vac}}$ [Eq.~\eqref{eq:ctrl-loss}] + Platt scaling
      & \raggedright Online 47-49 rounds, 16 schedules, hardware noise \tabularnewline
    \bottomrule
  \end{tabular}
\end{table*}

\emph{Closed-loop replacement} embeds the streaming decoder in the control
loop. After each round $t$, a vacancy head outputs a calibrated posterior
$q_{t,j} \in [0,1]$ that data site $j$ is empty [Fig.~\ref{fig:setting}(c)],
and the controller requests replacements $\mathcal{A}_{t+1}$ for round $t+1$,
\begin{align}
  x_{t-R+1:t} &\mapsto q_t, \nonumber\\
  \mathcal{A}_{t+1} &= \{\, j : q_{t,j} \ge \tau \,\} \cup \mathcal{B}_{t+1} .
  \label{eq:task-loop}
\end{align}
Here $\tau$ is fixed (so only the posterior is learned) and $\mathcal{B}_{t+1}$
holds sites scheduled under a periodic or age-limit base (Sec.~\ref{sec:c-loop}).
Assuming decoding finishes within one round yields a one-round feedback delay,
with executed replacements altering subsequent slices (which also encode atom
age and post-replacement readouts). Table~\ref{tab:tasks} summarizes the three tasks on the shared backbone.

\subsection{Metrics and baselines}\label{sec:s-metrics}

For fixed-length and streaming surface-code experiments, we report the logical
error rate per shot $\ler$ on the canonical logical representative (the first
data-qubit column carrying the logical operator) across shots where it suffers
no terminal loss, converting $T$-round records to per-round error
$\eL = [1 - (1 - 2\ler)^{1/T}]/2$. Streaming decoders are also scored on the
running logical frame after each core, and replacement overhead in
Sec.~\ref{sec:control} is measured by the mean number of periodic and triggered replacements per data site per round.

Our primary classical baseline is envelope matching~\cite{liu2026achieving},
which reweights matching-graph edges within each flagged loss's Pauli envelope
and reaches a proven loss distance of about $2\dd/3$ under perfect loss
readouts. To test ASCEND against a stronger classical decoder, we additionally
construct envelope correlated matching by extending loss envelopes to both
check graphs and combining them with correlated
matching~\cite{fowler2013optimal}, which reweights edges correlated with
faults from a first pass before a second matching
(Appendix~\ref{app:b-surface}). Standard minimum-weight perfect matching
ignoring loss flags provides a loss-blind reference, and at $\dd = 3$ to 7 we
also evaluate Envelope-MLE~\cite{liu2026achieving}, a mixed-integer linear
program over Pauli faults and loss envelopes (Appendix~\ref{app:b-surface}).

\section{A decoder that scales with distance}\label{sec:growth}

To scale global neural decoding across code distances, we introduce ASCEND's
multi-scale causal backbone (Sec.~\ref{sec:g-network}), grow and train it
progressively from $\dd = 3$ to 19 (Sec.~\ref{sec:g-training}), and benchmark
it against classical baselines (Sec.~\ref{sec:g-results}).

\subsection{Architecture: a multi-scale causal backbone}\label{sec:g-network}\label{sec:g-input}

\begin{figure}[tbp]
  \centering
  \includegraphics[width=\columnwidth]{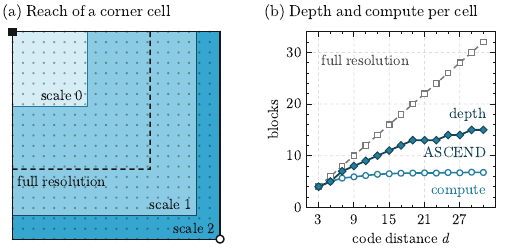}
  \caption{\textbf{Multi-scale hierarchy gives logarithmic depth scaling.}
  (a)~Receptive field of a corner cell at $\dd = 21$ across
  scales 0-2 (13 blocks), reaching the opposite corner ($4\dd - 3$
  physical sites), versus 13 full-resolution blocks (dashed).
  (b)~ASCEND depth and per-cell compute versus
  $\dd$. For a full-resolution stack, both equal $\dd + 1$ (dashed).}
  \label{fig:architecture}
\end{figure}

Two architectural choices govern ASCEND: a multi-scale spatial hierarchy spans
the full code at logarithmic depth [Fig.~\ref{fig:architecture}], and strictly
causal temporal convolutions enable the same backbone to stream
(Sec.~\ref{sec:streaming}). Atom-loss flags enter directly as an input channel
without dedicated loss-handling modules.

For fixed-length decoding, we stack the slices of Eq.~\eqref{eq:slice} into a
$(\dd+1)^3$ space-time grid whose spatial cells each cover two physical sites
per axis and hold at most one check (seven input channels, Table~\ref{tab:tasks}
and Appendix~\ref{app:arch}). A code-dependent validity mask $M^{(0)}_t$ marks
cells carrying a detector. A pointwise projection lifts the input to constant
width $C = 256$, and each residual block $i$ at spatial scale $l$ updates
round-$t$ features as
\begin{equation}
  h^{(i)}_t = h^{(i-1)}_t + M^{(l)}_t \odot \Phi_i\!\bigl(
    h^{(i-1)}_t,\, h^{(i-1)}_{t-\delta^t_i},\, h^{(i-1)}_{t-2\delta^t_i}
  \bigr),
  \label{eq:block}
\end{equation}
where $M^{(l)}_t$ is the validity mask of that round at that scale. The update
$\Phi_i$ applies frame-wise group normalization, a $3\times3$ spatial
convolution of dilation $\delta^s_i$, and a temporal convolution of length
three and dilation $\delta^t_i$ that reads only the present and the past.
Because we never downsample in time and group normalization never mixes
rounds, each block remains strictly causal with a fixed temporal footprint,
enabling streaming inference.

To span large codes without a deep stack, the backbone distributes residual
blocks across multiple spatial scales, with $\dd = 3$ and 5 requiring only one
scale [Fig.~\ref{fig:setting}(b)]. Along the coarsening path, each scale
applies its residual blocks and passes features to the next coarser scale
through a $2\times2$ patch merge. Along the return path, which adds no
residual blocks, a learned coarse-to-fine projection expands the coarser features and adds them to the finer-scale representation. 

\begin{figure}[tbp]
  \centering
  \includegraphics[width=\columnwidth]{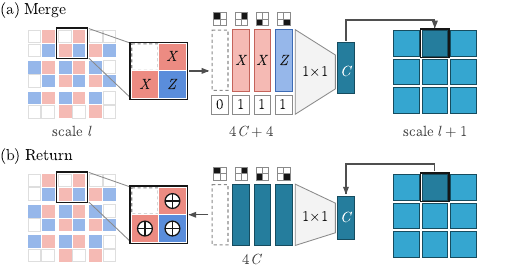}
  \caption{\textbf{The $2\times2$ patch merge keeps the phases of the check
  lattice apart.} (a)~Patch merge at $\dd = 5$. The four cells enter in fixed
  slots (small squares) with their validity bits, and a $1\times1$ convolution
  projects them to width $C$. (b)~Upsampling projection back to the same
  patch. Each quarter of the expanded cell adds to its child.
  A cell without a check (dashed) has validity 0 and receives nothing.}
  \label{fig:merge}
\end{figure}

Both cross-scale transitions act independently on each round and respect the check-lattice layout (Fig.~\ref{fig:merge}). Each
$2\times2$ patch merge concatenates the features of the four cells in a patch
with their validity bits in fixed positional slots and projects them back to
width $C$. Keeping fixed slots preserves the four sublattice phases of the
check lattice so that each phase holds only one check type at the first merge.
A coarse cell is valid if any of its four children is valid. Because the
validity masks depend only on the code, regions with lost atoms are coarsened
uniformly alongside intact ones, and the learned phase-aligned return
projection sends a distinct message back to each of the four children.

Because loss can destroy individual logical readouts, a shared two-layer
perceptron reads the fused finest-scale features for every logical
representative (columns of final data qubits) by pooling mean and maximum
activations over detectors touching that representative and over all detectors.
The canonical representative yields $\hat{y}$ in Eq.~\eqref{eq:task-fixed},
while the remaining representatives serve training. Figure~\ref{fig:setting}(b)
shows the streaming heads that replace it on the same backbone
(Secs.~\ref{sec:streaming} and~\ref{sec:control}).

All convolutions and pooling layers operate at fixed width $C$, so no parameter
tensor depends on grid size. Distances differ only in their block and scale
counts, set by one receptive-field rule requiring spatial reach $R_s \ge 4\dd-3$
physical sites across the $(2\dd-1)$-site array and causal temporal reach
$R \ge \dd+1$ rounds:
\begin{align}
  R_s &= 2 + \sum_{l}\Bigl(2^{l}\,[l \ge 1]
        + 2^{l+2}\sum_{i \in l}\delta^{s}_{i}\Bigr) \ge 4\dd - 3, \nonumber\\
  R &= 1 + 2\sum_{i}\delta^{t}_{i} \ge \dd + 1.
  \label{eq:rf-rule}
\end{align}
Each scale takes up to five blocks before opening the next coarser scale, with
dilations $(\delta^s_i, \delta^t_i)$ fixed by position within a scale
(Appendix~\ref{app:arch}). At each distance we take the shortest schedule
meeting Eq.~\eqref{eq:rf-rule} plus two margin blocks (3.7M parameters at
$\dd = 3$, 10.7M at $\dd = 15$, and 14.1M at $\dd = 31$; Table~\ref{tab:arch}).
Because each coarser scale doubles the spatial stride, both depth and scale
count grow logarithmically with $\dd$ [Fig.~\ref{fig:architecture}(a)]. By
contrast, a full-resolution unit-dilation stack (as in
Cascade~\cite{gu2026scalable}) grows linearly with $\dd$, requiring 16 blocks
versus 11 and 2.5 times the compute per shot at $\dd = 15$
[Fig.~\ref{fig:architecture}(b)] while decoding no better at $\dd = 5$ to 9
(Table~\ref{tab:flat}).

Because all parameter tensors are independent of grid size and
each larger schedule extends the previous one by appending blocks or scales,
this backbone grows directly across distances in Sec.~\ref{sec:g-training}.

\subsection{Progressive growth and training}\label{sec:g-training}\label{sec:g-growth}

We train the decoder on the binary cross-entropy of every logical
representative that survives each shot,
\begin{equation}
  \mathcal{L} = \frac{1}{|\mathcal{V}|}\sum_{(n,r) \in \mathcal{V}}
    \ell_{\mathrm{BCE}}(p_{n,r}, y_{n,r}),
  \label{eq:fixed-obj}
\end{equation}
where $\mathcal{V}$ pairs each shot $n$ with its intact representatives $r$,
$p_{n,r}$ is the predicted flip probability, and $y_{n,r}$ is the true flip.
Shots with heavy loss thus contribute fewer terms without being discarded. We minimize $\mathcal{L}$ using AdamW~\cite{loshchilov2019decoupled} (weight
decay $0.003$).

\begin{figure*}[tbp]
  \centering
  \includegraphics[width=\textwidth]{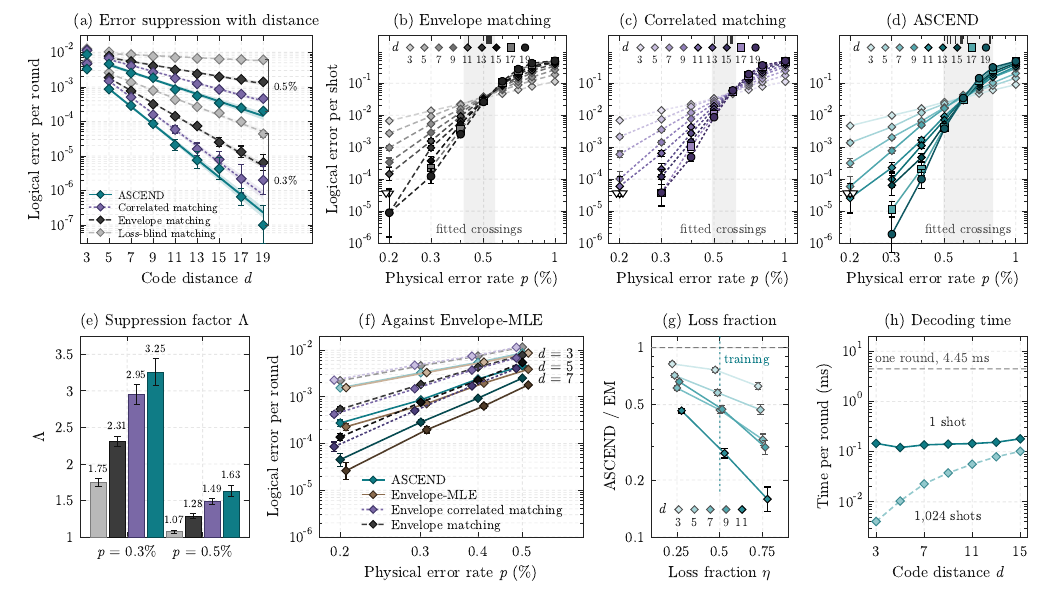}
  \caption{\textbf{Accuracy across code distances under uniform circuit-level
  noise.} All decoders run on identical shots of $T = \dd$ rounds.
  (a)~Per-round logical error $\eL$ with exponential fits over $\dd = 5$ to
  19 (95\% bands). (b-d)~Per-shot logical error $\ler$ of envelope
  matching, envelope correlated matching, and ASCEND, $\dd = 3$ to 19, with open triangles for 95\% upper bounds where no error occurred. (e)~Suppression factors $\Lambda$ of the fits in (a). (f)~$\eL$ at $\dd = 3$ to 7, Envelope-MLE shifted right and envelope correlated matching left for legibility. (g)~Error ratio of ASCEND to envelope matching at $p = 0.005$. (h)~Inference time per round on one GPU. Error bars: 95\% intervals.}
  \label{fig:accuracy}
\end{figure*}

Each decoder at $\dd > 3$ is initialized from a $\dd - 2$ checkpoint via a
function-preserving growth map
$\theta_{\dd}^{(0)} = \mathcal{G}_{\dd-2 \to \dd}(\theta_{\dd-2})$~\cite{chen2016net2net,wei2016network}:
shared tensors copy verbatim, while newly appended residual
outputs~\cite{zhang2019fixup} and newly opened coarse-to-fine return projections
are zero-initialized so $\Phi_i \equiv 0$ initially. All parameters are then
trained jointly on fresh online simulated shots after a brief low-rate curriculum ($p = 0.001$ to 0.003), remaining at $p = 0.005$ to maximize the density of logical failures per sample. An automated controller steps down the learning rate upon statistically confirmed validation plateaus and stops when paired testing on $10^6$ fresh shots rules out further gain, while growth to $\dd + 2$ branches early once a
checkpoint passes a paired non-inferiority test against envelope matching.
Optimizer settings, schedules, and run budgets are given in
Appendix~\ref{app:training}.

\subsection{Results}\label{sec:g-results}

\paragraph*{Accuracy across distances.}\label{sec:r-accuracy}
From $\dd = 3$ to 19, ASCEND achieves lower logical
error rates than envelope matching on identical shots, with the margin widening
with distance [Fig.~\ref{fig:accuracy}(a)]. At the training rate $p = 0.005$,
the paired error ratio of ASCEND to envelope matching falls from 0.75 at
$\dd = 3$ to 0.15 at $\dd = 19$.

This widening margin reflects a steeper exponential suppression of logical
errors with distance [Fig.~\ref{fig:accuracy}(e)]. Exponential fits of the
form $\eL \propto \Lambda^{-(\dd+1)/2}$ over $\dd = 5$ to 19 at $p = 0.003$
give an error-suppression factor $\Lambda = 3.25$ for
ASCEND, against 2.31 for envelope matching and 1.75 for loss-blind matching. The fit is insensitive to the distance range (Appendix~\ref{app:stats}).

Envelope plus correlated matching (Sec.~\ref{sec:s-metrics}) narrows this margin
without closing it. At $p = 0.005$ it lowers the logical error rate to 0.33
times that of envelope matching at $\dd = 19$,
reaching $\Lambda = 2.95$ at $p = 0.003$
[Fig.~\ref{fig:accuracy}(a,~e)]. ASCEND nonetheless outperforms envelope
correlated matching in every evaluated regime with sufficient error counts: at
$p = 0.005$ its paired error ratio falls from 0.76 at $\dd = 3$ to 0.44 at
$\dd = 19$.

Against the integer-programming reference Envelope-MLE~\cite{liu2026achieving}
on the same shots and inputs, ASCEND shows no statistically resolved
difference at $\dd = 3$, whereas Envelope-MLE incurs 15 to 18\% fewer errors
at $\dd = 5$ and 28 to 42\% fewer at $\dd = 7$ across $p = 0.002$ to 0.005
[Fig.~\ref{fig:accuracy}(f)].\label{sec:r-optimum} Note that this comparison is
asymmetric across noise rates: Envelope-MLE uses exact weights at each
evaluated $p$, whereas a single ASCEND network trained primarily at
$p = 0.005$ is evaluated across rates without rate-specific fine-tuning, leaving headroom for further accuracy gains at lower $p$.

\paragraph*{Generalization across noise rates and loss fractions.}\label{sec:r-threshold}\label{sec:r-eta}

From quadratic fits to the per-shot logical error rate of each distance,
adjacent-distance curves cross at $p = 0.51\%$ to $0.78\%$ for ASCEND against
$0.43\%$ to $0.54\%$ for envelope matching [Fig.~\ref{fig:accuracy}(b,~d)] and
$0.50\%$ to $0.60\%$ for envelope correlated matching
[Fig.~\ref{fig:accuracy}(c)]. The crossings show that ASCEND generalizes beyond its training distribution ($p = 0.005$).

The margin also grows with the share of loss in the noise. At a fixed total
rate $2p$ we moved the loss fraction $\eta$ of Sec.~\ref{sec:s-noise} away
from the value $1/2$ used in training [Fig.~\ref{fig:accuracy}(g)]. At
$p = 0.005$ and $\dd = 7$, ASCEND incurs 0.61, 0.47, and 0.33 times as many
errors as envelope matching at $\eta = 0.25$, 0.5, and 0.75, and the ratio
falls with $\eta$ at every distance from 3 to 11.

\paragraph*{Loss distance with final-readout loss flags.}\label{sec:r-dloss}
Under circuit-level noise, restoring $\ell_T$ lowers the logical error rate of envelope matching by 2 to 8\% and that of ASCEND by 17 to 29\% [Table~\ref{tab:final-flags}(a)].
Because omitting final-readout flags inherently bounds the achievable loss
distance of any decoder (Appendix~\ref{app:ood}), we evaluate loss-distance
scaling with these flags enabled.

\begin{figure}[tbp]
  \centering
  \includegraphics[width=\columnwidth]{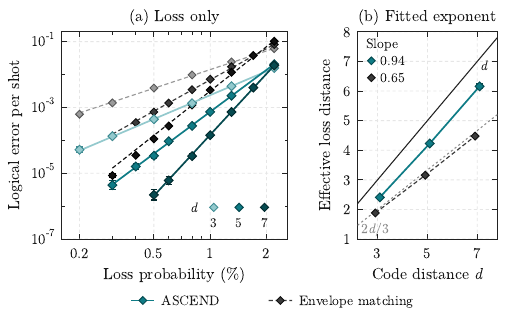}
  \caption{\textbf{Loss distance with the final-readout loss flags.} All
  decoders read these flags, and the ASCEND models were trained with them. (a)~Logical
  error per shot at $\dd = 3$ to 7, fitted as
  $\ler \propto p^{\,d_{\mathrm{eff}}}$ over points with at least 30
  errors. (b)~$d_{\mathrm{eff}}$, its
  slope against $\dd$ (key), and the lines $\dd$ and $2\dd/3$.}
  \label{fig:dloss}
\end{figure}

Following Liu et al.~\cite{liu2026achieving}, where every loss including that
of a final data atom carries a flag, we trained separate ASCEND models with
final-readout flags from $\dd = 3$ to 7 (Appendix~\ref{app:ood}) and compared
them with envelope matching on shots containing only atom loss and misread loss
flags [Fig.~\ref{fig:dloss}]. Fitting the LER as $p^{\,d_{\mathrm{eff}}}$ over $p = 0.002$ to 0.022 yields $d_{\mathrm{eff}} = 2.4$, 4.2, and 6.2 at $\dd = 3$, 5, and 7 for ASCEND, compared with 1.9, 3.2, and 4.5 for envelope matching. Across this range, $d_{\mathrm{eff}}$ increases at a slope of 0.94 per unit of distance for ASCEND versus 0.65 for envelope matching, approaching the optimal theoretical loss
distance $d_{\mathrm{loss}} = \dd$. Without Pauli
faults to drive cross-basis correlations, envelope correlated matching gains
nothing here and is omitted from Fig.~\ref{fig:dloss}.

\paragraph*{What growth transfers.}\label{sec:r-growth}

\begin{figure}[tbp]
  \centering
  \includegraphics[width=\columnwidth]{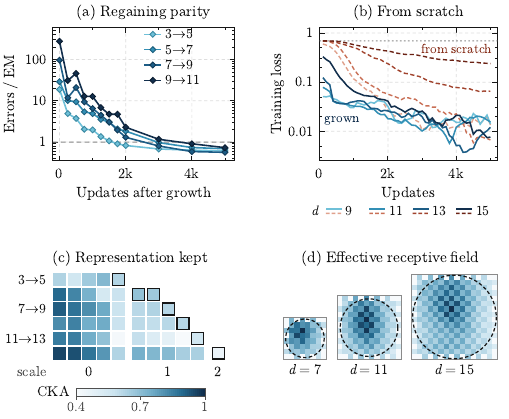}
  \caption{\textbf{What growth transfers.} (a)~Error ratio to envelope
  matching after growth. (b)~Training loss, grown from $\dd - 2$ or
  from scratch, $\dd = 9$ to 15 (dotted: $\ln 2$).
  (c)~CKA of each block's features after growth and late in training. (d)~Input gradient of a central output
  (dashed: 90\% radius).}
  \label{fig:growth}
\end{figure}

Progressive growth accelerates target-distance adaptation and avoids the
cold-start plateaus of random initialization [Fig.~\ref{fig:growth}(a,~b)].
After expansion at $\dd = 5$ to 11, $\theta_{\dd}^{(0)}$ overtakes envelope
matching within 1{,}750 to 4{,}000 updates. In a matched 5{,}000-update
comparison (Appendix~\ref{app:t-runs}), every grown model drops below training
loss 0.1 within 800 updates, whereas training from scratch stalls progressively
longer, taking 3{,}400 updates at $\dd = 13$ and remaining at 0.24 at $\dd = 15$.

During fine-tuning, shallow blocks retain their feature geometry while deeper
layers expand spatial reach [Fig.~\ref{fig:growth}(c,~d)]. From $\dd = 7$
onward, the first block keeps a linear CKA~\cite{kornblith2019similarity} of
0.82 to 0.99 with its pre-growth features, whereas the last fine-scale block
drops to 0.41 to 0.76 (comparable to appended blocks). Resetting only the first
block still multiplies error by 67 to 400 at $\dd = 7$ to 11 because deeper
layers co-adapt to its rotated coordinates (Appendix~\ref{app:t-inside}).
Concurrently, the effective receptive field~\cite{luo2016understanding} (90\%
input-gradient radius) grows from 4.0 to 15.6 lattice units across $\dd = 3$ to
15, spanning half to two thirds of $(4\dd - 3)/2$. Multi-scale hierarchy and
progressive growth thus scale global decoding across distances while preserving
the temporal causality needed for streaming in Sec.~\ref{sec:streaming}.

\section{Streaming decoding without memory modules}\label{sec:streaming}

To track the logical frame continuously with bounded memory, window decoders
commit decisions on overlapping cores of $c$ rounds using $b$ lookahead buffer
rounds~\cite{skoric2023parallel,tan2023scalable}. When a neural window decoder
composes core decisions by parity~\cite{zhang2026learning}, neighboring cores
must agree on which side owns events near their shared seam, an ambiguity
compounded by delayed atom-loss flagging. Rather than carrying a learned
recurrent state, ASCEND extends its causal backbone to arbitrary record lengths through two mechanisms: translation-invariant causal windows executed via fixed ring buffers (Sec.~\ref{sec:st-windows}), and a seam-consistency objective that aligns adjacent cores across atom-loss gaps (Sec.~\ref{sec:st-consistency}).

\subsection{Causal window streaming}\label{sec:st-method}\label{sec:st-windows}\label{sec:st-exact}

\begin{figure}[tbp]
  \centering
  \includegraphics[width=\columnwidth]{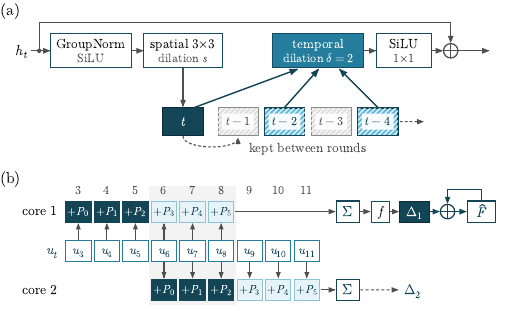}
  \caption{\textbf{Ring buffer and frame head of the streaming decoder.}
  (a)~A residual block with $\delta = 2$ at round $t$. Only the
  temporal convolution reads earlier rounds. (b)~The frame head at $\dd = 3$. Each
  summary $u_t$ is computed once and feeds, with the offset embedding $P_m$,
  every window that contains round $t$ (core solid, buffer pale). A complete
  window gives one bit $\Delta$, XORed into the running frame $\hat{F}$.}
  \label{fig:streaming}
\end{figure}

Because the backbone is strictly causal, its round-$t$ features depend only on
the $R$ rounds up to $t$ (Sec.~\ref{sec:g-network}). We partition the stream
into consecutive $c$-round cores, with core $k$ starting at $t_k = kc$ (so $K$
cores span $T = Kc - 1$ syndrome rounds), and decide each core using $b$
lookahead buffer rounds with $c = b = \dd$ [Fig.~\ref{fig:setting}(a)].
Unlike standard window decoders that bracket each core with both left and right
buffers and re-evaluate every window from scratch (processing each round three
times for $c = b = \dd$~\cite{zhang2026learning}), ASCEND needs no explicit
left buffer. Its causal receptive field automatically supplies $R - 1$ rounds
of left context, so one causal pass serves all windows and evaluates each round
once [Fig.~\ref{fig:streaming}(b)].

The frame head summarizes round-$t$ features into a four-component vector $u_t$
(mean and maximum over detectors touching the canonical representative and over
all detectors) and sums offset-embedded terms across the core and buffer,
\begin{equation}
  z_k = f\Bigl(\sum_{m=0}^{c+b-1} g(u_{t_k+m},\, m)\Bigr),
  \label{eq:frame-head}
\end{equation}
where $f$ is a two-layer perceptron and $g$ adds a learned relative-offset
embedding $P_m$ before a nonlinearity. This relative offset gives neighboring
cores the positional reference needed to split seam events consistently. 

Each core commits a single bit, $\Delta_k = \mathbb{I}[\sigma(z_k) \ge 1/2]$, without passing boundary defects or learned hidden states to later
windows~\cite{skoric2023parallel,tan2023scalable}. To make interior windows
translation-invariant and independent of $T$, we drop the normalized round
index and running event parity and instead provide round parity $t \bmod 2$
plus binary start and final-readout flags (Table~\ref{tab:tasks}).

At inference, each arriving slice $x_t$ passes through the backbone once: each
temporal convolution reads two past frames from a fixed ring buffer of length
$2\delta^t_i$ [Fig.~\ref{fig:streaming}(a)], while every other layer acts on
round $t$ alone. The head adds the round-$t$ term of
Eq.~\eqref{eq:frame-head} to a running sum for each open core
[Fig.~\ref{fig:streaming}(b)], with at most
two cores open simultaneously when $c = b$. On the last round of a window,
the completed sum yields $z_k$ and $\Delta_k$ updates the running logical
frame, whereas the final readout closes every open core immediately without
waiting for a buffer. Overall, the runtime memory is fixed
independent of $T$, avoids the 4.7- to 5.3-fold recomputation cost of
window-by-window evaluation at $\dd = 3$ to 9, and reproduces finite-window
training exactly (verification and resource counts in
Appendix~\ref{app:executor}).

\subsection{Seam consistency under loss}\label{sec:st-training}\label{sec:st-labels}\label{sec:st-consistency}

Training requires a ground-truth flip label for each core. In simulation, we
read the logical frame $F_t \in \{0,1\}$ after round $t$ directly from the
stabilizer expectation value $\langle L \rangle_t = (-1)^{F_t}$ of the
canonical logical operator $L$ on the simulator's tableau
(Appendix~\ref{app:l-definition}). Because an atom loss is unobserved until a later readout, assigning its flip at the moment of loss would introduce an $\mathcal{O}(p)$ ambiguity per seam. We therefore leave $F_t$ undefined while any site of $L$ is vacant or awaits its first post-replacement stabilizer readout, assigning the flip to the first core boundary after $F_t$ is restored. A core label $y_k = F_{t_k+c-1} \oplus F_{t_k-1}$ is defined only when both endpoints are defined. A loss gap straddling a seam therefore leaves both adjacent cores unlabeled individually, yet their union retains a well-defined label $y_{k,k+1}$ whenever its two outer boundaries are defined.

\begin{figure*}[tbp]
  \centering
  \includegraphics[width=\textwidth]{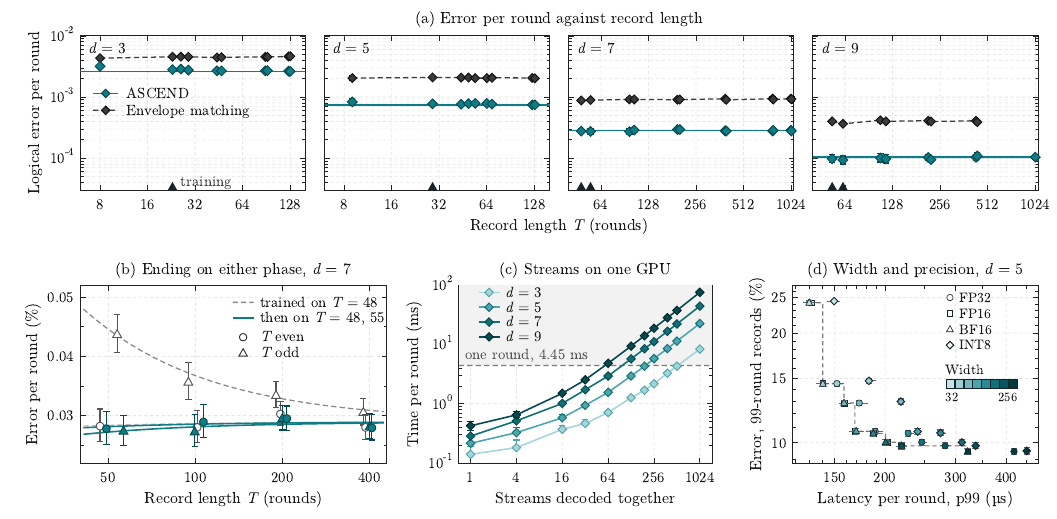}
  \caption{\textbf{Streaming accuracy over long records and real-time
  execution.} Uniform model at $p = 0.003$. (a)~ASCEND and envelope
  matching on identical records, plus ASCEND alone at 1{,}025 rounds for
  $\dd = 9$. (b)~Alternating 48- and 55-round training removes the offset on records that end on an odd round. (c)~Execution time per round on one GPU. (d)~Error of 99-round records against the latency per round at $\dd = 5$, for networks of eight widths run in four arithmetic precisions.}
  \label{fig:stream-results}
\end{figure*}

Because $\hat{y}$ is the parity of all core decisions, any near-seam event must
be owned by exactly one side. Under Pauli noise, shared weights
suffice~\cite{zhang2026learning}, whereas delayed atom loss creates symmetric
ties that drive both cores toward probability $1/2$ and cause an irreducible
$\mathcal{O}(\dd p^2)$ disagreement rate per seam that longer buffers cannot
remove. Supervising multi-core parities destabilizes this symmetric tie once
the effective parity-loss coupling exceeds unity (local Hessian analysis in
Appendix~\ref{app:l-hessian}). We therefore train with the three-term objective
\begin{align}
  \mathcal{L}_{\mathrm{stream}}
  &= \frac{1}{|\mathcal{K}|}\sum_{k \in \mathcal{K}} \ell_{\mathrm{BCE}}(p_k, y_k)
     \nonumber\\
  &\quad + \frac{\lambda_{\mathrm{pair}}}{|\mathcal{P}|}\sum_{(k,k+1) \in \mathcal{P}}
     \ell_{\mathrm{BCE}}(p_{k \oplus (k+1)}, y_{k,k+1}) \nonumber\\
  &\quad + \lambda_{\mathrm{rec}}\,\ell_{\mathrm{BCE}}(p_{\mathrm{rec}}, y),
  \label{eq:stream-obj}
\end{align}
where $p_k = \sigma(z_k)$, $p_{k \oplus (k+1)}$ is the probability that
adjacent cores disagree, $p_{\mathrm{rec}}$ is the chained whole-record parity
probability, $\mathcal{K}$ and $\mathcal{P}$ index defined cores and pairs, and
$(\lambda_{\mathrm{pair}}, \lambda_{\mathrm{rec}}) = (0.5, 1)$. 

The per-core term supervises individual frame updates, the pair term bridges loss gaps, and the whole-record term supplies the coupling needed to break seam ties. At
$\dd = 3$, dropping the whole-record term raises record error by 10 to 22\%,
whereas training with it alone leaves the intermediate running frame no better
than chance. We train streaming models online at $p = 0.003$ on 23- to 62-round
records for $\dd = 3$ to 9 (Table~\ref{tab:tasks}. Training schedules and
ablations in Appendix~\ref{app:l-training}).

\subsection{Results}\label{sec:st-results}

\paragraph*{Accuracy and length stationarity.}\label{sec:r-streaming}

The streaming decoder commits each core $b = \dd$ rounds after it ends, yet
it achieves lower logical error rates than envelope matching, an offline
full-record decoder that builds one matching graph over all rounds and decodes
after the final readout [Fig.~\ref{fig:stream-results}(a)]. Using integer-core
lengths $T = K\dd - 1$ at $p = 0.003$, we pair the two decoders up to 128 and
129 rounds at $\dd = 3$ and 5, 1{,}028 rounds at $\dd = 7$, and 440 rounds at
$\dd = 9$. Across these matched records, the streaming decoder reduces the
per-round logical error rate to 0.24 to 0.74 times that of envelope matching,
with the margin widening with distance. Moreover, its per-round error rate
stays constant as the record lengthens: at $\dd = 7$ it remains between 0.027
and 0.030\% up to 1{,}028 rounds (about 19 times its longest training record), and at $\dd = 9$ (extended for ASCEND alone) between 0.0094 and
0.0109\% up to 1{,}025 rounds (over 16 times its longest training record).

Notably, training on records of a single length can leave an offset on records that
end in the other phase of the measurement schedule
[Fig.~\ref{fig:stream-results}(b)]. The $\dd = 7$ model trained only on
48-round records incurred an additional 0.80\% whole-record error rate on
records ending on an odd round, whose final phase it had never seen. A further
30{,}000 updates alternating between 48- and 55-round records removed this
offset, whereas the $\dd = 3$ and 5 decoders exhibit no such phase offset.

\paragraph*{Real-time latency and precision trade-offs.}\label{sec:r-realtime}
Single-stream execution fits comfortably within the 4.45\,ms neutral-atom
cycle~\cite{bluvstein2026faulttolerant} [Fig.~\ref{fig:stream-results}(c)]. On
one NVIDIA A800 GPU across $\dd = 3$ to 9, our compiled single-precision
executor averages 0.14 to 0.42\,ms per round (0.19 to 0.50\,ms at the 99th
percentile) and serves 512 down to 32 concurrent streams within one cycle.
Interior frame updates lag by $b = \dd$ rounds, whereas the final readout
$\hat{y}$ finishes within one last-round pass (0.17 to 0.48\,ms).
Reducing network width or precision further trades accuracy for speed
[Fig.~\ref{fig:stream-results}(d)]. At $\dd = 5$ and $p = 0.003$, widths of
32 to 256 channels span 130 to 450\,$\mu$s per round (99th percentile) and
9.5 to 24\% error on 99-round records. Half precision lowers 256-channel
latency from 419 to 321\,$\mu$s at matched aggregate error, whereas
post-training 8-bit integer inference is 18 to 129\,$\mu$s slower across all
widths on this implementation (Appendix~\ref{app:executor}). This
sub-millisecond causal backbone directly enables round-by-round
atom-replacement control in Sec.~\ref{sec:control}.

\section{The decoder as a controller of atom replacement}\label{sec:control}

\subsection{Physical replacement trade-off}\label{sec:c-tradeoff}

Because ASCEND's causal streaming backbone operates at sub-millisecond
per-round latency, well below neutral-atom cycle times, the same network can
guide round-by-round mid-circuit atom replacement. The period $P$ between
replacements of a data site trades the cost of each replacement against the
time a lost atom remains missing. A replacement exchanges the roles of a data
atom and an ancilla midway through a round. It adds no gates and preserves the
minimum weight of a logical error, yet increases the multiplicity of
minimum-weight fault combinations. Under Pauli faults alone, replacing every site every round (the Mid-SWAP circuit of Ref.~\cite{liu2026achieving} with $P = 1$) raises the per-round error of matching at $\dd = 5$ by about a factor of 1.7 relative to $P = 48$. Replacing less often leaves a lost atom missing until its next replacement, corrupting every check on the empty site in the meantime. With loss included, envelope matching at $\dd = 5$ reaches its lowest per-round error at $P = 2$, whereas loss-blind matching still prefers $P = 1$. How effectively a decoder exploit loss information therefore shifts the optimal period alongside the noise.

Physical replacement overheads sharpen both sides of this trade-off. All atoms
replaced in round $r$ move by a common displacement, with each atom-moving
step shifting one rectangular product set of rows and columns. If $n_r$ steps
partition the replaced sites (three steps for replacing all sites
synchronously), round $r$ lasts $t_r = t_{\mathrm{round}} + n_r t_{\mathrm{step}}$.
Every extra step extends array-wide idle loss and dephasing, while each replacement
subjects both swapped atoms to trap hand-off loss, dephasing, and heating,
alongside ancilla transport loss and readout crosstalk on data atoms. We parameterize these mechanisms with three composite literature sets
(Rb~2025, Rb~2026, and Yb~2025) (Appendix~\ref{app:n-hardware}). Rb~2025 builds on the 2025 zoned rubidium
experiment~\cite{bluvstein2026faulttolerant}, Rb~2026 projects a 2026 CZ benchmark~\cite{evered2026highfidelity} into the same cycle, and Yb~2025 combines 2023-2025 ytterbium parameters~\cite{muniz2025highfidelity,muniz2025repeated,norcia2023midcircuit}
with two from a 2026 system~\cite{atomcomputing2026quantum}. All three sets
approximate $Z$-dominated CZ Pauli errors as depolarizing. With ASCEND at $\dd = 3$ to 7, the
preferred periodic schedule differs across the modeled
regimes~\cite{baranes2026leveraging}: $P = 2$ to 4 on the two Rb sets and
$P = 1$ or 2 on Yb~2025.

A neural decoder is well suited to resolve this trade-off: it adapts directly
to complex environmental noise without hand-crafted error models, and its
internal representations can localize likely vacancies from syndrome patterns
before a measurement flags them. This motivates co-designing decoding and
control to match the closed-loop protocol to each noise regime. Extending
syndrome-rule~\cite{nishio2026qubit} and
learned-loss~\cite{wang2026aienabled} proposals, we add a causal per-site
vacancy head to the streaming backbone and threshold its calibrated posterior
to trigger round-by-round Mid-SWAP replacements.

\subsection{Closed-loop vacancy control}\label{sec:c-method}\label{sec:c-head}\label{sec:c-loop}\label{sec:c-training}

The controller builds on the streaming backbone of Sec.~\ref{sec:streaming}
with three adaptations (Table~\ref{tab:tasks}). First, each slice $x_t$ adds
per-site atom ages, post-replacement readout indicators (whose flags report on
outgoing data atoms), and noisy final-readout flags. Second, each core reads the previous core's committed bit $\Delta_{k-1}$ through a three-state embedding ($\{\text{none}, 0, 1\}$). This single discrete bit acts solely as a seam tie-breaker across irregular replacement schedules, and gives similar accuracy in the tested $\dd = 3$ ablation without inter-core conditioning (Fig.~\ref{fig:ablation}). Third, the frame head evaluates every logical representative so closed-loop records can be scored on the first intact representative at final readout.

\begin{figure}[tbp]
  \centering
  \includegraphics[width=\columnwidth]{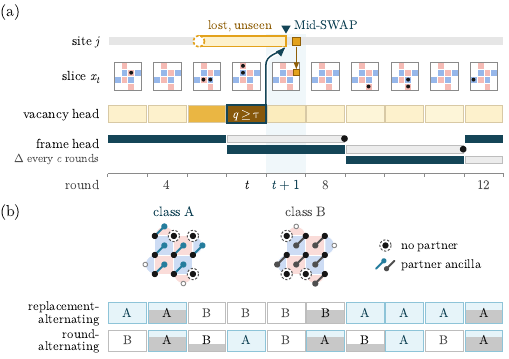}
  \caption{\textbf{Replacement driven by the decoder (schematic, $\dd = 3$).}
  (a)~One data site. Its posterior reaches $\tau$ after round $t$, and a
  Mid-SWAP replaces it in round $t+1$, whose slice carries the replaced
  atom's loss flag. (b)~Measurement-order classes and round schedule under
  periodic replacement at $P = 4$ (grey fill: share of sites replaced).}
  \label{fig:loop}
\end{figure}

To infer missing atoms without delay, a causal vacancy head reads the fused
round-$t$ features (which already summarize the last $R$ rounds) through an
unpadded $2\times2$ convolution over the check neighborhood touching each data
site $j$, a nonlinearity, and a pointwise projection to produce a logit
$z^{\mathrm{vac}}_{t,j}$ [Fig.~\ref{fig:setting}(c)]. Platt
scaling~\cite{platt1999probabilistic} fitted on held-out open-loop records
calibrates these logits into per-site posteriors,
\begin{equation}
  q_{t,j} = \sigma\!\bigl(\alpha\, z^{\mathrm{vac}}_{t,j} + \beta\bigr).
  \label{eq:vacancy-head}
\end{equation}
allowing one fixed threshold $\tau$ to transfer across schedules. The two heads
share each round-by-round executor pass (Sec.~\ref{sec:st-exact}) at rates
matched to their roles [Fig.~\ref{fig:loop}(a)]: because an unreplaced vacancy
corrupts its incident checks every round, the vacancy head emits $q_t$
immediately after round $t$, whereas the frame head accumulates
Eq.~\eqref{eq:frame-head} and commits $\Delta_k$ every $\dd$ rounds with a
$\dd$-round lookahead buffer ($c = b = \dd$).

After round $t$, the controller requests replacements for all sites with
$q_{t,j} \ge \tau$ together with a scheduled base set $\mathcal{B}_{t+1}$
[Eq.~\eqref{eq:task-loop}], applying a two-round per-site cooldown until the
executed readout enters the input. Under the one-round feedback delay of
Sec.~\ref{sec:s-observation}, requested sites undergo Mid-SWAP in round $t+1$
with their partner ancillas from the round's first CZ layer. The outgoing data
atom is measured at the end of round $t+1$, feeding its loss flag and reset age
into $x_{t+1}$ to close the loop [Fig.~\ref{fig:loop}(a)]. 

Whether a request can run in round $t+1$ depends on the measurement order
[Fig.~\ref{fig:loop}(b)]. Two measurement-order classes (class~A and class~B, running the four CZ layers forward and in reverse) each leave a disjoint set of $\dd$ boundary data sites unpaired, deferring requests on unpaired sites by one round [Fig.~\ref{fig:loop}(b)]. Alternating class~A and class~B every round
(round-alternating order, versus flipping only every $P$ rounds in the
replacement-alternating order) ensured every site was reachable within one
extra round and gave the best periodic schedule in every Rb screen. Therefore, all
triggered policies use round-alternating order. 

\begin{figure}[tbp]
  \centering
  \includegraphics[width=\columnwidth]{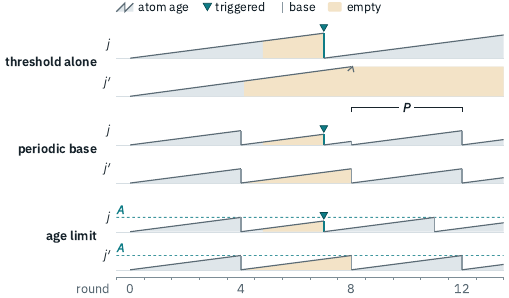}
  \caption{\textbf{Replacement policies (schematic).} Age of the atom at two
  data sites, in rounds since its last replacement, under a threshold alone, a
  periodic base with $P = 4$, and an age limit with $A = 4$. The vacancy at $j$
  is found and replaced in round 7, as in Fig.~\ref{fig:loop}(a), and the
  vacancy at $j'$ is missed. Shaded: rounds in which the site is empty.}
  \label{fig:policies}
\end{figure}

Finally, the base set $\mathcal{B}_{t+1}$ in Eq.~\eqref{eq:task-loop} defines
how each policy clears vacancies missed by the vacancy head
[Fig.~\ref{fig:policies}]. A threshold alone leaves a missed vacancy until the head detects it. A periodic-base policy $(P, \tau)$ replaces all sites every $P$ rounds, bounding a missed vacancy's lifetime at about $P$ rounds. An age-limit policy $(\tau, A)$ applies this bound per site, replacing an atom once it reaches age $A$ so that any triggered replacement resets the count. Because extra atom-moving steps
lengthen the round (Sec.~\ref{sec:c-tradeoff}), an age-triggered replacement
may wait up to two rounds to batch with existing moves, whereas
vacancy-triggered requests never wait.

\begin{figure*}[tbp]
  \centering
  \includegraphics[width=\textwidth]{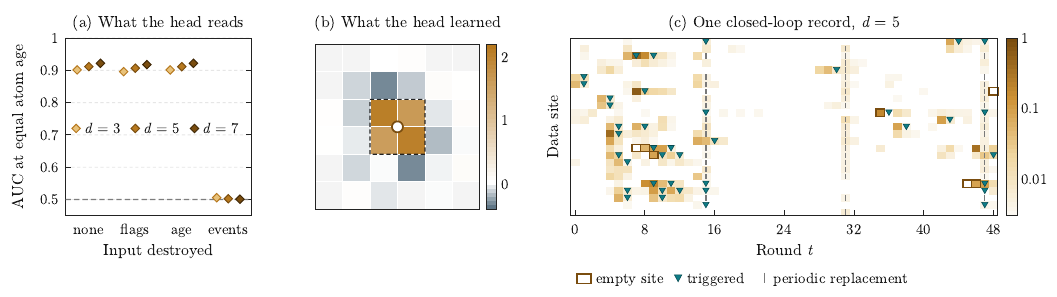}
  \caption{\textbf{How the network recognizes a vacancy.} Rb~2026.
  (a)~ROC AUC within groups of equal atom age on open-loop records
  with $P = 8$, with each input destroyed in turn (dashed: chance). (b)~Mean
  change of $z^{\mathrm{vac}}_{t,j}$ at $\dd = 5$ when one detection event of
  the last three rounds is deleted, by cell around the site (circle; dashed
  square: the check neighborhood $\mathcal{N}(j)$). (c)~$q_{t,j}$ (log scale)
  in one closed-loop record under $(16, 0.02)$.}
  \label{fig:vacancy}
\end{figure*}

We train one network per distance and parameter set in open loop over 16
replacement schedules (including random and simulated triggered replacements)
using
\begin{equation}
  \mathcal{L}_{\mathrm{ctrl}} = \mathcal{L}_{\mathrm{stream}}
  + \frac{\lambda_{\mathrm{vac}}}{T \dd^2}\sum_{t=0}^{T-1}\sum_{j=1}^{\dd^2}
    \ell_{\mathrm{BCE}}\!\bigl(\sigma(z^{\mathrm{vac}}_{t,j}), v_{t,j}\bigr),
  \label{eq:ctrl-loss}
\end{equation}
where $v_{t,j} = 1$ marks an empty data site at the end of round $t$ and
$\lambda_{\mathrm{vac}} = 0.2$. Vacancy supervision updates the shared
backbone while the frame head receives logical supervision alone. After Platt
calibration, the open-loop model transfers directly to closed-loop control
without reinforcement learning or iterative retraining. Policy parameters
$(\tau, P, A)$ are screened on selection seeds and evaluated on independent
confirmation seeds (fixed in advance at $\dd = 7$ in Rb~2026) under a
one-round feedback delay against the best periodic schedule ($P = 1$ to 16),
an oracle trigger, and two local rule-based triggers (syndrome-count and
logistic regression). Every executed replacement incurs its full physical time
and error cost, and records are scored on the first logical representative
intact at final readout (canonical ratios for headline policies differ by at
most 0.02, details in Appendix~\ref{app:closedloop}).

\subsection{Results}\label{sec:c-results}

\paragraph*{How the network finds a vacancy.}\label{sec:c-interp}

Because a lost data atom carries no flag until readout, the vacancy head infers
it from elevated firing in its incident check neighborhood $\mathcal{N}(j)$
[Fig.~\ref{fig:vacancy}(a)]. On open-loop Rb~2026 records, within
groups of equal atom age, it separates empty from occupied sites with ROC AUC
0.90 to 0.92 at $\dd = 3$ to 7. Shuffling detection events destroys this
separation, while shuffling loss flags or fixing age barely changes it. To distinguish a vacancy from an adjacent Pauli fault, the head reads beyond
$\mathcal{N}(j)$ [Fig.~\ref{fig:vacancy}(b)]. At $\dd = 5$, a detection event
inside $\mathcal{N}(j)$ raises $z^{\mathrm{vac}}_{t,j}$ by 1.90 on average,
whereas one in the surrounding ring of checks lowers it by 0.13, discounting
edge Pauli faults that flip checks on both sides of the boundary. In
Fig.~\ref{fig:vacancy}(c), a vacancy starting in round 7 crosses $\tau$ in
round 8 and is replaced in round 9, six rounds ahead of the periodic base.

\begin{figure}[tbp]
  \centering
  \includegraphics[width=\columnwidth]{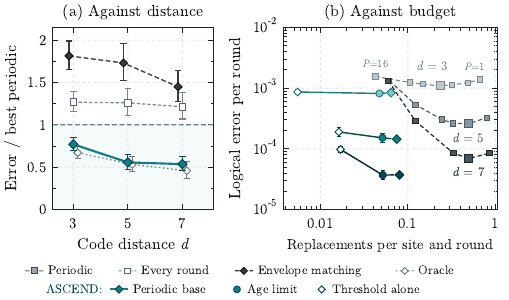}
  \caption{\textbf{Closed-loop versus periodic replacement in Rb~2026.}
  (a)~Per-round logical error $\eL$ relative to the best periodic schedule at
  each $\dd$, for confirmed policies [$(16, 0.02)$ at $\dd = 3$, 7 and
  $(16, 0.05)$ at $\dd = 5$] and envelope matching on identical records at its
  own best period.
  (b)~$\eL$ versus budget for $P = 1$ to 16 and preset policies, $\dd = 3$ to 7.}
  \label{fig:gains}
\end{figure}

\begin{figure*}[tbp]
  \centering
  \includegraphics[width=0.85\textwidth]{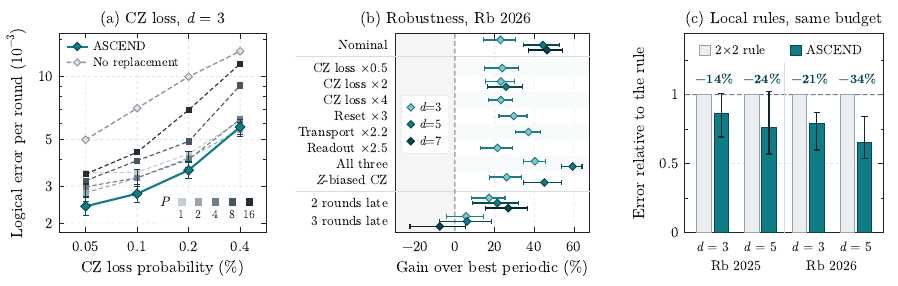}
  \caption{\textbf{Operating regime of on-demand replacement.} (a)~Rb~2025 (CZ
  loss 0.1\%), selection seeds. (b)~Gain of the confirmed policies over the
  best periodic schedule, with model and policy fixed at the nominal parameter
  set. (c)~Matched budgets within 10\%, count
  and logistic rules pooled.}
  \label{fig:limits}
\end{figure*}

\paragraph*{Gains against periodic replacement.}\label{sec:c-gains}

We evaluate closed-loop performance first under the projected Rb~2026 set, then
under the higher-loss Rb~2025 and Yb~2025 regimes. In Rb~2026, vacancy-guided
replacement with a one-round feedback delay cuts $\eL$ by 23 to 46\% relative
to the best periodic schedule across $\dd = 3$ to 7 at 15 to 27\% of its
replacement budget [Fig.~\ref{fig:gains}(a,~b)]. This halves empty-site
occupancy (0.85--0.93\% down to 0.45--0.49\%) and captures 70 to 95\% of a
one-round-late oracle's gain. Without replacement, $\eL$ rises 2-fold at
$\dd = 3$ and 61-fold at $\dd = 7$. Periodic replacement peaks at $P = 2$ to 4, where envelope matching shares the same optimal periods but incurs 1.81, 1.73, and 1.45 times ASCEND's error [Figs.~\ref{fig:gains}(a) and~\ref{fig:em-period}].

Clearing missed vacancies requires a periodic or age-bounded fallback: either
recovers nearly the full confirmed gain, whereas thresholding alone helps at
$\dd = 3$ and 5 but degrades $\eL$ by $41 \pm 10\%$ at
$\dd = 7$ [Fig.~\ref{fig:gains}(b)]. As background loss intensifies across
hardware sets, this margin narrows. In Rb~2025, $(8, 0.05)$ lowers $\eL$ by
$12 \pm 2\%$, $14 \pm 3\%$ (pooled over two independent seed sets), and
$17 \pm 5\%$ at $\dd = 3$, 5, and 7 (budgets 0.13--0.15 versus 0.23--0.50). In
Yb~2025, where ancilla readout removes 0.9\% of data atoms per round, frequent
vacancies still favor $P = 1$ or 2 (Appendix~\ref{app:cl-more}).

\paragraph*{Operating regime of on-demand replacement.}\label{sec:c-limits}

Because a trigger acts only after a vacancy forms, on-demand control pays off
most when atoms are lost between gates rather than during two-qubit gates
[Fig.~\ref{fig:limits}(a)]. In-gate CZ loss damages the code before end-of-round
feedback can act: in Rb~2025 at $\dd = 3$, triggered control beats periodic
replacement up to 0.2\% CZ loss and vanishes at 0.4\% (roughly twice the
calibrated 2025 rate~\cite{bluvstein2026faulttolerant}). Even an onset oracle
reaches only about 0.7 times the best periodic error in Rb~2025 (versus 0.34 to
0.55 times without CZ loss), whereas halving CZ loss in Rb~2026 lowers that
ceiling to 0.40 to 0.61 times.

Returning to Rb~2026, closed-loop gains survive both parameter mismatch and
spatial inhomogeneity without retraining. With nominal model and policy fixed,
$(16, 0.02)$ at $\dd = 3$ retains 22 to 40\% gains across eight parameter
perturbations (CZ loss, reset, transport, readout, and CZ $Z$-bias), and
raising reset, transport, and readout errors together lifts the $\dd = 5$ gain
from 44\% to 59\% by penalizing excess periodic moves [Fig.~\ref{fig:limits}(b)];
Rb~2025 policies likewise remain positive under every tested perturbation. Under
spatially nonuniform loss (hot traps or a lossy boundary column, in Appendix~\ref{app:cl-more}), the uniform-trained Rb~2026 policies with a
one-round delay still cut $\eL$ by 22 to 36\% at $\dd = 3$ and 5 using 15 to
29\% of each scenario's best periodic budget, whereas the local rule drops to
5 to 11\% gain [Fig.~\ref{fig:oracle}(c)].

Finally, feedback must act promptly [Fig.~\ref{fig:limits}(b)]. In Rb~2026, a
two-round delay retains 17 to 27\% gain at $\dd = 3$ to 7, while a three-round delay leaves about 6\% at $\dd = 3$ and 5 and none at $\dd = 7$. Within the $\le 4.0$\,ms window between round-$t$ gates and round-$(t+1)$ Mid-SWAP, ancilla shuttling, spin-to-position conversion, and imaging take about
2.7\,ms~\cite{bluvstein2026faulttolerant,bluvstein2024logical}, leaving roughly
1.3\,ms for decoding and move planning, well above the 0.19 to 0.50\,ms
backbone latency (Sec.~\ref{sec:r-realtime}).

\paragraph*{Placement rather than decoding.}\label{sec:c-placement}

The closed-loop gain stems from replacement placement rather than stronger
decoding. At budgets matched within 10\% ($\dd = 3$ and 5), ASCEND outperforms
both count and logistic $2\times2$ local rules in 46 of 48 Rb~2025 settings and
all 26 Rb~2026 settings, cutting median $\eL$ by 14 to 34\%
[Fig.~\ref{fig:limits}(c)], because local rules lack the surrounding check ring
that discounts Pauli faults [Fig.~\ref{fig:vacancy}(b)]. Conversely, at
$\dd = 3$ in Rb~2026, a matched network trained without the vacancy head
achieves virtually identical error on both periodic and closed-loop records.

\section{Discussion and outlook}\label{sec:discussion}

ASCEND shows that one logarithmic-depth, causal convolutional backbone can
unify large-distance loss-aware decoding and streaming without learned
recurrent states or attention. Grown from $\dd = 3$ to 19 with loss flags as an
input channel, it beats envelope and envelope correlated matching from $\dd = 3$ to 19. Translation-invariant windows and
seam consistency make ring-buffer execution identical to finite-window
evaluation, extending feed-forward convolutions to end-to-end streaming with
flat per-round error past 1{,}000 rounds and sub-millisecond
GPU latency.

The same representations turn the decoder into an active controller. Calibrated
on open-loop data, the vacancy head transfers without closed-loop retraining to
beat the best tested periodic schedule under the projected Rb~2026 parameter
set using 15 to 27\% of its replacements, including under tested perturbations
and nonuniform loss at $\dd = 3$ and 5. Cross-regime tests set two co-design
rules: adaptive control pays off more as in-gate CZ loss and readout crosstalk
fall, and feedback must close within two rounds, since a three-round delay
leaves about 6\% at $\dd = 3$ and 5 and no gain at $\dd = 7$. Beyond neutral
atoms, this unified decoding and active-control framework extends naturally to
leakage errors in superconducting processors, particularly erasure errors in
dual-rail qubits.

Two main limitations define the boundary of our current results. First,
training over long temporal horizons remains costly, which
currently limits our streaming runs to $\dd \le 9$. Second, our closed-loop controller has not yet undergone live experimental validation, leaving steady-state calibration and end-to-end closed-loop timing to be verified on a physical processor.

Looking ahead, our next steps focus on hardware acceleration and code
generalization. On the systems side, compiling ASCEND's fixed-width,
feed-forward causal convolutions onto dedicated FPGA
accelerators~\cite{yang2026realtime,yan2026rethink} together with an integrated
move planner provides a direct path toward deterministic, low-latency deployment. On the protocol side, extending causal streaming to high-rate qLDPC codes and fault-tolerant logical circuits~\cite{bonillaataides2025neural} will test this paradigm on more efficient architectures.

\textbf{Note added.} While finalizing this manuscript, we became aware of
independent concurrent work by Staples \textit{et al.}~\cite{staples2026neural},
who also introduce a loss-aware convolutional decoder for qubit loss that
achieves near-MLE accuracy on surface codes and extends to high-rate qLDPC
codes. Whereas their architecture stacks single-resolution 3D
space-time residual convolutions, ASCEND uses a multi-scale, temporally causal
hierarchy that grows progressively with distance. Beyond fixed-length decoding,
we further extend convolutional decoding to streaming without learned recurrent
hidden states and closed-loop co-design of on-demand atom-replacement
protocols.

\appendix

\section{Noise models, parameter sets, and observation details}\label{app:noise}
\begin{table*}[tbp]
  \caption{Main values of the hardware-based parameter sets, per atom unless
  stated. Classes: m measured, d derived, p projected, a assumed, in the order
  of the columns where the sets differ.
  }
  \label{tab:params}
  \centering
  \footnotesize
  \begin{tabular}{lllllp{5.2cm}}
    \toprule
    Quantity & Rb~2025 & Rb~2026 & Yb~2025 & Class & Sources \\
    \midrule
    Round duration without moves, $t_{\mathrm{round}}$ & 4.45~ms & 4.45~ms & 20~ms & m / m / d
      & \cite{bluvstein2026faulttolerant}; Yb reconstructed from \cite{muniz2025repeated} \\
    One atom-moving step, $t_{\mathrm{step}}$ & 0.4~ms & 0.4~ms & 1~ms & d
      & \cite{bluvstein2024logical}; \cite{muniz2025repeated} \\
    CZ Pauli error, $p_{\mathrm{CZ}}$ & $3.0\times10^{-3}$ & $6.0\times10^{-4}$ & $3.0\times10^{-3}$ & d / p / d
      & \cite{bluvstein2026faulttolerant}; \cite{evered2026highfidelity}; \cite{muniz2025highfidelity} \\
    CZ loss, $p^{\mathrm{loss}}_{\mathrm{CZ}}$ & $1.0\times10^{-3}$ & $5.4\times10^{-4}$ & $1.3\times10^{-3}$ & a / p / d
      & span of \cite{evered2023highfidelity,evered2026highfidelity,bluvstein2026faulttolerant}; \cite{evered2026highfidelity}; loss and leakage, \cite{muniz2025highfidelity} \\
    Single-qubit gate error, $p_{1q}$ & $1\times10^{-3}$ & $1\times10^{-3}$ & $5\times10^{-4}$ & m
      & \cite{bluvstein2026faulttolerant}; \cite{atomcomputing2026quantum} \\
    Measurement bit flip, $p_{m}$ & $4.6\times10^{-3}$ & $4.6\times10^{-3}$ & $2\times10^{-3}$ & m
      & \cite{bluvstein2026faulttolerant}; bound from \cite{atomcomputing2026quantum} \\
    Reset error, $p_{\mathrm{reset}}$ & $1\times10^{-3}$ & $1\times10^{-3}$ & $1\times10^{-3}$ & a & --- \\
    Loss during readout, $p^{\mathrm{loss}}_{\mathrm{ro}}$ & $2.4\times10^{-3}$ & $2.4\times10^{-3}$ & 0 & m / m / a
      & \cite{bluvstein2026faulttolerant} \\
    Loss-flag misclassification, $p_{\mathrm{flag}}$ & $1\times10^{-3}$ & $1\times10^{-3}$ & $1\times10^{-3}$ & a & --- \\
    Ancilla transport loss, $p_{\mathrm{tr}}$ & $5\times10^{-3}$ & $5\times10^{-3}$ & $5\times10^{-3}$ & p / p / a
      & between 1\% measured and 0.2\% expected, \cite{bluvstein2026faulttolerant} \\
    Data loss per round from ancilla readout, $p^{\mathrm{xt}}_{\mathrm{loss}}$ & 0 & 0 & $9\times10^{-3}$ & a / a / d
      & \cite{muniz2025repeated} \\
    Vacuum-limited lifetime, $\tau_{\mathrm{vac}}$ & 60~s & 60~s & 30~s & m
      & other apparatus, \cite{chiu2025continuous}; \cite{norcia2023midcircuit,muniz2025repeated} \\
    Data coherence time, $T_2$ & 1.4~s & 1.4~s & 30~s & m / m / d
      & \cite{bluvstein2026faulttolerant}; \cite{muniz2025repeated} \\
    Loss per hand-off (two per moved atom), $p^{\mathrm{loss}}_{\mathrm{ho}}$ & $5\times10^{-4}$ & $5\times10^{-4}$ & $1\times10^{-3}$ & a
      & Rb within the bound of \cite{bluvstein2024logical} \\
    \bottomrule
  \end{tabular}
\end{table*}

\subsection{Uniform circuit-level model}\label{app:n-uniform}

Hadamard and two-qubit gates are followed by depolarizing noise of
strength $p$, and measurements and resets fail with probability $p$. Loss
occurs after every one-qubit operation with probability $p$ and at each
endpoint of a two-qubit gate with probability $p/2$. Gates on a lost atom
are skipped, and the partner of a skipped two-qubit gate receives no error.
The readout misjudges whether an atom is present with probability $p$, and
a lost atom read as present returns a random bit. Idling and transport are
noiseless, and the model has neither correlated loss of both atoms in a
gate nor leakage. We simulate it with a circuit-level simulator built on
Stim~\cite{gidney2021stim}.

In the model of Liu et al.~\cite{liu2026achieving}, Pauli errors act at
$p_{\mathrm{tot}}(1-\eta)$, idle locations included, and loss and readout
errors share $p_{\mathrm{tot}}\eta$. Equal rates give $\eta = 1/2$ and
$p_{\mathrm{tot}} = 2p$. Our model differs from theirs in three respects: it
omits idle noise, misreads a loss flag with probability $p$ in either
direction (compared with $p/2$), and evaluates fixed-length records over
$\dd$ rounds rather than $3\dd$.

\subsection{Hardware-based parameter sets}\label{app:n-hardware}

The controller experiments use a mechanism-level noise model with no cost-free
replacement: each replacement preserves the Mid-SWAP gate order while adding
move and hand-off penalties, an incoming atom lost in transport leaves an
unflagged vacancy, and every extra atom-moving step lengthens the round.
Round $r$ with $n_r$ atom-moving steps lasts
$t_r = t_{\mathrm{round}} + n_r t_{\mathrm{step}}$. A data atom idle for
$\Delta$ is lost, bit-flipped, and phase-flipped with
\begin{align}
  p_{\mathrm{loss}}(\Delta) &= 1 - e^{-\Delta/\tau_{\mathrm{vac}}}, \nonumber\\
  p_{X}(\Delta) &= \tfrac12\bigl(1 - e^{-\Delta/T_1}\bigr),\quad
  p_{Z}(\Delta) = \tfrac12\bigl(1 - e^{-\Delta/T_2}\bigr),
  \label{eq:idle-channels}
\end{align}
for $\Delta = (1-f)\,t_r$ right after the anchor layer, the first CZ layer
of the round (Appendix~\ref{app:cl-control}), before the Mid-SWAPs, and
$\Delta = f\,t_r$ at the readout, so an atom swapped in sees only the second
part.
A CZ on atoms at
temperatures $T_a, T_b$ is followed by two-qubit depolarizing noise of
probability
\begin{equation}
  p_{\mathrm{CZ}}(T_a, T_b) = p_{\mathrm{CZ}} + \epsilon_{\mathrm{th}}
  \Bigl(\frac{T_a + T_b}{2T_{\mathrm{ref}}} - 1\Bigr)
  \label{eq:cz-thermal}
\end{equation}
and loses each atom with $p^{\mathrm{loss}}_{\mathrm{CZ}}$. An atom whose
partner is missing receives the single-atom marginal, $X$, $Y$, $Z$ each
with $4p_{\mathrm{CZ}}/15$. A single-qubit gate adds depolarizing noise
$p_{1q}$ and loss $p^{\mathrm{loss}}_{1q}$, a measurement flips with $p_m$, a
reset with $p_{\mathrm{reset}}$, a measured atom is lost with
$p^{\mathrm{loss}}_{\mathrm{ro}}$, and a flag is misread with
$p_{\mathrm{flag}}$. Each round, ancilla readout flips every data atom with
$p^{\mathrm{xt}}_{Z}$ and $p^{\mathrm{xt}}_{X}$ and loses it with
$p^{\mathrm{xt}}_{\mathrm{loss}}$, and each fresh ancilla is lost in
transport with $p_{\mathrm{tr}}$. Both atoms of a replacement pass two
hand-offs, each with loss $p^{\mathrm{loss}}_{\mathrm{ho}} + B(U_{\mathrm{ho}}, T)$
and phase flip $p^{Z}_{\mathrm{ho}}$, and a held atom is lost with
$B(U, T)$ per round, where
\begin{equation}
  B(U, T) = e^{-u}\bigl(1 + u + u^2/2\bigr),\qquad u = U/k_B T,
  \label{eq:boltzmann-tail}
\end{equation}
is the share of a three-dimensional harmonic thermal state above the depth
$U$. A fresh atom starts at $T_{\mathrm{cool}}$, and its temperature rises
by $\Delta T_{\mathrm{round}}$ per round, by a factor $1 + \gamma$ per CZ,
and by $\Delta T_{\mathrm{ho}}$ and $\Delta T_{\mathrm{move}}$ per hand-off
and move.
Tables~\ref{tab:params} and~\ref{tab:params2} list all values as measured,
derived, projected, or assumed.

\begin{table}[tbp]
  \caption{Further values of the hardware-based parameter sets. Rb~2026 equals Rb~2025 except in $\epsilon_{\mathrm{th}}$ and $T_{\mathrm{ref}}$. Sources: $T_1$ and $p^{\mathrm{xt}}$ of Rb~\cite{chiu2025continuous}; $p^{\mathrm{xt}}_Z$ of
  Yb~\cite{muniz2025repeated}; $\epsilon_{\mathrm{th}}$
  \cite{tsai2025benchmarking,evered2026highfidelity,muniz2025highfidelity};
  $T_{\mathrm{ref}}$ and $T_{\mathrm{cool}}$ of Rb~\cite{evered2023highfidelity};
  $\Delta T_{\mathrm{round}}$~\cite{schymik2021single}; $\gamma$ and
  $\Delta T_{\mathrm{move}}$ of Rb~\cite{bluvstein2022quantum};
  $\Delta T_{\mathrm{ho}}$ of Rb~\cite{wang2026fast}; $p^{Z}_{\mathrm{ho}}$
  within the bound of~\cite{bluvstein2024logical}.}
  \label{tab:params2}
  \centering
  \footnotesize
  \begin{tabular}{llllc}
    \toprule
    Quantity & Rb~2025 & Rb~2026 & Yb~2025 & Class \\
    \midrule
    $T_1$ & 12.6~s & 12.6~s & $\infty$ & m / m / a \\
    $p^{\mathrm{xt}}_{Z}$ & $4.0\times10^{-4}$ & $4.0\times10^{-4}$ & $2.5\times10^{-3}$ & d \\
    $p^{\mathrm{xt}}_{X}$ & $4.7\times10^{-4}$ & $4.7\times10^{-4}$ & 0 & d / d / a \\
    $p^{Z}_{\mathrm{ho}}$ & $10^{-4}$ & $10^{-4}$ & $10^{-4}$ & a \\
    $\epsilon_{\mathrm{th}}$ & $5\times10^{-4}$ & $10^{-4}$ & $10^{-4}$ & d / p / d \\
    $T_{\mathrm{ref}}$ & 10~$\mu$K & 12~$\mu$K & 3~$\mu$K & m / p / a \\
    $f$ & 0.75 & 0.75 & 0.75 & a \\
    $p^{\mathrm{loss}}_{1q}$ & $10^{-5}$ & $10^{-5}$ & $10^{-5}$ & a \\
    $T_{\mathrm{cool}}$ & 10~$\mu$K & 10~$\mu$K & 3~$\mu$K & m / m / a \\
    $\Delta T_{\mathrm{round}}$ & 0.04~$\mu$K & 0.04~$\mu$K & 0 & d / d / a \\
    $\gamma$ & $5\times10^{-3}$ & $5\times10^{-3}$ & 0 & d / d / m \\
    $\Delta T_{\mathrm{ho}}$ & 0.5~$\mu$K & 0.5~$\mu$K & 1~$\mu$K & a \\
    $\Delta T_{\mathrm{move}}$ & 0.5~$\mu$K & 0.5~$\mu$K & 1~$\mu$K & d / d / a \\
    $U$ & 1000~$\mu$K & 1000~$\mu$K & 500~$\mu$K & a \\
    $U_{\mathrm{ho}}$ & 300~$\mu$K & 300~$\mu$K & 150~$\mu$K & a \\
    \bottomrule
  \end{tabular}
\end{table}

Relative to the calibrated error model of the 2025 zoned surface-code
experiment~\cite{bluvstein2026faulttolerant} from which Rb~2025 draws its
timing, readout, and single-qubit parameters, Rb~2025 uses more favorable
values in four channels: CZ loss of $1.0\times10^{-3}$ versus
$1.83\times10^{-3}$, reset error of $10^{-3}$ versus $3\times10^{-3}$, ancilla
transport loss of $5\times10^{-3}$ versus a measured $10^{-2}$, and readout
loss of $2.4\times10^{-3}$ versus $6\times10^{-3}$.
Rb~2026 replaces only the CZ gate parameters (Pauli error, loss, and thermal
sensitivity $\epsilon_{\mathrm{th}}$ at $T_{\mathrm{ref}}$) with those of a
2026 gate benchmark~\cite{evered2026highfidelity}. Combining that gate with
the 2025 cycle constitutes a projection, as the benchmark's own initialization
and measurement errors are higher than those retained from
Ref.~\cite{bluvstein2026faulttolerant}.
Yb~2025 combines nuclear-spin
experiments~\cite{muniz2025highfidelity,muniz2025repeated,norcia2023midcircuit}
with two parameters from a 2026 system~\cite{atomcomputing2026quantum}, and
its 20~ms round duration is reconstructed from the timings of the measurement
sequence~\cite{muniz2025repeated}. The CZ Pauli channel is modeled as
depolarizing in all three sets, whereas the source experiments that resolve it
report $Z$-dominated
errors~\cite{evered2023highfidelity,evered2026highfidelity,bluvstein2026faulttolerant,atomcomputing2026quantum}.
Section~\ref{sec:c-limits} tests both the calibrated 2025 values and a CZ
channel with 90\% of its weight on $Z$-type terms [Fig.~\ref{fig:limits}(b)].

\subsection{Detector reconstruction}\label{app:n-detectors}

Each detector is defined as a fixed parity $D_k = \bigoplus_{m \in \mathcal{M}_k} b_m$
of measurement outcomes $b_m$, matching the detector definitions of the
loss-free circuit in every shot. The readout of an atom that is lost, or
flagged as lost, returns a uniformly random $b_m$, so every detector
containing it fires with probability $1/2$. Gates on a lost atom are skipped,
so a check measures the parity of its remaining data qubits until the lost
atom is read out and replaced. Each readout loss flag sits at the grid cell of
its corresponding check and round. For the main fixed-length and streaming
decoders, loss flags from the final data readout are omitted from the input
(whereas the final-flag models of Appendix~\ref{app:ood} and controller
decoders of Appendix~\ref{app:cl-sim} receive them explicitly). Each $D_k$ is
complete once its last measurement arrives, so the slices of rounds
$0, \dots, t$ follow causally from outcomes up to round $t$. Neural, envelope-matching, and loss-blind decoders all receive the same
detectors and flags on the Sec.~\ref{sec:s-observation} grid.

\section{Baseline decoders and statistics}\label{app:eval}

\subsection{Baseline decoders}\label{app:baselines}\label{app:b-surface}

\emph{Envelope matching.} We implemented Algorithm 2 of Liu et
al.~\cite{liu2026achieving} on the matching graph of the detectors sensitive
to the logical observable. Its edge weights $w_e$, with mean $\bar w$, come
from the detector error model described below. The envelope of a flagged loss
is a set of low-weight Pauli errors that reproduces every syndrome pattern the
loss can produce~\cite{liu2026achieving}. For each flagged readout, every edge
whose endpoints can be flipped jointly by an error in the envelope is
reweighted to $0.5\,\bar w$ if space-like and $0.25\,\bar w$ if time-like
(matching Algorithm 2 of Ref.~\cite{liu2026achieving}), and
PyMatching~\cite{higgott2025sparse} computes the minimum-weight matching. All
decoders receive the loss flags as reported by the noisy readout. Following
the numerics of Liu et al., we omit their extension for misread flags, which
degraded envelope matching accuracy at every distance from $\dd = 3$ to 19.

\emph{Envelope correlated matching.} We apply the envelopes of every flagged
readout to the matching graphs of both check types, each with its own mean
weight $\bar w$, and decode with correlated
matching~\cite{fowler2013optimal} as implemented in
PyMatching~\cite{higgott2025sparse}. After a first matching, every edge of
its solution lowers the weight of each edge that shares an error mechanism
with it in the detector error model to $-\log$ of their conditional
probability, and a second matching on these weights gives the correction.
To avoid rebuilding the graph for every shot, each reweighting acts through
an auxiliary detector whose boundary edge carries the target weight, so the
graph stays fixed. With the correlations off, this reproduces envelope
matching on all $5.3\times10^{6}$ shots of Fig.~\ref{fig:accuracy}. At $\dd = 15$ and $p = 0.005$ it takes 2.8~ms per shot on one CPU core, versus
16~ms for envelope matching, which rebuilds per shot.

\emph{Detector error models.} An edge $e$ of the matching graph has
probability $p_e$ in the detector error model of the Pauli part of the
circuit, and envelope matching and loss-blind matching both start from
$w_e = \log[(1-p_e)/p_e]$. In the uniform model this part has the rate $p$
of the evaluation cell. In a hardware-based set it holds every Pauli
channel of Appendix~\ref{app:n-hardware} at its location: the gates with
$p_{\mathrm{CZ}}(T_a, T_b)$ of Eq.~\eqref{eq:cz-thermal} along the
temperature history that the executed schedule fixes, the measurement and
reset flips, the idle flips of Eq.~\eqref{eq:idle-channels} for each
round's $t_r$, the readout crosstalk, and the replacements of the schedule
with the hand-off phase flips of both sites. Loss and flag misreading are excluded from the base detector error model and
enter instead through unweighted envelope candidates: an atom may be lost
after any reset, single-qubit gate, two-qubit gate endpoint, or replacement,
with each candidate attached to the readout that reports the loss, alongside a
false-positive candidate for a flag on a present atom. At $\dd = 5$ in Rb~2026 ($P = 2$), envelope matching gives
$0.448\times10^{-3}$ per round under this hardware-matched model versus
$0.489\times10^{-3}$ under a uniform $p = p_{\mathrm{CZ}}$ model
(Fig.~\ref{fig:em-period} uses the former).

\emph{Loss-blind matching.} As a loss-unaware reference, loss-blind matching
decodes the same base graph without envelope reweighting, so every loss acts
as unflagged noise.

\emph{Envelope-MLE.} At $\dd = 3$ to 7 we also run Algorithm 1 of Liu et
al.~\cite{liu2026achieving}, a mixed-integer linear program with a binary
variable for each Pauli mechanism of the circuit and for each pattern in
the envelope of each flagged readout. It reproduces every observed detector
value, selects one pattern per flagged readout, and minimizes
$\sum_i w_i y_i + \sum_{m,j}\lambda_{m,j}x_{m,j}$, with $w_i$ the
log-likelihood ratio of mechanism $i$ and
$\lambda_{m,j} = -\log\Pr[\text{pattern } j \mid \text{loss } m]$, the
pattern weights of Liu et al.~\cite{liu2026achieving}. The predicted flip is
the parity of the observable flips of the selected errors and patterns. All
candidate loss locations that could trigger a given flag, together with a
false-positive flag on a present atom, are assigned equal prior weight, which
holds to first order in both the circuit-level and loss-only tests. We
solve each shot with HiGHS~\cite{huangfu2018parallelizing} through SciPy
1.15, with presolve, a relative optimality gap of zero, and a time limit of
60~s. A shot that reaches the limit keeps the best solution found, which
happened for at most 6 shots in any cell of Fig.~\ref{fig:accuracy}(f) and
of the loss-only test, all at $\dd = 7$. The cells of
Fig.~\ref{fig:accuracy}(f) hold $10^5$ to $2.5\times10^5$ shots, and the
mean solve time is 0.01~s at $\dd = 3$, 0.1 to 0.3~s at $\dd = 5$, and 1.2
to 4.8~s at $\dd = 7$.

\subsection{Statistics}\label{app:stats}

Logical error rates are reported with 95\% Wilson confidence intervals, paired
ratios and differences on identical shots use paired bootstrap intervals, and
paired decision differences are tested via an exact two-sided McNemar test
(with $P$ value denoted $P_{\mathrm{M}}$).
Per-round error rates follow from per-shot rates via the conversion in
Sec.~\ref{sec:s-metrics}. These intervals capture finite-sample evaluation
uncertainty rather than run-to-run training variance. Because the validation
panels at $p = 0.002$ and 0.003 were also used for checkpoint selection at
$\dd = 3$ to 9, the reported accuracy at those rates and distances carries a
slight selection optimism. Suppression factors come from a weighted
least-squares fit of $\log\eL(\dd) = a - \tfrac{\dd+1}{2}\log\Lambda$ over the
distances at one $p$, each weighted by its number of errors, the inverse
variance of $\log\eL$; the 95\% interval is a Wald interval widened by
$(\chi^2/\mathrm{dof})^{1/2}$ when $\chi^2/\mathrm{dof} > 1$. Crossings of
adjacent distances come from fitting $\log\ler$ of each distance as a
quadratic in $\log p$ over $p = 0.004$ to 0.010, weighted by the binomial
variance, with intervals from 2{,}000 parametric bootstrap replicates.
Effective loss distances follow the power-law form of Liu et
al.~\cite{liu2026achieving}. For a decoder at distance $\dd$, with $k_i$
errors in $n_i$ shots at loss probability $p_i$ and $\hat\ler_i = k_i/n_i$,
\begin{align}
  (\hat c, \hat d_{\mathrm{eff}}) &= \arg\min_{c,\,d}
  \sum_{i:\,k_i \ge 30} w_i \bigl(\log\hat\ler_i - c - d\log p_i\bigr)^2,
  \nonumber\\
  w_i &= n_i\hat\ler_i/(1-\hat\ler_i),
  \label{eq:deff-fit}
\end{align}
with $w_i^{-1}$ the delta-method variance of $\log\hat\ler_i$. The slope is
the least-squares $\hat s$ of $\hat d_{\mathrm{eff}}(\dd) = a + s\,\dd$.
Intervals take the 2.5 and 97.5 percentiles over 4{,}000 replicates
$k_i^\ast \sim \mathrm{Bin}(n_i, \hat\ler_i)$, each refitted by
Eq.~\eqref{eq:deff-fit} and slope.

In the closed loop, policy selection and final evaluation used independent
runs. In Rb~2026 at $\dd = 3$ and 5, we screened 8{,}192 records per policy
across periodic schedules ($P \in \{1, 2, 3, 4, 6, 8, 12, 16\}$
round-alternating and $P = 2$ to 8 replacement-alternating), periodic-base
policies ($\tau \in \{0.02, 0.05, 0.1, 0.2, 0.3\}$ with $P \in \{4, 8, 16\}$),
and no-base policies ($\tau \in \{0.05, 0.1\}$, alone or with age limit $A = 16$
with and without batching), ranked by per-round logical error rate regardless of
budget. Top policies from each family were confirmed on 16{,}384 ($\dd = 3$) and
32{,}768 ($\dd = 5$) records. At $\dd = 7$, a pre-specified suite
($P \in \{1, 2, 3, 8, 16\}$, $(8, 0.05)$, $(16, 0.02)$, $(16, 0.05)$, and
$\tau = 0.05$ alone or with $A = 16$ with and without batching) ran once on
65{,}536 or 131{,}072 records per policy. Rb~2025 followed the same separation.
A rate with $n$ failures has relative error $1/\sqrt{n}$, and a ratio $r$ of
two rates has relative error $s = \sqrt{1/n_1 + 1/n_2}$. For both error-rate
ratios $r$ and relative gains $1 - r$, the $\pm$ uncertainties of
Sec.~\ref{sec:control} report one standard error $r s$, and its error bars are
$r e^{\pm 1.96 s}$ for ratios and Wilson intervals for rates. Because each
record derives its random streams from the seed and record index, a policy and
its reference share common random numbers initially and diverge once their
replacements differ; $s$ conservatively treats the two failure counts as
independent.

\section{Architecture, training, and tests of the fixed-length decoder}\label{app:fixed}

\subsection{Architecture tables and receptive-field rule}\label{app:arch}

The fixed-length decoder reads seven input channels. Three vary from shot to
shot: the detection events, the loss flags, and a running temporal parity of
the events at each site. Four are static: a binary mask indicating active
loss-readout sites, the stabilizer basis, a binary mask marking boundary check
sites, and the normalized round index.
All channels are zero on cells without a detector and are not rescaled.

With $C = 256$, the input projection is $h^{(0)}_t = M_t \odot W^{\mathrm{in}} x_t$,
$W^{\mathrm{in}} \in \mathbb{R}^{C\times 7}$. The update of
Eq.~\eqref{eq:block} is
\begin{align}
  \Phi_i(h)_t &= W^{\mathrm{o}}_i\,\mathrm{SiLU}\Bigl(\sum_{k=0}^{2}
  K^{\mathrm{t}}_{i,k}\, v_{t-k\delta^t_i}\Bigr), \nonumber\\
  v_t &= K^{\mathrm{s}}_i \ast_{\delta^s_i} \mathrm{SiLU}\bigl(\mathrm{GN}(h_t)\bigr),
  \quad v_{t<0} = 0,
  \label{eq:block-detail}
\end{align}
with $K^{\mathrm{s}}_i \in \mathbb{R}^{C\times C\times3\times3}$ (dilation
$\delta^s_i$, zero padding), $K^{\mathrm{t}}_{i,k},\, W^{\mathrm{o}}_i \in
\mathbb{R}^{C\times C}$, $\mathrm{SiLU}(z) = z\,\sigma(z)$, and biases
omitted. GN uses 32 groups $g$ of $C/32$ channels, with mean and variance of
$h_{t,c}(x)$ over $c \in g$ and all cells $x$, including those with
$M_t(x) = 0$. For a cell $X$ of scale $l+1$ and its children
$x_{ab} = 2X + (a,b)$, $a, b \in \{0,1\}$,
\begin{align}
  h^{(l+1)}_t(X) &= W^{\mathrm{m}}\bigl[h^{(l)}_t(x_{ab}),\, M^{(l)}_t(x_{ab})\bigr]_{a,b},
  \nonumber\\
  M^{(l+1)}_t(X) &= \max\nolimits_{a,b} M^{(l)}_t(x_{ab}), \nonumber\\
  r^{(l)}_t(x_{ab}) &= M^{(l)}_t(x_{ab})\bigl[h^{(l)}_t(x_{ab})
  + W^{\mathrm{r}}_{ab}\, r^{(l+1)}_t(X)\bigr],
  \label{eq:merge-return}
\end{align}
with $W^{\mathrm{m}} \in \mathbb{R}^{C\times 4(C+1)}$,
$W^{\mathrm{r}}_{ab} \in \mathbb{R}^{C\times C}$, $h^{(l)}$ the output of
the blocks of scale $l$, and $r = h$ at the coarsest scale. Let
$L_1, \dots, L_{\dd}$ be the $\dd$ columns of data qubits, each a
representative of the measured logical operator, ordered by their sites so
that $L_1$ is the first column. Representative $L_j$ is valid in a shot if
none of its atoms is lost at the final readout, and the loss of
Sec.~\ref{sec:g-training} runs over the valid pairs of shot and
representative. Further, let $\mathcal{D}$ be the detector cells of all rounds,
and $\mathcal{S}_j = \{(t, x) \in \mathcal{D} : \mathrm{supp}(x) \cap L_j \neq
\emptyset\}$, with $\mathrm{supp}(x)$ the data qubits of the check in $x$. On
the finest-scale output $r^{(0)}$ the head computes
\begin{align}
  z_j &= w_2^{\top}\,\mathrm{SiLU}\bigl(W_1 u_j + b_1\bigr) + b_2, \nonumber\\
  u_j &= \bigl[\,\overline{r}_{\mathcal{S}_j},\, \max\nolimits_{\mathcal{S}_j} r,\,
  \overline{r}_{\mathcal{D}},\, \max\nolimits_{\mathcal{D}} r\,\bigr] \in \mathbb{R}^{4C},
  \label{eq:head-detail}
\end{align}
with $W_1 \in \mathbb{R}^{C\times 4C}$, means $\overline{r}$ and maxima per
channel. Table~\ref{tab:layers} gives the sizes and initializations.

\begin{table}[tbp]
  \caption{Parameters of Eqs.~\eqref{eq:block-detail} to
  \eqref{eq:head-detail} at $C = 256$, per residual block, patch merge, and
  upsampling projection, biases included. Other weights start from the default
  uniform fan-in initialization.}
  \label{tab:layers}
  \centering
  \footnotesize
  \begin{tabular}{llr}
    \toprule
    Tensors & Initialization & Parameters \\
    \midrule
    $W^{\mathrm{in}}$ & & 2{,}048 \\
    $K^{\mathrm{s}}_i, K^{\mathrm{t}}_{i,k}, W^{\mathrm{o}}_i$, GN & $W^{\mathrm{o}}_i = 0$ if appended & 853{,}248 \\
    $W^{\mathrm{m}}$ & & 263{,}424 \\
    $W^{\mathrm{r}}_{ab}$ & $0$ if opened, else $\mathcal{N}(0, \tfrac{0.01}{C})$ & 263{,}168 \\
    $W_1, b_1, w_2, b_2$ & & 262{,}657 \\
    \bottomrule
  \end{tabular}
\end{table}

The dilations
depend only on the position $i = 1, \dots, 5$ of a block within its scale
$l$:
\begin{align}
  l = 0:&\quad (\delta^s_i)_i = (1,1,2,1,2),\quad (\delta^t_i)_i = (1,1,1,2,2), \nonumber\\
  l = 1:&\quad (\delta^s_i)_i = (1,1,1,1,1),\quad (\delta^t_i)_i = (2,2,1,1,1), \nonumber\\
  l = 2:&\quad \delta^s_i = \delta^t_i = 1,
  \label{eq:dilations}
\end{align}
so growth copies a block unchanged.

A cell at scale $l$ covers $2^{l+1}$ sites along each axis, so a spatial
convolution with dilation $\delta$ widens the field by $2^{l+2}\delta$
sites, and the merge into scale $l \ge 1$ adds $2^{l}$. A temporal
convolution widens it by $2\delta$ rounds at every scale, because time is
never coarsened. These contributions sum to the left-hand sides of
Eq.~\eqref{eq:rf-rule}.

\begin{table*}[tbp]
\centering
\caption{ASCEND architecture by distance. Blocks are ordered from finest to coarsest scale. Target and realized receptive fields are given in sites and rounds. Critical path counts sequential convolutions from input to logit. At width 256, parameter counts include the readout head and MACs per shot exclude it. Trained models extend to $\dd=19$.}
\label{tab:arch}
\begin{tabular}{rllrrrrr}
\toprule
$\dd$ & blocks by scale & change from $\dd-2$ & RF target & RF realized &
critical path & parameters & MACs per shot \\
\midrule
 3 & $[4]$     & trained from scratch          &  9 / 4  & 22 / 11  & 15 &  3\,677\,697 & $2.2\times10^{8}$ \\
 5 & $[5]$     & one block at scale 0          & 17 / 6  & 30 / 15  & 18 &  4\,530\,945 & $9.2\times10^{8}$ \\
 7 & $[5,2]$   & scale 1 opens with two blocks & 25 / 8  & 48 / 23  & 26 &  6\,764\,033 & $2.5\times10^{9}$ \\
 9 & $[5,3]$   & one block at scale 1          & 33 / 10 & 56 / 25  & 29 &  7\,617\,281 & $5.0\times10^{9}$ \\
11 & $[5,4]$   & one block at scale 1          & 41 / 12 & 64 / 27  & 32 &  8\,470\,529 & $9.1\times10^{9}$ \\
13 & $[5,5]$   & one block at scale 1          & 49 / 14 & 72 / 29  & 35 &  9\,323\,777 & $1.5\times10^{10}$ \\
15 & $[5,5,1]$ & scale 2 opens with one block  & 57 / 16 & 92 / 31  & 40 & 10\,703\,617 & $2.3\times10^{10}$ \\
17 & $[5,5,2]$ & one block at scale 2          & 65 / 18 & 108 / 33 & 43 & 11\,556\,865 & $3.3\times10^{10}$ \\
19 & $[5,5,3]$ & one block at scale 2          & 73 / 20 & 124 / 35 & 46 & 12\,410\,113 & $4.5\times10^{10}$ \\
21 & $[5,5,3]$ & none                          & 81 / 22 & 124 / 35 & 46 & 12\,410\,113 & $6.1\times10^{10}$ \\
23 & $[5,5,3]$ & none                          & 89 / 24 & 124 / 35 & 46 & 12\,410\,113 & $7.8\times10^{10}$ \\
25 & $[5,5,4]$ & one block at scale 2          & 97 / 26 & 140 / 37 & 49 & 13\,263\,361 & $1.0\times10^{11}$ \\
27 & $[5,5,4]$ & none                          & 105 / 28 & 140 / 37 & 49 & 13\,263\,361 & $1.3\times10^{11}$ \\
29 & $[5,5,5]$ & one block at scale 2          & 113 / 30 & 156 / 39 & 52 & 14\,116\,609 & $1.6\times10^{11}$ \\
31 & $[5,5,5]$ & none                          & 121 / 32 & 156 / 39 & 52 & 14\,116\,609 & $1.9\times10^{11}$ \\
\bottomrule
\end{tabular}
\par\smallskip
\end{table*}

Table~\ref{tab:arch} lists the resulting schedules up to $\dd = 31$, with
trained decoders reported up to $\dd = 19$.
Up to $\dd = 19$ the rule adds
one block per step, except at $\dd = 7$, where the second scale opens with
two. Above $\dd = 15$, each coarse block widens the spatial field faster than
the target grows, so after $\dd = 19$ a block is added only every second or
third step. Three scales of at most five blocks reach $\dd = 31$. Beyond
$\dd = 31$, the rule extends to deeper scales (not trained here) with
$\delta^s_i = 1$ and $\delta^t_i = 2^{l-1}$ at scale $l \ge 3$, so that each
new scale doubles both spatial and temporal reach. Full sets of three, four,
and five scales give $R_s = 156$, 324, and 660 sites and $R = 39$, 79, and
159 rounds, sufficient for $\dd \le 37$, 77, and 157. With at most five blocks
per scale and each new scale doubling both reaches, both the block count and
the critical path are bounded by a multiple of $\log \dd$.

Coarse blocks add parameters but little compute: the finest scale carries 74 to 77\% of the multiply-accumulates from
$\dd = 15$ to 31. A network that keeps every block at full resolution with
unit dilation needs $\dd+1$ blocks for the same target and would cost 2.5
and 4.7 times our per-shot compute at $\dd = 15$ and 31.

Trained the same way for the same number of updates, such a stack decodes no
better than ASCEND at $\dd = 5$, 7, and 9, at 1.2 to 1.7 times its compute
(Table~\ref{tab:flat}).

\begin{table}[tbp]
\caption{Full-resolution control relative to ASCEND after 60{,}000 updates. The control uses $\dd+1$ unit-dilation blocks. Both models use the same training schedule. Error ratios use $2.5\times10^5$ matched shots at $p=0.002$ and 0.003, with 95\% shot-bootstrap intervals and one training run per model.}
  \label{tab:flat}
  \centering
  \footnotesize
  \begin{tabular}{ccccc}
    \toprule
    $\dd$ & Blocks & Parameters & Compute & Errors \\
    \midrule
    5 & 6 / 5  & 1.19 & 1.20 & 1.01 [0.97, 1.04] \\
    7 & 8 / 7  & 1.05 & 1.41 & 0.98 [0.92, 1.05] \\
    9 & 10 / 8 & 1.15 & 1.69 & 0.93 [0.82, 1.06] \\
    \bottomrule
  \end{tabular}
\end{table}

\subsection{Training and convergence protocol}\label{app:training}

\emph{Data and schedule.} Fixed-length decoders train in bfloat16 arithmetic and
are evaluated in single precision using AdamW~\cite{loshchilov2019decoupled}
with the batch size, regularization, and learning-rate schedule of
Sec.~\ref{sec:g-training}.
The curriculum runs at $p = 0.001$ for updates 1 to 500, 0.002 to 1{,}000,
0.003 to 1{,}500, and 0.005 thereafter.

\emph{Plateau detection and learning-rate decay.} Every 5{,}000 updates the
controller compares the current checkpoint with an earlier anchor at the same
learning rate on a fixed decision panel of 250{,}000 shots at $p = 0.005$. For
anchor and candidate losses $\mathcal{L}_a$ and $\mathcal{L}_c$ separated by
$\Delta s$ updates,
\begin{equation}
  g = \left(\mathcal{L}_a - \mathcal{L}_c\right)\frac{5000}{\Delta s},
  \qquad
  \tau_{\mathrm{plat}} = 0.005\,\mathcal{L}_a ,
  \label{eq:t-gain}
\end{equation}
and the paired 95\% bootstrap interval $[L, U]$ on the loss difference is
scaled by the same factor. The controller chooses the shortest lookback whose
interval half-width is at most $\tau_{\mathrm{plat}}$. If
$L > \tau_{\mathrm{plat}}$, training is still improving and continues. If
$U \le \tau_{\mathrm{plat}}$, the window is recorded as a plateau candidate.
Inconclusive windows never count toward a plateau, so poor panel precision can
delay a learning-rate reduction but never trigger one. Once a plateau is
confirmed, the learning rate decays by a factor of four over 1{,}000 updates,
down to a minimum floor of $10^{-6}$. At the minimum floor, a further plateau
triggers a final paired comparison on one million fresh shots at $p = 0.005$,
with a guard against regression on the validation panels at $p = 0.002$ and
0.003. Reported checkpoints are selected on the decision panel.

\emph{Transfer between distances.} A checkpoint passes the transfer test
when the upper end of the 95\% paired interval on its error rate minus that
of envelope matching is at most $10^{-4}$. At $\dd = 3$ to 9 all decision
checkpoints passed on the validation panels. From $\dd = 11$ onward, we
required two consecutive decision checkpoints to pass on both the validation
panels and fresh shots, preventing early transfer on transient dips such as
$\dd = 15$ at 25{,}000 updates, which failed after its predecessor had passed.

\subsection{Training cost and growth comparisons}\label{app:t-runs}\label{app:t-cost}

Table~\ref{tab:runs} gives the training budget of each distance, and
Fig.~\ref{fig:growth}(a) the ratio to envelope matching over the first
updates of each growth step.

\begin{table}[htbp]
\caption{Training budget by distance. First pass gives the earliest checkpoint to pass on the validation panels alone. Chosen gives the checkpoint selected to initialize the next distance. Updates and samples refer to the reported model.}
  \label{tab:runs}
  \centering
  \footnotesize
  \begin{tabular}{rccrr}
    \toprule
       & \multicolumn{2}{c}{Transfer (updates)} & & \\
    \cmidrule(lr){2-3}
    $\dd$ & First pass & Chosen & Updates & Samples \\
    \midrule
     3 & \multicolumn{2}{c}{all passed} &  37{,}000 & $3.8\times10^{7}$ \\
     5 & \multicolumn{2}{c}{all passed} & 105{,}500 & $1.1\times10^{8}$ \\
     7 & \multicolumn{2}{c}{all passed} & 170{,}500 & $1.7\times10^{8}$ \\
     9 & \multicolumn{2}{c}{all passed} & 125{,}500 & $1.3\times10^{8}$ \\
    11 & ---      & 10{,}000 & 890{,}000 & $9.1\times10^{8}$ \\
    13 & 15{,}000 & 30{,}000 & 875{,}500 & $9.0\times10^{8}$ \\
    15 & 15{,}000 & 30{,}000 & 646{,}500 & $6.6\times10^{8}$ \\
    17 & 25{,}000 & 35{,}000 & 837{,}000 & $8.6\times10^{8}$ \\
    19 & 55{,}000 & 80{,}000 & 582{,}000 & $6.0\times10^{8}$ \\
    \bottomrule
  \end{tabular}
\end{table}

After the warm-up, the learning-rate floor of the reported runs lies between
$10^{-6}$ and $2\times10^{-4}$, and the learning rate never exceeds the
warm-up peak of $5\times10^{-4}$. At $\dd = 11$ (and through most of
$\dd = 13$), training remained for a long stretch at the lower initial
learning-rate floor of $5\times10^{-5}$, which accounts for the jump in
sample count relative to $\dd \le 9$. Raising the learning-rate floor to
$2\times10^{-4}$ at $\dd = 15$ reduced the required updates to 646{,}500.

For Fig.~\ref{fig:growth}(b), we trained both the progressively grown model
$\theta^{\mathrm{grown}}_{\dd}(0) =
\mathcal{G}_{\dd-2\to\dd}\bigl(\theta^{\mathrm{grown}}_{\dd-2}(S)\bigr)$ and a
randomly initialized model $\theta^{\mathrm{scratch}}_{\dd}(0)$ at $\dd = 9$
to 15 (using the architecture of Table~\ref{tab:arch}) for $S = 5{,}000$
updates of $B = 512$ identical shots, one run each, with learning-rate
schedule
\begin{equation}
  \eta_{\mathrm{lr}}(s) = \begin{cases} \eta_{\mathrm{lr},0}\, s/500, & s \le 500,\\[2pt]
  \begin{aligned}
    &\eta_{\mathrm{lr},1} + \tfrac12(\eta_{\mathrm{lr},0} - \eta_{\mathrm{lr},1})\\
    &\quad\times\bigl[1 + \cos\bigl(\pi\,\tfrac{s-500}{S-500}\bigr)\bigr],
  \end{aligned} & s > 500,
  \end{cases}
  \label{eq:lr-fixed5k}
\end{equation}
where $\eta_{\mathrm{lr},0} = 5\times10^{-4}$ and
$\eta_{\mathrm{lr},1} = 5\times10^{-5}$. Letting $\ell(s)$ denote the batch
loss logged at update $s \in 100\,\mathbb{N}$, the plotted curves show the
five-point moving average $\bar\ell(s) = \frac15\sum_{j=-2}^{2}\ell(s + 100j)$.

\subsection{What the grown network keeps and relearns}\label{app:t-inside}

\begin{figure*}[tbp]
  \centering
  \includegraphics[width=\textwidth]{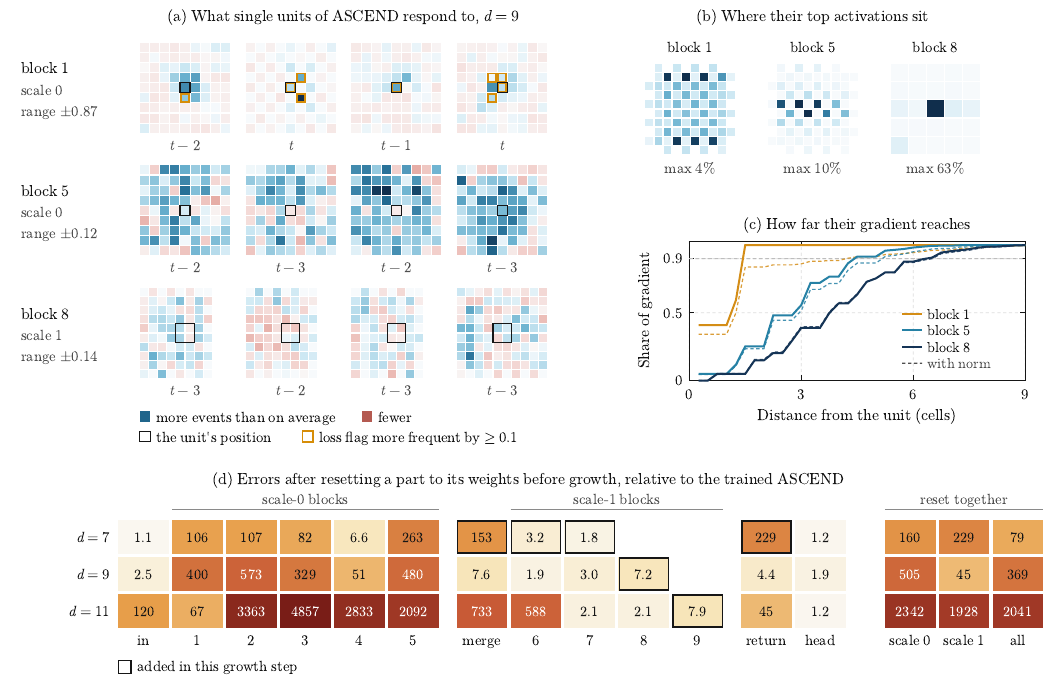}
  \caption{\textbf{Inside the grown decoder at $\dd = 9$.}
  (a)~Preferred stimulus of the four units with the largest activation
  variance in each block: the mean input around a unit's 200 largest
  activations minus the mean around random positions. (b)~Where the top
  activations sit. (c)~Share of the input gradient within a distance of the
  unit. (d)~Error rate after resetting a part to its weights before the
  growth step.}
  \label{fig:growth-division}
\end{figure*}

The analyses of Fig.~\ref{fig:growth}(c,~d) use the reported checkpoints up
to $\dd = 9$ and earlier checkpoints at larger distances, so the rows of
Fig.~\ref{fig:growth}(c) correspond to different training budgets.
Figure~\ref{fig:growth-division} uses the checkpoints at $\dd = 7$, 9, and 11.

In block 1 of the grown decoder at $\dd = 9$, the channels act as local
feature filters [Fig.~\ref{fig:growth-division}(a)]: the median preferred
stimulus concentrates its excess detection events within 1.41 cells of the
unit (where one cell spans two lattice units), and 223 of the 256 units
respond most strongly when a loss flag appears nearby. The deepest coarse block integrates across the code (median stimulus 5.15
cells), with 168 of 256 units peaking at the central coarse cell
[Fig.~\ref{fig:growth-division}(b)].

Resetting individual components to their pre-growth weights reveals how the
network adapts after growth [Fig.~\ref{fig:growth-division}(d)]. Resetting a
single block of the finest scale raises the error rate by a factor of 51 to
4{,}857 at $\dd = 9$ and 11, and at $\dd = 9$ resetting block 2 or block 5
alone is more destructive than resetting the entire network (factors of 573
and 480 versus 369). Although block 1 retains a linear CKA of 0.92 with its
pre-growth features, resetting it still raises the error rate by a factor of
400, indicating that shallow blocks preserve their representational geometry
while their coordinate basis co-adapts with deeper layers. Across blocks, reset penalty falls with depth (Spearman $-0.61$ to $-0.71$).

\subsection{Envelope-MLE and tests outside the training distribution}\label{app:ood}

With atom loss and misread loss flags as the only noise, at $\dd = 3$ to 9 on
records of $\dd$ rounds, ASCEND achieves lower logical error rates than
envelope matching on identical shots in all 40 cells of loss rate and
distance, by factors of 1.8 to 5.3 across 63.3 million shots, despite evaluation outside its Pauli-and-loss training distribution.

\begin{figure*}[tbp]
  \centering
  \includegraphics[width=\textwidth]{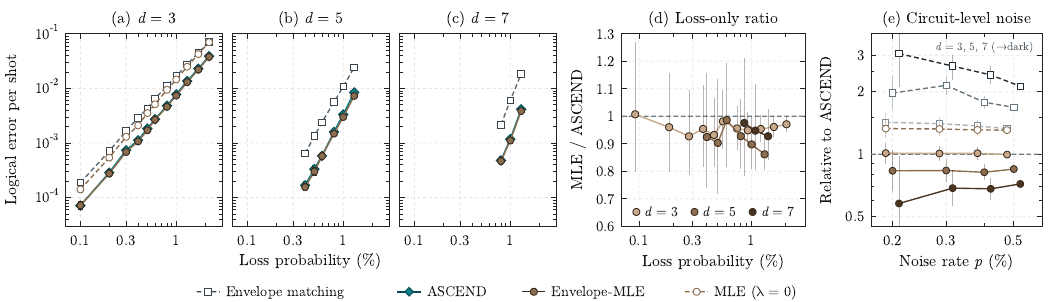}
\caption{\textbf{Envelope-MLE on matched shots.} (a--c)~Per-shot logical error on loss-only records of $\dd$ rounds. (d,e)~Envelope-MLE/ASCEND error ratios on (d) the loss-only records and (e) the circuit-level records of Fig.~\ref{fig:accuracy}(f). At $\dd=3$, $\lambda=0$ omits pattern weights. Error bars give 95\% intervals, treating error counts as independent for ratios.}
  \label{fig:mle}
\end{figure*}

Figure~\ref{fig:mle} compares Envelope-MLE with ASCEND and envelope matching
on identical shots. On the cells of Fig.~\ref{fig:accuracy}(f), Envelope-MLE
ties ASCEND at $\dd = 3$ ($P_{\mathrm{M}} \ge 0.45$) and incurs fewer errors
at $\dd = 5$ and 7 ($P_{\mathrm{M}} \le 0.008$) [Fig.~\ref{fig:mle}(e)].
Without its pattern weights, Envelope-MLE incurs nearly as many errors as
envelope matching at $\dd = 3$, showing that at this distance the advantage
of both Envelope-MLE and ASCEND over envelope matching comes from weighting
each loss pattern by its probability (supplied by the noise model for
Envelope-MLE and learned from training data for ASCEND). On the loss-only
test [Fig.~\ref{fig:mle}(a--d)], where Envelope-MLE uses exact loss-only
weights while ASCEND is evaluated out of distribution, the difference
[Fig.~\ref{fig:mle}(d)] is statistically resolved at loss rates $p \ge 0.01$
at $\dd = 3$ and 5 ($P_{\mathrm{M}} \le 10^{-3}$) but not at $\dd = 7$
($P_{\mathrm{M}} \ge 0.05$).

The models of Fig.~\ref{fig:dloss} read four more channels. For a check
cell $x$ and $\kappa = 2[\Delta y > 0] + [\Delta x > 0] \in \{0,1,2,3\}$
indexing the offset $(\Delta x, \Delta y)$ from $x$ to its neighboring data
qubit $q_\kappa(x)$,
\begin{equation}
  x^{\mathrm{fin}}_{t,\kappa}(x) = [t = T]\, f_{q_\kappa(x)},
  \label{eq:final-flag-channels}
\end{equation}
with $f_q \in \{0,1\}$ the loss flag of final data atom $q$ and $0$ where
$x$ has no such qubit. Then $W^{\mathrm{in}} \in \mathbb{R}^{C\times 11}$,
its four new columns zero at initialization, and the rest is as in
Table~\ref{tab:arch}. Grown from $\dd = 3$ to 7 using Sec.~\ref{sec:g-training}, they took
$7.1\times10^{4}$, $1.4\times10^{5}$, and $2.7\times10^{5}$ updates of 1{,}024
shots at learning rates $10^{-6}$ to $5\times10^{-4}$.
Under circuit-level noise, where every decoder reads the final-readout flags,
these models keep the margin of Sec.~\ref{sec:growth} over envelope matching
and widen it slightly [Table~\ref{tab:final-flags}(a)].

\begin{table}[tbp]
\caption{Effect of final-readout loss flags. (a)~Error ratios on $2.5\times10^5$ matched circuit-level shots per distance at $p=0.002$ and 0.003. (b)~On the loss-only shots of Fig.~\ref{fig:dloss}, effective loss distances of envelope matching (EM) and envelope correlated matching (ECM) with flags (95\% intervals), and the range of ECM/EM error ratios across $p$.}
  \label{tab:final-flags}
  \centering
  \footnotesize
  \begin{tabular}{ccccc}
    \toprule
    & \multicolumn{2}{c}{ASCEND / EM} & \multicolumn{2}{c}{With / without flags} \\
    \cmidrule(lr){2-3}\cmidrule(lr){4-5}
    (a) $\dd$ & With flags & Without & ASCEND & EM \\
    \midrule
    3 & 0.61 & 0.72 & 0.83 & 0.98 \\
    5 & 0.43 & 0.49 & 0.80 & 0.92 \\
    7 & 0.28 & 0.36 & 0.71 & 0.95 \\
    \bottomrule
  \end{tabular}
  \par\medskip
  \begin{tabular}{cccc}
    \toprule
    (b) $\dd$ & EM & ECM & ECM / EM errors \\
    \midrule
    3 & 1.88 [1.87, 1.90] & 1.88 [1.86, 1.89] & 1.12--1.16 \\
    5 & 3.15 [3.14, 3.17] & 2.95 [2.94, 2.96] & 1.41--2.08 \\
    7 & 4.48 [4.46, 4.49] & 4.15 [4.15, 4.16] & 1.57--3.26 \\
    \bottomrule
  \end{tabular}
\end{table}

Without final-readout flags, the main models reach only
$d_{\mathrm{eff}} = 2.0$, 3.3, and 4.5 on the loss-only shots of
Fig.~\ref{fig:dloss}. A lost final data atom reads as a random bit at an
unknown site, and one flagged loss plus $(\dd-1)/2$ unflagged final losses can
match another configuration with opposite logical outcome (verified at
$\dd = 3$ and 5). At small $p$, any flagless decoder fails at order
$p^{(\dd+1)/2}$, bounding its exponent at $(\dd+1)/2 = 2$, 3, and 4; fitted
values sit at or slightly above this bound because higher-weight failures
contribute over the fitted range.

Envelope correlated matching (Appendix~\ref{app:baselines}), reading the
final-readout flags, performs worse than envelope matching on the loss-only
shots of Fig.~\ref{fig:dloss} [Table~\ref{tab:final-flags}(b)]. Its second
matching lowers edge weights using the joint probabilities of circuit-level
Pauli faults, which are absent from these shots. Its excess error rate over
envelope matching grows with $\dd$ and as $p$ decreases, yielding a slope of
0.57 per unit of distance for $d_{\mathrm{eff}}$ compared with 0.65 for
envelope matching.

\section{Executor, labels, and training of the streaming decoder}\label{app:labels}

\subsection{Round-by-round executor}\label{app:executor}

\emph{Frame head.} In Eq.~\eqref{eq:frame-head}, with $u_t \in \mathbb{R}^{4C}$
as in Eq.~\eqref{eq:head-detail} for the canonical representative and one
round,
\begin{align}
  g(u, m) &= \mathrm{SiLU}(W_g u + b_g + P_m), \nonumber\\
  f(v) &= w_f^{\top}\,\mathrm{SiLU}(W_f v + b_f) + c_f,
  \label{eq:frame-head-detail}
\end{align}
$W_g \in \mathbb{R}^{C\times4C}$, $P_m \in \mathbb{R}^{C}$ for
$m = 0, \dots, c+b-1$ with $P_m \sim \mathcal{N}(0, 0.02^2)$,
$W_f \in \mathbb{R}^{C\times C}$, and $(w_f, c_f) = 0$ at initialization.
The input projection $W^{\mathrm{in}} \in \mathbb{R}^{C\times 8}$ reads the
channels of Sec.~\ref{sec:st-windows}.

Following Sec.~\ref{sec:st-exact}, each temporal convolution of dilation
$\delta$ reads rounds $t$, $t-\delta$, and $t-2\delta$ from a $2\delta$-frame
ring buffer at its scale, while the frame head maintains running sums for at
most $\lceil (c+b)/c \rceil$ open cores (Table~\ref{tab:executor}). All
buffers start at zero to match the zero-padded past of window evaluation,
requiring no warm-up. Across 4{,}096 validation records per distance at
$\dd = 3$, 5, and 7 and 2{,}048 at $\dd = 9$, in single precision, the
round-by-round executor matched all 98{,}304 core decisions of the whole-record
window pass, with a maximum logit deviation of $1.1\times10^{-4}$.
A timed interval runs from one round's input in host memory to the end of
that round on the GPU, or to the core's logit on the host. At one stream,
each round executes a chain of about 130 small dependent GPU operations, so
kernel-launch overhead rather than arithmetic throughput dominates latency.
Half precision and bfloat16 changed one to three of 24{,}576 decisions at
$\dd = 5$; the timings in Fig.~\ref{fig:stream-results}(c) and
Table~\ref{tab:executor} use the exact single-precision executor, while the
width-and-precision study of Fig.~\ref{fig:stream-results}(d) tests reduced
precisions as detailed below.

\begin{table}[tbp]
\caption{Single-stream execution for $\dd=3$ to 9. Overhead is the ratio of window-by-window to incremental compute. Frame delay runs from core end to frame update at 4.45\,ms per round.}
  \label{tab:executor}
  \centering
  \footnotesize
  \begin{tabular}{lcccc}
    \toprule
     & $\dd = 3$ & $\dd = 5$ & $\dd = 7$ & $\dd = 9$ \\
    \midrule
    Parameters ($10^{6}$)                 & 4.0     & 4.9     & 7.1     & 8.0 \\
    Multiply-accumulates ($10^{6}$)       & 55      & 154     & 309     & 503 \\
    State                                 & 166\,kB & 518\,kB & 1.05\,MB & 1.69\,MB \\
    Window-by-window overhead             & 5.3     & 4.8     & 5.1     & 4.7 \\
    Time, 99th percentile (ms)            & 0.19    & 0.28    & 0.35    & 0.50 \\
    Frame delay (ms)                      & 13      & 22      & 31      & 40 \\
    \bottomrule
  \end{tabular}
\end{table}

The networks of Fig.~\ref{fig:stream-results}(d) use the five-block $\dd = 5$
backbone with only the convolutions (weights and activations) cast to reduced
precision. Each round's latency is measured end to end as
$t_{\mathrm{lat}} = t_{\mathrm{collect}} - t_{\mathrm{submit}}$ with a single
round in flight, resetting the runtime state between records. Across six runs
on two GPUs, each yielding a 99th-percentile latency over $3\times10^{5}$
rounds, Fig.~\ref{fig:stream-results}(d) reports the median and full range.

\subsection{Definition of the frame labels}\label{app:l-definition}

A record of $T$ syndrome rounds contains $T+1$ detector slices: slices $0$ to
$T-1$ hold the syndrome measurements of the corresponding rounds, and slice
$T$ holds the final data readout. The labels refer to one fixed logical
operator $L$, the product of $X$ on the data sites of the representative
used for scoring. The sites are fixed even though the atoms that occupy
them move during the circuit. Boundary $t$ is the instant after the last
operation of round $t$, after that round's readouts and resets, and
$\langle L\rangle_t$ is the expectation value of $L$ on the simulator's
stabilizer state at that boundary. The frame is
\begin{equation}
  F_t =
  \begin{cases}
    0 & \langle L\rangle_t = +1,\\
    1 & \langle L\rangle_t = -1,\\
    \text{undefined} & \langle L\rangle_t = 0 \text{ or a site}\\
      & \text{of } L \text{ holds a lost atom},
  \end{cases}
  \label{eq:frame}
\end{equation}
with $F_{-1} = 0$. In a noiseless run $\langle L\rangle_t = +1$ at every
boundary, so $F_t$ counts logical flips relative to the ideal circuit. The
simulator reads $\langle L\rangle_t$ from the stabilizer tableau of each
shot without measuring it. A lost atom leaves the tableau unchanged, gates
on its site are skipped, and the site stays lost until replaced and reset.

A core over detector rounds $s$ to $s+c-1$, with $s+c \le T$, has the
label $F_{s+c-1} \oplus F_{s-1}$, defined when both frames are defined.
The last core ends at the data readout, and its label is the final
logical outcome added modulo two to $F_{s-1}$. The union of two
neighboring cores runs from the boundary before the first to the end of
the second. Its label is defined whenever both outer boundaries are, regardless of the
shared seam, equaling the parity of both core labels where defined.

\emph{Lost atoms.} The decoder learns of a loss only when a readout reports
the empty site. A replacement atom placed on a site of $L$ is prepared in a
state that does not determine $L$, so $\langle L\rangle_t = 0$ until a check
containing the site is measured again, after which $L$ is random, as for an
erasure. Definition~\eqref{eq:frame} assigns this change to the first boundary
after the gap at which $F_t$ is defined (at or after the flagging readout)
rather than to the moment of loss, which neither neighboring core could assign
to its own side of the seam. Cores ending inside the gap lack individual labels, yet the pair and record
terms of Sec.~\ref{sec:st-consistency} supervise them via their union.\label{app:l-loss}

\subsection{The seam convention}\label{app:l-hessian}

Consider one event near the seam between cores $k$ and $k+1$ with two
explanations of equal probability, one assigning the logical flip to core
$k$ and the other to core $k+1$. Their union carries the flip in both
cases. Let the two cores assign probabilities $\tfrac12+u$ and $\tfrac12+v$
to a flip in their own core, and let all other cores of the record be
confident. The training loss is
\begin{equation}
  \mathcal{L} = \frac{1}{N_c}\sum_{\text{cores}} \ell_{\text{core}}
  + \frac{w}{N_p}\sum_{\text{pairs}} \ell_{\text{pair}}
  + \frac{w_r}{N_r}\sum_{\text{records}} \ell_{\text{record}},
  \label{eq:stream-loss}
\end{equation}
where each $\ell$ is a binary cross-entropy, $w = \lambda_{\mathrm{pair}}$ and
$w_r = \lambda_{\mathrm{rec}}$ match Eq.~\eqref{eq:stream-obj}, and $N_c$,
$N_p$, and $N_r$ count the defined cores, pairs, and records of a batch.

Averaged over the two explanations, each of the two cores contributes
\begin{equation}
  -\tfrac12\ln\!\left(\tfrac12+u\right)-\tfrac12\ln\!\left(\tfrac12-u\right)
  = \ln 2 + 2u^2 + O(u^4),
\end{equation}
and likewise in $v$. The probability that the two cores differ is
$s = (\tfrac12+u)(\tfrac12-v) + (\tfrac12-u)(\tfrac12+v) = \tfrac12 - 2uv$,
so the pair term contributes $-\ln s = \ln 2 + 4uv + O(u^2v^2)$. With the
other cores confident, the soft parity of the whole record equals $s$ up
to the sign of the confident cores' decisions, and the record term has
the same local form. The Hessian of $\mathcal{L}$ at $u = v = 0$ is
therefore
\begin{equation}
  \frac{4}{N_c}
  \begin{pmatrix} 1 & w' \\ w' & 1 \end{pmatrix},
  \qquad
  w' = w\,\frac{N_c}{N_p} + w_r\,\frac{N_c}{N_r},
  \label{eq:hessian}
\end{equation}
with eigenvalues $(4/N_c)(1 \pm w')$. For $w' < 1$ the symmetric point
$u = v = 0$ is a minimum. Each core then outputs probability $1/2$ for the tie,
their hard decisions are unrelated, and the composed outcome is wrong half
the time on such events. For $w' > 1$ the symmetric point is a saddle,
and the two cores move to one of the two consistent splits,
$(u, v) \to (\tfrac12, -\tfrac12)$ or $(-\tfrac12, \tfrac12)$. This local
analysis applies to exact ties and does not bound how quickly a nearly
symmetric tie resolves in practice.

At $\dd = 3$ on 23-round training records, $N_c/N_p \approx 1.18$ and
$N_c/N_r \approx 7.8$. The pair term alone at $w = 0.5$ gives
$w' \approx 0.59$, below the threshold, and at $w = 1.5$ it gives
$w' \approx 1.77$. The record term at $w_r = 1$ adds about 7.8 and puts
the pair far beyond the threshold.
Conditioning each core on the previous hard decision breaks symmetry at any
positive weight as an alternative.

\subsection{Training records, length fits, and ablations}\label{app:l-training}

The streaming networks are trained with AdamW (weight decay 0.01),
$\lVert\nabla\rVert_2 \le 1$, $B = 256$ records, bfloat16, no weight
averaging, and
\begin{equation}
  \eta_{\mathrm{lr}}(s) = \begin{cases} \eta_{\mathrm{lr},0}\,\frac{s+1}{W+1}, & s \le W,\\
  \tfrac12\eta_{\mathrm{lr},0}\bigl[1 + \cos\bigl(\pi\,\tfrac{s-W}{S-W}\bigr)\bigr], & s > W.
  \end{cases}
  \label{eq:lr-stream}
\end{equation}
Initial runs (both from scratch and progressively grown) use
$\eta_{\mathrm{lr},0} = 2\times10^{-4}$ and $W = 10^3$. Continued runs start a
new optimizer and schedule from the last weights, with
$\eta_{\mathrm{lr},0} = 10^{-4}$ (or $5\times10^{-5}$ for the $\dd = 7$ run on
alternating lengths) and $W = 500$. The step count is $S = 2\times10^4$ at
$\dd = 3$, $10^5$ for each of the two stages at $\dd = 5$ and 7,
$3\times10^4$ for the alternating stage at $\dd = 7$, and $2\times10^5$ at
$\dd = 9$. For each run, we evaluate the final checkpoint.

Table~\ref{tab:stream} gives the training records and accuracy of the
streaming decoders. An interior (bulk) core is unaffected by either boundary
of the record, and at $\dd = 5$ and 7 the training lengths are the shortest
that contain one. For records of $T$ rounds with $K = (T+1)/c$ cores we fit
\begin{equation}
  \log\bigl(1 - 2\ler(T)\bigr) = a_{\pi} + K\log(1 - 2\lambda)
  \label{eq:length-fit}
\end{equation}
by weighted least squares over all lengths above 9 rounds, with weight
$n(1-2\ler(T))^2/[4\ler(T)(1-\ler(T))]$ for $n$ records, one intercept
$a_{\pi}$ for each parity $\pi$ of the last round, and one error $\lambda$
per core. The bulk error per round is $[1 - (1-2\lambda)^{1/c}]/2$ with the
band $\lambda \pm 1.96\,\sigma_\lambda$, and $a_{\mathrm{odd}} -
a_{\mathrm{even}}$ is below one standard error at every distance.
The bulk error falls 3.5-, 2.6-, and 2.7-fold from $\dd = 3$ to 5, 5 to 7,
and 7 to 9, against 2.2- to 2.3-fold for envelope matching under the same fit.

\begin{table*}[tbp]
  \caption{Streaming decoders, at $p = 0.003$ unless stated. Bulk error:
  fit over record length. Per round: ratio to envelope matching (EM) over all
  lengths. Record error: ratio to EM on records of the training length.
  Seams: neighboring cores whose union is wrong. ---: not available.}
  \label{tab:stream}
  \centering
  \footnotesize
  \begin{tabular}{rp{4.4cm}cccc}
    \toprule
    $\dd$ & Training records & \shortstack{Bulk error\\per round (\%)} &
    \shortstack{Per round,\\to EM} & \shortstack{Record error,\\to EM, $p = 0.002$} &
    \shortstack{Wrong seams (\%),\\in gap / elsewhere} \\
    \midrule
    3 & 23 rounds & 0.261  & 0.57--0.74 & 0.58 & 4.2 / 2.2 \\
    5 & $5.12\times10^{7}$ fresh, of 29 rounds            & 0.0742 & 0.36--0.41 & 0.34 & 2.3 / 2.0 \\
    7 & $5.12\times10^{7}$ fresh, of 48 rounds, then $7.7\times10^{6}$ of 48 and 55 & 0.0285 & 0.30--0.33 & 0.28 & 2.5 / 2.4 \\
    9 & $5.12\times10^{7}$ fresh, of 53 and 62 rounds, grown from $\dd = 7$ & 0.0105 & 0.24--0.28 & 0.15 & --- \\
    \bottomrule
  \end{tabular}
\end{table*}

\emph{Growth.} The grown network copies the weights at $\dd - 2$, appends
identity-initialized blocks, and interpolates the head's offset embeddings to
the longer window. Grown from $\dd = 3$ to 5 on identical fresh records as a scratch run, it
lowered validation error at 5{,}000 updates (6.4\% versus 8.2\%), while at
100{,}000 updates none of five paired comparisons was significant.

\begin{figure}[tbp]
  \centering
  \includegraphics[width=\columnwidth]{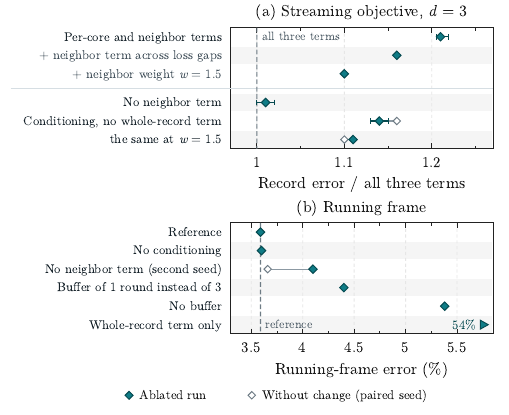}
\caption{\textbf{Streaming-objective ablations.} ASCEND at $\dd=3$ on 23-round records. (a)~Record error relative to the same configuration with all three terms of Eq.~\eqref{eq:stream-obj}. Conditioning supplies the previous core's decision. (b)~Running-frame error. Open markers show the unmodified configuration. Bars span two independent runs where available.}
  \label{fig:ablation}
\end{figure}

\emph{Ablations.} Each ablation of Fig.~\ref{fig:ablation} is one training
run at $\dd = 3$, paired on identical validation records with a reference
run. With the per-core and pair terms applied to labeled pairs only,
neighboring cores mispredicted the parity of their union on 7.2\% of seams
inside a loss gap and 2.2\% elsewhere, an excess eliminated by the full
objective [Table~\ref{tab:stream}]. Because a later core can correct the
composed parity but not the frame at an earlier core boundary, shortening the
buffer primarily degrades the running frame. Zeroing the start and final
boundary flags raised the error rate on 8-round records by 18\%.

\subsection{Running frame at intermediate core boundaries}\label{app:l-frame}

\begin{figure}[tbp]
  \centering
  \includegraphics[width=\columnwidth]{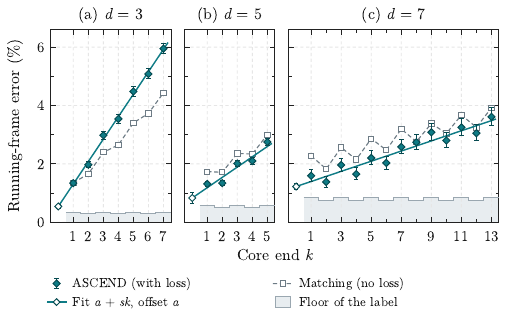}
\caption{\textbf{Running-frame error at core boundary $k$.} At $p=0.003$, 23-, 29-, and 97-round records compare ASCEND with loss (fit $a+sk$) and whole-record matching without loss. Grey shows the first-order label-ambiguity floor from Pauli faults. Intervals are 95\% except for the fitted offset.}
  \label{fig:frame}
\end{figure}

Figure~\ref{fig:frame} shows the running-frame error $e_k$ at the core
boundaries $k = 1, \dots, K$ of a record. It follows $e_k \approx a + s\,k$,
with a slope $s$ close to $c$ rounds of the bulk error of
Table~\ref{tab:stream} (0.257, 0.071, and 0.025\% per round versus 0.261,
0.074, and 0.029\% at $\dd = 3$, 5, and 7) and a non-accumulating offset $a$
that grows with $\dd$.

Most of this offset stems from an irreducible label-ambiguity floor in
Eq.~\eqref{eq:frame}. A Pauli error on a data site of $L$ after its last gate
before boundary $t$, and an error after its first gate of round $t+1$ that
this gate maps to the same Pauli, leave identical detection events, yet only
the former flips $F_t$. The final outcome carries no such floor, since no
fault follows the final data readout.
We evaluate this floor on the Pauli part of the uniform model at $p = 0.003$,
without loss, on the circuit of the streaming records. Adding $L$ at every
core boundary as an observable of the error model, we group single faults by
their detection events and their effect on the final outcome, and sum over all
groups the smaller of the probabilities of the faults that flip the frame at
that boundary and of those that do not. To first order in $p$, this sum gives
the error rate of an optimal decoder on that intermediate frame and accounts
for 58 to 67\% of ASCEND's offset. Whole-record matching on the same error
model, sampled without loss, incurs a higher error rate than ASCEND at every
core boundary at $\dd = 5$ and 7, and a lower error rate at six of the seven
core boundaries at $\dd = 3$.

\section{Closed-loop simulation, controller, and further results}\label{app:closedloop}

\subsection{Simulation, decoder input, and scoring}\label{app:cl-sim}

\emph{Lockstep simulation.} The closed loop runs the circuit-level simulator
with the hardware-based parameter sets one round at a time. After each round
the simulator returns its measurement outcomes and loss flags, the executed
replacements, and the round's duration, and for labels and scoring the
vacancy of every data site and the frame labels of Sec.~\ref{sec:st-labels}.
The decoder takes one executor step (Appendix~\ref{app:executor}) and passes
the calibrated posteriors to the controller, whose requests enter the
simulator with the next round. Stacked over a record, the inputs equal those
of the same records in open loop.

\emph{Decoder input and calibration.} The input adds nine channels to those
of Sec.~\ref{sec:st-windows}. With data site $j_\kappa(x) \equiv q_\kappa(x)$
as in Eq.~\eqref{eq:final-flag-channels} and $a_{t,j}$ the rounds since the
last replacement at site $j$,
\begin{align}
  x^{\mathrm{fin}}_{t,\kappa}(x) &= [t = T]\,\tilde f_{j_\kappa(x)}, \nonumber\\
  x^{\mathrm{age}}_{t,\kappa}(x) &= \tfrac{1}{32}\min\bigl(a_{t,j_\kappa(x)}, 32\bigr),
  \label{eq:controller-channels}
\end{align}
with $\Pr[\tilde f_j \neq f_j] = 10^{-3}$, and $x^{\mathrm{swap}}_t(x) = 1$
if the readout of $x$ in round $t$ measures an atom that served as data
until round $t$. For data site $j$ and the check cells $x_\kappa(j)$ around
it, the vacancy head is
\begin{equation}
  z^{\mathrm{vac}}_{t,j} = w^{\top}\mathrm{GELU}\Bigl(\sum_{\kappa}
  V_\kappa\, r^{(0)}_t\bigl(x_\kappa(j)\bigr) + b_V\Bigr) + b_{\mathrm{vac}},
  \label{eq:vacancy-head-detail}
\end{equation}
$V_\kappa \in \mathbb{R}^{64\times C}$, with $w = 0$ and
$b_{\mathrm{vac}} = \log(0.02/0.98)$ at initialization.
The scale and offset of Eq.~\eqref{eq:vacancy-head} are fitted on an
open-loop set with $P = 4$, and the expected calibration error (computed over
10 equal-mass bins) stays below 0.008 on every open-loop set with $P \le 16$.

\emph{Records and scoring.} Records have $T = 47$, 49, and 48 rounds at
$\dd = 3$, 5, and 7, so that $T + 1$ is a multiple of the core length.
Every record starts with fresh atoms, so long periods and age limits encounter
fewer aged atoms than in steady-state operation. We score each record through
the first logical representative that the final-readout flags show intact, and
a missed flag counts as a failure. Any record in which every representative is
flagged is excluded (at most 17 records per run). In the runs at $\dd = 7$ in Rb~2026,
the canonical representative ended on an empty site while another was intact
in 5.6\% of the records with $P = 2$ and 12.9\% with $P = 16$.
For the headline policies, gains computed on the canonical observable
differ from ours by at most 0.02 in the ratio of error rates.

\subsection{Schedules, training, and controller}\label{app:cl-control}

\emph{Schedules and measurement orders.} With the two measurement-order
classes $o \in \{0, 1\}$ of Sec.~\ref{sec:c-loop} (where the first CZ layer
of each round is the anchor layer, leaving a disjoint set of $\dd$ boundary
sites unpaired per class),
round $r$ uses class
\begin{align}
  o_r &= \lfloor r/P \rfloor \bmod 2 \quad \text{(replacement-alternating)},
  \nonumber\\
  o_r &= r \bmod 2 \quad \text{(round-alternating)}.
  \label{eq:order-class}
\end{align}
Periodic replacement with period $P$ replaces sites in rounds
$r \equiv P-1 \pmod P$ (spanning two rounds in the round-alternating order),
and column-staggered training schedules replace column $m$ in rounds
$r \equiv m + P - 1 \pmod P$. All atoms replaced in a round move by a common
displacement; one atom-moving step moves one product set of data-lattice rows
and columns, so $n_r$ is the minimum number of product sets partitioning the
sites replaced in round $r$ (three steps for a synchronous replacement).
The round-alternating order replaces unpaired sites every $P$ rounds instead
of every $2P$. At the best periods and with $(8, 0.1)$, it achieved 4 to
24\% lower error rates than the replacement-alternating order at $\dd = 3$
and 5, though no single difference is statistically resolved
[Fig.~\ref{fig:further}], whereas at large $P$ the decoder handles persistent
vacancies in the round-alternating order less effectively.

\emph{Training.} The networks start from random weights and train with
Eq.~\eqref{eq:lr-stream}, $\eta_{\mathrm{lr},0} = 2\times10^{-4}$, $W = 10^3$, and
$S = 4\times10^4$ at $\dd = 3$ and $6\times10^4$ at $\dd = 5$ and 7. The
$\dd = 7$ networks continue for $S = 3\times10^4$ with $\eta_{\mathrm{lr},0} = 10^{-4}$ and
$W = 500$ on fresh records. Records of $T = 47$, 49, and 48 rounds are
generated online and sampled in batches of 256 balanced across periods $P$.
The loss is Eq.~\eqref{eq:stream-obj} averaged over the
$\dd$ representatives plus $\lambda_{\mathrm{vac}} = 0.2$ times the binary
cross-entropy applied to $\sigma(z^{\mathrm{vac}}_{t,j})$ from
Eq.~\eqref{eq:vacancy-head-detail}, averaged over sites and rounds. The previous core's decision enters as the network's own hard
decision through an embedding of $\{\text{none}, 0, 1\}$. The sixteen
training schedules combine $P = 1$, 2, 4, and 8 with both orders, with the
sites replaced together or staggered by column.
Some add 1 or 2\% random replacements per site-round, and others add simulated
triggers detecting vacancies with probability 0.5 after 1.5 rounds on average
and $2\times10^{-3}$ false alarms per site-round.

\emph{Controller, age limit, and batching.} Alongside the two-round per-site
cooldown of Sec.~\ref{sec:c-loop}, the controller skips sites already
scheduled by the periodic base in the target round and imposes no cap on
requests per round.
A pure age limit $A$ acts initially like a synchronous schedule of period $A$.
With the two-round batching hold of Sec.~\ref{sec:c-loop},
$(\tau = 0.05, A = 16)$ at $\dd = 7$ in Rb~2026 gained $47 \pm 6\%$ at a
budget of 0.052, versus 40\% without batching.

\subsection{Oracle trigger and detection latency}\label{app:cl-oracle}

\begin{figure*}[tbp]
  \centering
  \includegraphics[width=\textwidth]{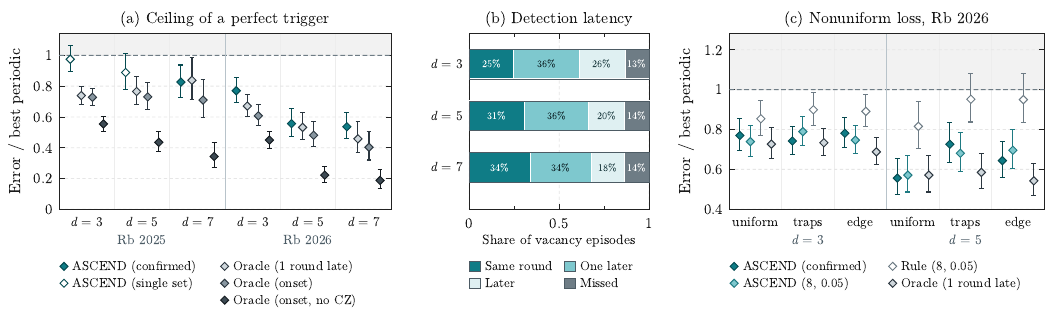}
\caption{\textbf{Oracle triggering, detection latency, and nonuniform loss.} (a)~Per-round error relative to the best periodic schedule for ASCEND and a true-vacancy oracle, with base period $P=8$ (Rb~2025) or 16 (Rb~2026). (b)~Vacancy detection latency at threshold 0.05 on open-loop $P=8$ records. (c)~Models trained on uniform loss and tested on hot traps or a lossy boundary column.}
  \label{fig:oracle}
\end{figure*}

\emph{Oracle trigger.} In the oracle records the simulator itself requests
data site $j$ at the end of the round $t$ in which it becomes empty, including
vacancies left by an ancilla lost in transport, with no misses and no false
alarms. The replacement runs in round $t+1$ at onset, matching the latency of
the network, and in round $t+2$ one round late unless a replacement ends the
vacancy first. Requests wait for a partner as in the closed loop and have no
cooldown.
These oracle evaluations run on a periodic base of $P = 8$ for Rb~2025
(8{,}192 records per distance and latency) and $P = 16$ for Rb~2026 (16{,}384
to 65{,}536 records), and the closed-loop network decodes them
[Fig.~\ref{fig:oracle}(a)]. The oracle replaces 0.11 to 0.13 atoms per site
and round in Rb~2025, against 0.23 to 0.49 for the best periodic schedule, and
0.044, 0.063, and 0.061 in Rb~2026 at $\dd = 3$, 5, and 7.

\emph{Detection latency.} Figure~\ref{fig:oracle}(b) shows when the head
first finds a vacancy, on open-loop records with $P = 8$ and $\tau = 0.05$,
at false-alarm rates of about 2\% per occupied site and round. The
detection-latency fractions remain nearly constant across distances, and
Rb~2025 agrees within three percentage points at a false-alarm rate of 4\%.
Although the head adds no delay, some syndrome evidence arrives one round
later: detection events on $\mathcal{N}(j)$ of a lost atom rise by 0.13 to 0.16
per check in the loss round and by 0.32 to 0.34 one round later.

\subsection{Gains, perturbations, and rule-based triggers}\label{app:cl-gains}

For Fig.~\ref{fig:limits}(a), one network was trained in Rb~2025 at
$\dd = 3$ on records with $p^{\mathrm{loss}}_{\mathrm{CZ}} \in \{0.5, 1, 2,
4\}\times10^{-3}$, eight schedules at each rate, for $4\times10^4$ steps.
At each rate the best of $P = 1$, 2, 4, 8, 16 is compared with the best of
the bases $P = 8$, 16 and $\tau \in \{0.1, 0.3, 0.5\}$ on 4{,}096
selection-seed records per run.
Figure~\ref{fig:limits}(b) shows the confirmed policies in Rb~2026 under
perturbations of the nominal parameter set, with model and policy fixed, and
with the replacement executed two or three rounds late. The perturbations are
$p^{\mathrm{loss}}_{\mathrm{CZ}}$ times 0.5, 2, and 4,
$p_{\mathrm{reset}} = 3\times10^{-3}$, $p_{\mathrm{tr}} = 1.1\times10^{-2}$,
$p^{\mathrm{loss}}_{\mathrm{ro}} = 6\times10^{-3}$, the last three together,
and a CZ channel with 90\% of its weight on $ZI$, $IZ$, and $ZZ$. Each is
compared with the best of $P = 1$ to 16 on the same 16{,}384 records at
$\dd = 3$, and three of them on 32{,}768 records at $\dd = 5$.

In Rb~2026, policies with a periodic base or an age limit gain 20 to 25\% at
$\dd = 3$ and 38 to 47\% at $\dd = 5$ and 7, while a threshold alone gains
$21 \pm 4\%$ and 27\% at $\dd = 3$ and 5. The adjacent-distance suppression
factor $\Lambda_{\dd/(\dd+2)} = \eL(\dd)/\eL(\dd+2)$ rises for $\Lambda_{3/5}$
from $4.2 \pm 0.3$ under the best periodic schedules to $5.6 \pm 0.4$, and
shifts for $\Lambda_{5/7}$ from $3.7 \pm 0.3$ to $4.0 \pm 0.4$.

\emph{Rb~2025.} With reset, transport, readout, and CZ loss at their
calibrated values, $(8, 0.05)$ gains 16\% and 22\% at $\dd = 3$ and 5,
against $12 \pm 2\%$ and $14 \pm 3\%$ under the nominal set, and
$\Lambda_{3/5}$ rises from $2.5 \pm 0.1$ for the best periodic schedules to
$2.7 \pm 0.2$.

\emph{Rule-based triggers.} Both rules causally read the same $2\times2$ check
neighborhood as the vacancy head. The count rule maps the detection events in
this neighborhood over the last two rounds, per detector, to a probability via
a logistic function. The logistic rule regresses on the events of each cell in
each of the last three rounds, the loss flags of the four cells, the age of
the site's atom, and whether the site was just replaced. Both were fitted with
an $L_2$ penalty of $10^{-4}$ to the vacancy labels of half of the held-out
open-loop records with $P = 4$ and 8, and the frame head decodes as before.
Figure~\ref{fig:limits}(c) compares them with the vacancy head on 8{,}192
records at $\dd = 3$ and 4{,}096 at $\dd = 5$, across bases, thresholds, and
age limits. The count rule is the weaker of the two in both sets.

\begin{figure}[tbp]
  \centering
  \includegraphics[width=\columnwidth]{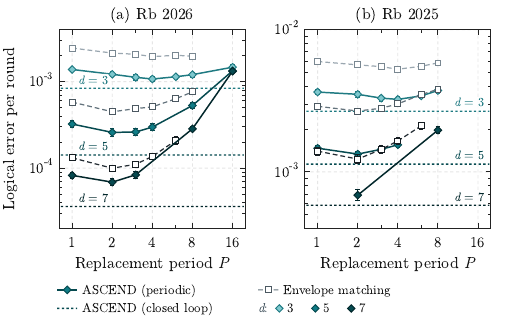}
\caption{\textbf{Decoding under periodic replacement.} Per-round error versus replacement period in (a) Rb~2026 and (b) Rb~2025. Envelope matching and ASCEND decode the same records. The closed-loop policy uses the same seeds.}
  \label{fig:em-period}
\end{figure}

Figure~\ref{fig:em-period} gives the error per round of envelope matching
and of ASCEND on the records of periodic replacement. Among the periods
tested for both, the best period of envelope matching equals that of ASCEND
at every distance in both sets, and the closed-loop controller reduces the
per-round error rate to 0.32 to 0.51 times that of envelope matching at that
period.

\subsection{Further parameter sets, nonuniform loss, and timing}\label{app:cl-more}

\begin{figure}[tbp]
  \centering
  \includegraphics[width=\columnwidth]{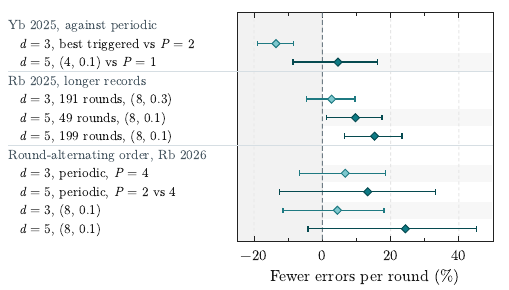}
\caption{\textbf{Closed-loop reductions in per-round logical error.} References are the indicated periodic schedule (Yb~2025), the best periodic schedule at each record length (Rb~2025), and the corresponding replacement-alternating schedule or policy (Rb~2026, selection seeds). The $\dd=5$ periodic comparison uses the best period for each order.}
  \label{fig:further}
\end{figure}

Figure~\ref{fig:further} collects further closed-loop evaluations. In Yb~2025,
replacing every round or every second round remained optimal even against
triggered policies chosen on the same seeds, although at $\dd = 5$ the policy
$(4, 0.1)$ matched $P = 1$ at one third of its replacement budget. In Rb~2025,
the gain persists on longer records of about 200 rounds; because these runs
used the selection seeds, they probe stability with record length rather than
independent out-of-sample gain.

\emph{Spatially nonuniform loss.} In two further scenarios in Rb~2026,
a hot site loses its atom with an extra probability per round, 0.01 at a few
traps (two of the nine data sites at $\dd = 3$, three of 25 at $\dd = 5$) or
0.005 along one boundary column, against $1.5 \times 10^{-3}$ ($\dd = 3$)
and $2.0 \times 10^{-3}$ ($\dd = 5$) per site and round from the uniform
channels. Each policy is compared with the best periodic schedule of the
same scenario on 16{,}384 ($\dd = 3$) or 32{,}768 ($\dd = 5$) confirmation
records. Although trained only under spatially uniform loss, the controllers
retain their gains [Fig.~\ref{fig:oracle}(c)].

\emph{Error per unit time.} A replacement lengthens its round by the steps
of the atom-moving system, so a schedule with fewer replacements runs more
rounds per second. In Rb~2026, the confirmed policies shorten the mean round
duration from 4.92, 5.43, and 5.43\,ms under the best periodic schedules to
4.60, 4.69, and 4.86\,ms at $\dd = 3$, 5, and 7. Relative to periodic
replacement, their error-rate ratios per second (0.82, 0.64, and 0.60) are
therefore slightly closer to unity than their per-round ratios (0.77, 0.56,
and 0.54), and $(8, 0.05)$ at $\dd = 7$ in Rb~2025 gives 0.89 per second
versus 0.83 per round.

\bibliography{references}

@article{kitaev2003faulttolerant,
  title   = {Fault-tolerant quantum computation by anyons},
  author  = {Kitaev, A. Yu.},
  journal = {Annals of Physics},
  volume  = {303},
  number  = {1},
  pages   = {2--30},
  year    = {2003},
  doi     = {10.1016/S0003-4916(02)00018-0},
  note    = {arXiv:quant-ph/9707021},
}

@article{dennis2002topological,
  title   = {Topological quantum memory},
  author  = {Dennis, Eric and Kitaev, Alexei and Landahl, Andrew and
             Preskill, John},
  journal = {Journal of Mathematical Physics},
  volume  = {43},
  number  = {9},
  pages   = {4452--4505},
  year    = {2002},
  doi     = {10.1063/1.1499754},
  note    = {arXiv:quant-ph/0110143},
}

@article{fowler2012surface,
  title   = {Surface codes: Towards practical large-scale quantum computation},
  author  = {Fowler, Austin G. and Mariantoni, Matteo and Martinis, John M. and
             Cleland, Andrew N.},
  journal = {Physical Review A},
  volume  = {86},
  number  = {3},
  pages   = {032324},
  year    = {2012},
  doi     = {10.1103/PhysRevA.86.032324},
  note    = {arXiv:1208.0928},
}

@article{krinner2022realizing,
  title   = {Realizing repeated quantum error correction in a distance-three
             surface code},
  author  = {Krinner, Sebastian and Lacroix, Nathan and Remm, Ants and
             Di Paolo, Agustin and Genois, Elie and Leroux, Catherine and
             Hellings, Christoph and Lazar, Stefania and Swiadek, Francois and
             Herrmann, Johannes and Norris, Graham J. and
             Andersen, Christian Kraglund and M{\"u}ller, Markus and
             Blais, Alexandre and Eichler, Christopher and Wallraff, Andreas},
  journal = {Nature},
  volume  = {605},
  pages   = {669--674},
  year    = {2022},
  doi     = {10.1038/s41586-022-04566-8},
  note    = {arXiv:2112.03708},
}

@article{zhao2022realization,
  title   = {Realization of an Error-Correcting Surface Code with
             Superconducting Qubits},
  author  = {Zhao, Youwei and Ye, Yangsen and Huang, He-Liang and
             Zhang, Yiming and Wu, Dachao and Guan, Huijie and Lin, Weiping and
             Li, Shaowei and others},
  journal = {Physical Review Letters},
  volume  = {129},
  number  = {3},
  pages   = {030501},
  year    = {2022},
  doi     = {10.1103/PhysRevLett.129.030501},
  note    = {arXiv:2112.13505},
}

@article{acharya2023suppressing,
  title   = {Suppressing quantum errors by scaling a surface code logical qubit},
  author  = {Acharya, Rajeev and others},
  journal = {Nature},
  volume  = {614},
  pages   = {676--681},
  year    = {2023},
  doi     = {10.1038/s41586-022-05434-1},
  note    = {arXiv:2207.06431; Google Quantum AI and Collaborators},
}

@article{acharya2025quantum,
  title   = {Quantum error correction below the surface code threshold},
  author  = {Acharya, Rajeev and others},
  journal = {Nature},
  volume  = {638},
  pages   = {920--926},
  year    = {2025},
  doi     = {10.1038/s41586-024-08449-y},
  note    = {arXiv:2408.13687; Google Quantum AI and Collaborators},
}

@article{he2025experimental,
  title   = {Experimental Quantum Error Correction below the Surface Code
             Threshold via All-Microwave Leakage Suppression},
  author  = {He, Tan and Lin, Weiping and Wang, Rui and Li, Yuan and
             Bei, Jiahao and Cai, Jianbin and Cao, Sirui and Chen, Danning and
             Chen, Kefu and Chen, Xiawei and others},
  journal = {Physical Review Letters},
  volume  = {135},
  number  = {26},
  pages   = {260601},
  year    = {2025},
  doi     = {10.1103/rqkg-dw31},
}

@misc{lin2026surface,
  title         = {Surface code logical operations on a superconducting
                   quantum processor},
  author        = {Lin, Weiping and Guo, Shaojun and Ma, Yuwei and
                   Yi, Zhengzhong and Zhang, Kai and others},
  year          = {2026},
  eprint        = {2607.01473},
  archivePrefix = {arXiv},
  primaryClass  = {quant-ph},
  note          = {arXiv:2607.01473},
}

@article{rosenfeld2026magic,
  title   = {Magic state cultivation on a superconducting quantum processor},
  author  = {Rosenfeld, Emma and Gidney, Craig and Roberts, Gabrielle and
             Morvan, Alexis and Lacroix, Nathan and Kafri, Dvir and
             Marshall, Jeffrey and Li, Ming and Sivak, Volodymyr and others},
  journal = {Science},
  year    = {2026},
  doi     = {10.1126/science.aee7961},
  note    = {arXiv:2512.13908; Google Quantum AI and Collaborators},
}

@article{ryananderson2021realization,
  title   = {Realization of Real-Time Fault-Tolerant Quantum Error
             Correction},
  author  = {Ryan-Anderson, C. and Bohnet, J. G. and Lee, K. and Gresh, D. and
             Hankin, A. and Gaebler, J. P. and Francois, D. and
             Chernoguzov, A. and Lucchetti, D. and Brown, N. C. and
             Gatterman, T. M. and Halit, S. K. and Gilmore, K. and Gerber, J.
             and Neyenhuis, B. and Hayes, D. and Stutz, R. P.},
  journal = {Physical Review X},
  volume  = {11},
  number  = {4},
  pages   = {041058},
  year    = {2021},
  doi     = {10.1103/PhysRevX.11.041058},
  note    = {arXiv:2107.07505},
}

@article{postler2022demonstration,
  title   = {Demonstration of fault-tolerant universal quantum gate
             operations},
  author  = {Postler, Lukas and Heu{\ss}en, Sascha and Pogorelov, Ivan and
             Rispler, Manuel and Feldker, Thomas and Meth, Michael and
             Marciniak, Christian D. and Stricker, Roman and
             Ringbauer, Martin and Blatt, Rainer and Schindler, Philipp and
             M{\"u}ller, Markus and Monz, Thomas},
  journal = {Nature},
  volume  = {605},
  pages   = {675--680},
  year    = {2022},
  doi     = {10.1038/s41586-022-04721-1},
  note    = {arXiv:2111.12654},
}

@article{ryananderson2024highfidelity,
  title   = {High-fidelity teleportation of a logical qubit using transversal
             gates and lattice surgery},
  author  = {Ryan-Anderson, C. and Brown, N. C. and Baldwin, C. H. and
             Dreiling, J. M. and Foltz, C. and Gaebler, J. P. and
             Gatterman, T. M. and Hewitt, N. and Holliman, C. and
             Horst, C. V. and Johansen, J. and Lucchetti, D. and Mengle, T.
             and Matheny, M. and Matsuoka, Y. and Mayer, K. and Mills, M. and
             Moses, S. A. and Neyenhuis, B. and Pino, J. and Siegfried, P. and
             Stutz, R. P. and Walker, J. and Hayes, D.},
  journal = {Science},
  volume  = {385},
  number  = {6715},
  pages   = {1327--1331},
  year    = {2024},
  doi     = {10.1126/science.adp6016},
  note    = {arXiv:2404.16728},
}

@article{paetznick2026improved,
  title   = {Improved quantum processor logical error rates via correction
             and detection},
  author  = {Paetznick, A. and Reichardt, B. W. and da Silva, M. P. and
             Ryan-Anderson, C. and Aasen, D. and others},
  journal = {Nature},
  volume  = {654},
  pages   = {349--355},
  year    = {2026},
  doi     = {10.1038/s41586-026-10628-y},
}

@misc{lavasani2026quantum,
  title         = {Quantum error correction well below the color code
                   threshold},
  author        = {Lavasani, Ali and Reed, Adam P. and Dreiling, Joan M. and
                   Park, Annie J. and Mills, Michael and Puviani, Matteo and
                   Matos, Gabriel and Allman, M. S. and Berthusen, Noah and
                   Brown, Natalie C. and Colussi, Victor E. and Estey, Brian and
                   Foltz, Cameron and Gresh, Daniel and Haghshenas, Reza and
                   Isanaka, Akhil and Kotibhaskar, Nikhil and
                   Ransford, Anthony and Ryan-Anderson, Ciar{\'a}n and
                   Neyenhuis, Brian and Hayes, David and Metodi, Tzvetan S. and
                   Potter, Andrew C.},
  year          = {2026},
  eprint        = {2610.24077},
  archivePrefix = {arXiv},
  primaryClass  = {quant-ph},
  note          = {arXiv:2610.24077},
}

@article{bluvstein2024logical,
  title   = {Logical quantum processor based on reconfigurable atom arrays},
  author  = {Bluvstein, Dolev and Evered, Simon J. and Geim, Alexandra A. and
             Li, Sophie H. and Zhou, Hengyun and Manovitz, Tom and
             Ebadi, Sepehr and Cain, Madelyn and Kalinowski, Marcin and
             Hangleiter, Dominik and Bonilla Ataides, J. Pablo and
             Maskara, Nishad and Cong, Iris and Gao, Xun and
             Sales Rodriguez, Pedro and others},
  journal = {Nature},
  volume  = {626},
  pages   = {58--65},
  year    = {2024},
  doi     = {10.1038/s41586-023-06927-3},
  note    = {arXiv:2312.03982},
}

@article{bluvstein2026faulttolerant,
  title   = {A fault-tolerant neutral-atom architecture for universal quantum
             computation},
  author  = {Bluvstein, Dolev and Geim, Alexandra A. and Li, Sophie H. and
             Evered, Simon J. and Bonilla Ataides, J. Pablo and
             Baranes, Gefen and Gu, Andi and Manovitz, Tom and Xu, Muqing and
             Kalinowski, Marcin and Majidy, Shayan and Kokail, Christian and
             Maskara, Nishad and Trapp, Elias C. and Stewart, Luke M. and
             Hollerith, Simon and Zhou, Hengyun and Gullans, Michael J. and
             Yelin, Susanne F. and Greiner, Markus and
             Vuleti{\'c}, Vladan and Cain, Madelyn and Lukin, Mikhail D.},
  journal = {Nature},
  volume  = {649},
  number  = {8095},
  pages   = {39--46},
  year    = {2026},
  doi     = {10.1038/s41586-025-09848-5},
  note    = {arXiv:2506.20661},
}

@article{chiu2025continuous,
  title   = {Continuous operation of a coherent 3,000-qubit system},
  author  = {Chiu, Neng-Chun and Trapp, Elias C. and Guo, Jinen and
             Abobeih, Mohamed H. and Stewart, Luke M. and
             Hollerith, Simon and Stroganov, Pavel L. and
             Kalinowski, Marcin and Geim, Alexandra A. and
             Evered, Simon J. and Li, Sophie H. and Lyu, Xingjian and
             Peters, Lisa M. and Bluvstein, Dolev and Wang, Tout T. and
             Greiner, Markus and Vuleti{\'c}, Vladan and Lukin, Mikhail D.},
  journal = {Nature},
  volume  = {646},
  number  = {8087},
  pages   = {1075--1080},
  year    = {2025},
  doi     = {10.1038/s41586-025-09596-6},
  note    = {arXiv:2506.20660},
}

@misc{atomcomputing2026quantum,
  title         = {Quantum error correction with the toric code},
  author        = {{Atom Computing and Collaborators}},
  year          = {2026},
  eprint        = {2606.04079},
  archivePrefix = {arXiv},
  primaryClass  = {quant-ph},
  note          = {arXiv:2606.04079},
}

@article{bausch2024learning,
  title   = {Learning high-accuracy error decoding for quantum processors},
  author  = {Bausch, Johannes and Senior, Andrew W and Heras, Francisco J H and
             Edlich, Thomas and Davies, Alex and Newman, Michael and
             Jones, Cody and Satzinger, Kevin and Niu, Murphy Yuezhen and
             Blackwell, Sam and Holland, George and Kafri, Dvir and
             Atalaya, Juan and Gidney, Craig and Hassabis, Demis and
             Boixo, Sergio and Neven, Hartmut and Kohli, Pushmeet},
  journal = {Nature},
  volume  = {635},
  number  = {8040},
  pages   = {834--840},
  year    = {2024},
  doi     = {10.1038/s41586-024-08148-8},
  note    = {arXiv:2310.05900},
}

@misc{senior2025scalable,
  title        = {A scalable and real-time neural decoder for topological
                  quantum codes},
  author       = {Senior, Andrew W. and Edlich, Thomas and
                  Heras, Francisco J. H. and Zhang, Lei M. and
                  Higgott, Oscar and Spencer, James S. and
                  Applebaum, Taylor and Blackwell, Sam and Ledford, Justin and
                  {\v{Z}}emgulyt{\.{e}}, Akvil{\.{e}} and
                  {\v{Z}}{\'{\i}}dek, Augustin and Shutty, Noah and
                  Cowie, Andrew and Li, Yin and Holland, George and
                  Brooks, Peter and Beattie, Charlie and Newman, Michael and
                  Davies, Alex and Jones, Cody and Boixo, Sergio and
                  Neven, Hartmut and Kohli, Pushmeet and Bausch, Johannes},
  year         = {2025},
  eprint       = {2512.07737},
  archivePrefix = {arXiv},
  primaryClass = {quant-ph},
  note         = {arXiv:2512.07737},
}

@article{bonillaataides2025neural,
  title   = {Neural Decoders for Universal Quantum Algorithms},
  author  = {Bonilla Ataides, J. Pablo and Gu, Andi and Yelin, Susanne F. and
             Lukin, Mikhail D.},
  journal = {PRX Intelligence},
  volume  = {1},
  number  = {1},
  pages   = {013008},
  year    = {2026},
  doi     = {10.1103/vjn1-mbxl},
  note    = {arXiv:2509.11370},
}

@misc{chamberland2026fast,
  title         = {Fast and accurate AI-based pre-decoders for surface codes},
  author        = {Chamberland, Christopher and Olle, Jan and Li, Muyuan and
                   Thornton, Scott and Baratta, Igor},
  year          = {2026},
  eprint        = {2604.12841},
  archivePrefix = {arXiv},
  primaryClass  = {quant-ph},
  note          = {arXiv:2604.12841},
}

@article{terhal2015quantum,
  title   = {Quantum Error Correction for Quantum Memories},
  author  = {Terhal, Barbara M.},
  journal = {Reviews of Modern Physics},
  volume  = {87},
  number  = {2},
  pages   = {307--346},
  year    = {2015},
  doi     = {10.1103/RevModPhys.87.307},
  note    = {arXiv:1302.3428},
}

@article{battistel2023realtime,
  title   = {Real-Time Decoding for Fault-Tolerant Quantum Computing:
             Progress, Challenges and Outlook},
  author  = {Battistel, Francesco and Chamberland, Christopher and
             Johar, Kauser and Overwater, Ramon W. J. and
             Sebastiano, Fabio and Skoric, Luka and Ueno, Yosuke and
             Usman, Muhammad},
  journal = {Nano Futures},
  volume  = {7},
  number  = {3},
  pages   = {032003},
  year    = {2023},
  doi     = {10.1088/2399-1984/aceba6},
  note    = {arXiv:2303.00054},
}

@article{caune2026demonstrating,
  title   = {Demonstrating real-time and low-latency quantum error correction
             with superconducting qubits},
  author  = {Caune, Laura and Skoric, Luka and Blunt, Nick S. and
             Ruban, Archibald and McDaniel, Jimmy and Valery, Joseph A. and
             Patterson, Andrew D. and Gramolin, Alexander V. and
             Majaniemi, Joonas and Barnes, Kenton M. and Bialas, Tomasz and
             Bu{\u{g}}dayc{\i}, Okan and Crawford, Ophelia and
             Geh{\'e}r, Gy{\"o}rgy P. and Krovi, Hari and
             Matekole, Elisha and Topal, Canberk and Poletto, Stefano and
             Bryant, Michael and Snyder, Kalan and Gillespie, Neil I. and
             Jones, Glenn and Johar, Kauser and Campbell, Earl T. and
             Hill, Alexander D.},
  journal = {Nature Communications},
  volume  = {17},
  number  = {1},
  pages   = {7383},
  year    = {2026},
  doi     = {10.1038/s41467-026-73331-6},
  note    = {arXiv:2410.05202},
}

@misc{yang2026realtime,
  title         = {Real-time Surface-Code Error Correction Using an
                   FPGA-based Neural-Network Decoder},
  author        = {Yang, Xiaohan and Sun, Xuandong and Wu, Zhiyi and
                   Zhang, Jiawei and Jiang, Ji and Linpeng, Xiayu and
                   Zhou, Yuxuan and Chu, Ji and Niu, Jingjing and
                   Zhong, Youpeng and Liu, Song and Yu, Dapeng},
  year          = {2026},
  eprint        = {2605.04892},
  archivePrefix = {arXiv},
  primaryClass  = {quant-ph},
  note          = {arXiv:2605.04892},
}

@misc{yan2026rethink,
  title         = {Rethink the Role of Neural Decoders in Quantum Error
                   Correction},
  author        = {Yan, Ge and Li, Shanchuan and Du, Yuxuan},
  year          = {2026},
  eprint        = {2605.12046},
  archivePrefix = {arXiv},
  primaryClass  = {quant-ph},
  note          = {arXiv:2605.12046; accepted to ICML 2026},
}

@article{muniz2025repeated,
  title   = {Repeated Ancilla Reuse for Logical Computation on a Neutral Atom
             Quantum Computer},
  author  = {Muniz, J. A. and Crow, D. and Kim, H. and Kindem, J. M. and
             Cairncross, W. B. and Ryou, A. and Bohdanowicz, T. C. and
             Chen, C.-A. and Ji, Y. and Jones, A. M. W. and Megidish, E. and
             Nishiguchi, C. and Urbanek, M. and Wadleigh, L. and
             Wilkason, T. and Aasen, D. and Barnes, K. and
             Bello-Rivas, J. M. and Bloomfield, I. and Booth, G. and
             Brown, A. and Brown, M. O. and Cassella, K. and Cowan, G. and
             Epstein, J. and Feldkamp, M. and Griger, C. and Hassan, Y. and
             Heinz, A. and Halperin, E. and Hofler, T. and Hummel, F. and
             Jaffe, M. and Kapit, E. and Kotru, K. and Lauigan, J. and
             Marjanovic, J. and Meredith, M. and McDonald, M. and
             Morshead, R. and Narayanaswami, S. and Pawlak, K. A. and
             Pudenz, K. L. and Rodr{\'\i}guez P{\'e}rez, D. and
             Sabharwal, P. and Simon, J. and Smull, A. and Sorensen, M. and
             Stack, D. T. and Stone, M. and Taneja, L. and
             van de Veerdonk, R. J. M. and Vendeiro, Z. and Weverka, R. T. and
             White, K. and Wu, T.-Y. and Xie, X. and Zalys-Geller, E. and
             Zhang, X. and King, J. and Bloom, B. J. and Norcia, M. A.},
  journal = {Physical Review X},
  volume  = {15},
  number  = {4},
  pages   = {041040},
  year    = {2025},
  doi     = {10.1103/v7ny-fg31},
  note    = {arXiv:2506.09936},
}

@misc{yan2026efficient,
  title         = {Efficient foundation decoders for fault-tolerant quantum
                   computing},
  author        = {Yan, Ge and Li, Shanchuan and Xiao, Shiyi and Ma, Pengyue and
                   Cao, Hanyan and Pan, Feng and Du, Yuxuan},
  year          = {2026},
  eprint        = {2606.27119},
  archivePrefix = {arXiv},
  primaryClass  = {quant-ph},
  note          = {arXiv:2606.27119; the framework is named NTU},
}

@misc{ueno2022neoqec,
  title         = {{NEO-QEC}: Neural Network Enhanced Online Superconducting
                   Decoder for Surface Codes},
  author        = {Ueno, Yosuke and Kondo, Masaaki and Tanaka, Masamitsu and
                   Suzuki, Yasunari and Tabuchi, Yutaka},
  year          = {2022},
  eprint        = {2208.05758},
  archivePrefix = {arXiv},
  primaryClass  = {quant-ph},
  note          = {arXiv:2208.05758},
}

@article{zhang2026latte,
  title   = {{LATTE}: A Decoding Architecture for Quantum Computing with
             Temporal and Spatial Scalability},
  author  = {Zhang, Kai and Xu, Jubo and Zhang, Fang and Kong, Linghang and
             Ji, Zhengfeng and Chen, Jianxin},
  journal = {ACM Transactions on Quantum Computing},
  year    = {2026},
  doi     = {10.1145/3858417},
  note    = {arXiv:2509.03954},
}

@article{gicev2026fully,
  title   = {Fully convolutional {3D} neural network decoders for surface
             codes with syndrome circuit noise},
  author  = {Gicev, Spiro and Hollenberg, Lloyd C. L. and Usman, Muhammad},
  journal = {Quantum Science and Technology},
  volume  = {11},
  number  = {2},
  pages   = {025048},
  year    = {2026},
  doi     = {10.1088/2058-9565/ae5fc9},
  note    = {arXiv:2506.16113},
}

@article{gicev2023scalable,
  title   = {A scalable and fast artificial neural network syndrome decoder for
             surface codes},
  author  = {Gicev, Spiro and Hollenberg, Lloyd C. L. and Usman, Muhammad},
  journal = {Quantum},
  volume  = {7},
  pages   = {1058},
  year    = {2023},
  doi     = {10.22331/q-2023-07-12-1058},
  note    = {arXiv:2110.05854},
}

@misc{gu2026scalable,
  title         = {Scalable Neural Decoders for Practical Fault-Tolerant
                   Quantum Computation},
  author        = {Gu, Andi and Bonilla Ataides, J. Pablo and
                   Lukin, Mikhail D. and Yelin, Susanne F.},
  year          = {2026},
  eprint        = {2604.08358},
  archivePrefix = {arXiv},
  primaryClass  = {quant-ph},
  note          = {arXiv:2604.08358; the decoder is named Cascade},
}

@article{varbanov2025neural,
  title   = {Neural network decoder for near-term surface-code experiments},
  author  = {Varbanov, Boris M. and Serra-Peralta, Marc and Byfield, David and
             Terhal, Barbara M.},
  journal = {Physical Review Research},
  volume  = {7},
  number  = {1},
  pages   = {013029},
  year    = {2025},
  doi     = {10.1103/PhysRevResearch.7.013029},
  note    = {arXiv:2307.03280},
}

@misc{lange2026modular,
  title         = {Modular Neural Decoder for Surface Code Memory and Logic on
                   Superconducting Processors},
  author        = {Lange, Moritz and Fjelds{\aa}, Ole and
                   Johansson, Gustaf Jonasson and Granath, Mats},
  year          = {2026},
  eprint        = {2610.03869},
  archivePrefix = {arXiv},
  primaryClass  = {quant-ph},
  note          = {arXiv:2610.03869},
}

@misc{zhang2026learning,
  title         = {Learning to Decode in Parallel: Self-Coordinating Neural
                   Network for Real-Time Quantum Error Correction},
  author        = {Zhang, Kai and Yi, Zhengzhong and Guo, Shaojun and
                   Kong, Linghang and Wang, Situ and Zhan, Xiaoyu and
                   He, Tan and Lin, Weiping and Jiang, Tao and Gao, Dongxin and
                   Zhang, Yiming and Liu, Fangming and Zhang, Fang and
                   Ji, Zhengfeng and Chen, Fusheng and Chen, Jianxin},
  year          = {2026},
  eprint        = {2601.09921},
  archivePrefix = {arXiv},
  primaryClass  = {quant-ph},
  note          = {arXiv:2601.09921},
}

@misc{liu2026achieving,
  title         = {Low-Overhead Surface Code with Delayed Atom-Loss Detection
                   via {Pauli} Envelope},
  author        = {Liu, Pengyu and Tan, Shi Jie Samuel and Huang, Eric and
                   Acar, Umut A. and Zhou, Hengyun and Zhao, Chen},
  year          = {2026},
  eprint        = {2603.04156},
  archivePrefix = {arXiv},
  primaryClass  = {quant-ph},
  note          = {arXiv:2603.04156v3},
}

@article{stace2009thresholds,
  title   = {Thresholds for topological codes in the presence of loss},
  author  = {Stace, Thomas M. and Barrett, Sean D. and Doherty, Andrew C.},
  journal = {Physical Review Letters},
  volume  = {102},
  number  = {20},
  pages   = {200501},
  year    = {2009},
  doi     = {10.1103/PhysRevLett.102.200501},
  note    = {arXiv:0904.3556},
}

@article{auger2017fault,
  title   = {Fault-tolerance thresholds for the surface code with fabrication
             errors},
  author  = {Auger, James M. and Anwar, Hussain and Gimeno-Segovia, Mercedes
             and Stace, Thomas M. and Browne, Dan E.},
  journal = {Physical Review A},
  volume  = {96},
  number  = {4},
  pages   = {042316},
  year    = {2017},
  doi     = {10.1103/PhysRevA.96.042316},
  note    = {arXiv:1706.04912},
}

@article{perrin2025quantum,
  title   = {Quantum Error Correction resilient against Atom Loss},
  author  = {Perrin, Hugo and Jandura, Sven and Pupillo, Guido},
  journal = {Quantum},
  volume  = {9},
  pages   = {1884},
  year    = {2025},
  doi     = {10.22331/q-2025-10-13-1884},
  note    = {arXiv:2412.07841},
}

@article{baranes2026leveraging,
  title   = {Leveraging Qubit Loss Detection in Fault Tolerant Quantum
             Algorithms},
  author  = {Baranes, Gefen and Cain, Madelyn and
             Bonilla Ataides, J. Pablo and Bluvstein, Dolev and
             Sinclair, Josiah and Vuletic, Vladan and Zhou, Hengyun and
             Lukin, Mikhail D.},
  journal = {Physical Review X},
  volume  = {16},
  number  = {1},
  pages   = {011002},
  year    = {2026},
  doi     = {10.1103/ycwc-3myc},
  note    = {arXiv:2502.20558},
}

@misc{wang2026aienabled,
  title         = {AI-Enabled Decoding of Qubit Loss for Quantum
                   Error-Correcting Codes},
  author        = {Wang, Yuqing and Nie, Xiaotian and Dai, Jiale and
                   Ni, Zhongyi and Zhang, Tao and Zhai, Hui and Chen, Linghui},
  year          = {2026},
  eprint        = {2604.14269},
  archivePrefix = {arXiv},
  primaryClass  = {quant-ph},
  note          = {arXiv:2604.14269},
}

@misc{nishio2026qubit,
  title         = {Qubit Loss Inference with Stabilizer Codes without Leakage
                   Detection Units},
  author        = {Nishio, Shin and Uno, Takeaki and Kobayashi, Fumiyoshi and
                   Satoh, Takahiko and Browne, Dan E.},
  year          = {2026},
  eprint        = {2607.29603},
  archivePrefix = {arXiv},
  primaryClass  = {quant-ph},
  note          = {arXiv:2607.29603},
}

@article{evered2026highfidelity,
  title   = {High-fidelity entangling gates and nonlocal circuits with neutral
             atoms},
  author  = {Evered, Simon J. and Xu, Muqing and Li, Sophie H. and
             Geim, Alexandra A. and Bonilla Ataides, J. Pablo and
             Kalinowski, Marcin and Bluvstein, Dolev and Maskara, Nishad and
             Kokail, Christian and Greiner, Markus and Vuleti{\'c}, Vladan and
             Lukin, Mikhail D.},
  journal = {Science},
  volume  = {394},
  number  = {6820},
  pages   = {197--201},
  year    = {2026},
  doi     = {10.1126/science.aei1312},
  note    = {arXiv:2604.25987},
}

@article{muniz2025highfidelity,
  title   = {High-fidelity universal gates in the $^{171}${Yb} ground-state
             nuclear-spin qubit},
  author  = {Muniz, J. A. and Stone, M. and Stack, D. T. and Jaffe, M. and
             Kindem, J. M. and Wadleigh, L. and Zalys-Geller, E. and
             Zhang, X. and Chen, C.-A. and Norcia, M. A. and Epstein, J. and
             Halperin, E. and Hummel, F. and Wilkason, T. and Li, M. and
             Barnes, K. and Battaglino, P. and Bohdanowicz, T. C. and
             Booth, G. and Brown, A. and Brown, M. O. and Cairncross, W. B. and
             Cassella, K. and Coxe, R. and Crow, D. and Feldkamp, M. and
             Griger, C. and Heinz, A. and Jones, A. M. W. and Kim, H. and
             King, J. and Kotru, K. and Lauigan, J. and Marjanovic, J. and
             Megidish, E. and Meredith, M. and McDonald, M. and Morshead, R. and
             Narayanaswami, S. and Nishiguchi, C. and Paule, T. and
             Pawlak, K. A. and Pudenz, K. L. and
             Rodr{\'\i}guez P{\'e}rez, D. and Ryou, A. and Simon, J. and
             Smull, A. and Urbanek, M. and van de Veerdonk, R. J. M. and
             Vendeiro, Z. and Wu, T.-Y. and Xie, X. and Bloom, B. J.},
  journal = {PRX Quantum},
  volume  = {6},
  number  = {2},
  pages   = {020334},
  year    = {2025},
  doi     = {10.1103/PRXQuantum.6.020334},
  note    = {arXiv:2411.11708},
}

@article{norcia2023midcircuit,
  title   = {Midcircuit qubit measurement and rearrangement in a
             $^{171}$Yb atomic array},
  author  = {Norcia, M. A. and others},
  journal = {Physical Review X},
  volume  = {13},
  number  = {4},
  pages   = {041034},
  year    = {2023},
}

@misc{maurer2025realtime,
  title         = {Real-time decoding of the gross code memory with {FPGAs}},
  author        = {Maurer, Thilo and B{\"u}hler, Markus and
                   Kr{\"o}ner, Michael and Haverkamp, Frank and
                   M{\"u}ller, Tristan and Vandeth, Drew and
                   Johnson, Blake R.},
  year          = {2025},
  eprint        = {2510.21600},
  archivePrefix = {arXiv},
  primaryClass  = {quant-ph},
  note          = {arXiv:2510.21600},
}

@misc{fowler2013optimal,
  title         = {Optimal complexity correction of correlated errors in the
                   surface code},
  author        = {Fowler, Austin G.},
  year          = {2013},
  eprint        = {1310.0863},
  archivePrefix = {arXiv},
  primaryClass  = {quant-ph},
  note          = {arXiv:1310.0863},
}

@inproceedings{chen2016net2net,
  title     = {Net2Net: Accelerating Learning via Knowledge Transfer},
  author    = {Chen, Tianqi and Goodfellow, Ian and Shlens, Jonathon},
  booktitle = {International Conference on Learning Representations (ICLR)},
  year      = {2016},
  note      = {arXiv:1511.05641},
}

@inproceedings{wei2016network,
  title     = {Network Morphism},
  author    = {Wei, Tao and Wang, Changhu and Rui, Yong and Chen, Chang Wen},
  booktitle = {Proceedings of the 33rd International Conference on Machine
               Learning (ICML)},
  series    = {Proceedings of Machine Learning Research},
  volume    = {48},
  pages     = {564--572},
  publisher = {PMLR},
  year      = {2016},
  note      = {arXiv:1603.01670},
}

@inproceedings{zhang2019fixup,
  title     = {Fixup Initialization: Residual Learning Without Normalization},
  author    = {Zhang, Hongyi and Dauphin, Yann N. and Ma, Tengyu},
  booktitle = {International Conference on Learning Representations (ICLR)},
  year      = {2019},
  note      = {arXiv:1901.09321},
}

@inproceedings{kornblith2019similarity,
  title     = {Similarity of Neural Network Representations Revisited},
  author    = {Kornblith, Simon and Norouzi, Mohammad and Lee, Honglak and
               Hinton, Geoffrey},
  booktitle = {Proceedings of the 36th International Conference on Machine
               Learning (ICML)},
  series    = {Proceedings of Machine Learning Research},
  volume    = {97},
  pages     = {3519--3529},
  publisher = {PMLR},
  year      = {2019},
  note      = {arXiv:1905.00414},
}

@inproceedings{luo2016understanding,
  title     = {Understanding the Effective Receptive Field in Deep
               Convolutional Neural Networks},
  author    = {Luo, Wenjie and Li, Yujia and Urtasun, Raquel and
               Zemel, Richard},
  booktitle = {Advances in Neural Information Processing Systems (NIPS)},
  volume    = {29},
  year      = {2016},
  note      = {arXiv:1701.04128},
}

@article{skoric2023parallel,
  title   = {Parallel window decoding enables scalable fault tolerant
             quantum computation},
  author  = {Skoric, Luka and Browne, Dan E. and Barnes, Kenton M. and
             Gillespie, Neil I. and Campbell, Earl T.},
  journal = {Nature Communications},
  volume  = {14},
  number  = {1},
  pages   = {7040},
  year    = {2023},
  doi     = {10.1038/s41467-023-42482-1},
  note    = {arXiv:2209.08552},
}

@article{tan2023scalable,
  title   = {Scalable Surface-Code Decoders with Parallelization in Time},
  author  = {Tan, Xinyu and Zhang, Fang and Chao, Rui and Shi, Yaoyun and
             Chen, Jianxin},
  journal = {PRX Quantum},
  volume  = {4},
  number  = {4},
  pages   = {040344},
  year    = {2023},
  doi     = {10.1103/PRXQuantum.4.040344},
  note    = {arXiv:2209.09219},
}

@incollection{platt1999probabilistic,
  title     = {Probabilistic Outputs for Support Vector Machines and
               Comparisons to Regularized Likelihood Methods},
  author    = {Platt, John C.},
  booktitle = {Advances in Large-Margin Classifiers},
  editor    = {Smola, Alexander J. and Bartlett, Peter and
               Sch{\"o}lkopf, Bernhard and Schuurmans, Dale},
  publisher = {MIT Press},
  pages     = {61--74},
  year      = {2000},
  doi       = {10.7551/mitpress/1113.003.0008},
}

@misc{staples2026neural,
  title         = {Neural-Network Decoders for Qubit Loss},
  author        = {Staples, J. Wilson and Fu, Winston and Dong, Yihe and
                   Thompson, Jeff D.},
  year          = {2026},
  eprint        = {2611.34891},
  archivePrefix = {arXiv},
  primaryClass  = {quant-ph},
  note          = {arXiv:2611.34891},
}

@article{evered2023highfidelity,
  title   = {High-fidelity parallel entangling gates on a neutral-atom quantum
             computer},
  author  = {Evered, Simon J. and Bluvstein, Dolev and Kalinowski, Marcin and
             Ebadi, Sepehr and Manovitz, Tom and Zhou, Hengyun and
             Li, Sophie H. and Geim, Alexandra A. and Wang, Tout T. and
             Maskara, Nishad and Levine, Harry and Semeghini, Giulia and
             Greiner, Markus and Vuleti{\'c}, Vladan and Lukin, Mikhail D.},
  journal = {Nature},
  volume  = {622},
  number  = {7982},
  pages   = {268--272},
  year    = {2023},
  doi     = {10.1038/s41586-023-06481-y},
  note    = {arXiv:2304.05420},
}

@article{gidney2021stim,
  title   = {Stim: a fast stabilizer circuit simulator},
  author  = {Gidney, Craig},
  journal = {Quantum},
  volume  = {5},
  pages   = {497},
  year    = {2021},
  doi     = {10.22331/q-2021-07-06-497},
  note    = {arXiv:2103.02202},
}

@article{tsai2025benchmarking,
  title   = {Benchmarking and fidelity response theory of high-fidelity
             Rydberg entangling gates},
  author  = {Tsai, Richard Bing-Shiun and Sun, Xiangkai and Shaw, Adam L. and
             Finkelstein, Ran and Endres, Manuel},
  journal = {PRX Quantum},
  volume  = {6},
  number  = {1},
  pages   = {010331},
  year    = {2025},
  doi     = {10.1103/PRXQuantum.6.010331},
  note    = {arXiv:2407.20184},
}

@article{schymik2021single,
  title   = {Single atoms with 6000-second trapping lifetimes in optical-tweezer
             arrays at cryogenic temperatures},
  author  = {Schymik, Kai-Niklas and Pancaldi, Sara and Nogrette, Florence and
             Barredo, Daniel and Paris, Julien and Browaeys, Antoine and
             Lahaye, Thierry},
  journal = {Physical Review Applied},
  volume  = {16},
  number  = {3},
  pages   = {034013},
  year    = {2021},
  doi     = {10.1103/PhysRevApplied.16.034013},
  note    = {arXiv:2106.07414},
}

@article{bluvstein2022quantum,
  title   = {A quantum processor based on coherent transport of entangled atom
             arrays},
  author  = {Bluvstein, Dolev and Levine, Harry and Semeghini, Giulia and
             Wang, Tout T. and Ebadi, Sepehr and Kalinowski, Marcin and
             Keesling, Alexander and Maskara, Nishad and Pichler, Hannes and
             Greiner, Markus and Vuleti{\'c}, Vladan and Lukin, Mikhail D.},
  journal = {Nature},
  volume  = {604},
  number  = {7906},
  pages   = {451--456},
  year    = {2022},
  doi     = {10.1038/s41586-022-04592-6},
  note    = {arXiv:2112.03923},
}

@article{wang2026fast,
  title   = {Fast and coherent transfer of atomic qubits in optical tweezers
             using fiber array architecture},
  author  = {Wang, Jia-Chao and Zhang, Zai-Zheng and Li, Xiao and
             Wang, Guang-Wei and He, Xiao-Dong and Liu, Min and Xu, Peng},
  journal = {Chinese Physics Letters},
  volume  = {43},
  number  = {6},
  pages   = {060601},
  year    = {2026},
  doi     = {10.1088/0256-307X/43/6/060601},
  note    = {arXiv:2604.07862},
}

@article{higgott2025sparse,
  title   = {Sparse Blossom: correcting a million errors per core second with
             minimum-weight matching},
  author  = {Higgott, Oscar and Gidney, Craig},
  journal = {Quantum},
  volume  = {9},
  pages   = {1600},
  year    = {2025},
  doi     = {10.22331/q-2025-01-20-1600},
  note    = {arXiv:2303.15933},
}

@article{huangfu2018parallelizing,
  title   = {Parallelizing the dual revised simplex method},
  author  = {Huangfu, Q. and Hall, J. A. J.},
  journal = {Mathematical Programming Computation},
  volume  = {10},
  number  = {1},
  pages   = {119--142},
  year    = {2018},
  doi     = {10.1007/s12532-017-0130-5},
  note    = {arXiv:1503.01889},
}

@inproceedings{loshchilov2019decoupled,
  title     = {Decoupled Weight Decay Regularization},
  author    = {Loshchilov, Ilya and Hutter, Frank},
  booktitle = {International Conference on Learning Representations (ICLR)},
  year      = {2019},
  note      = {arXiv:1711.05101},
}

\end{document}